\documentclass[preprint,11pt]{elsarticle}
\usepackage{xcolor}
\usepackage[T1]{fontenc}
\usepackage[utf8]{inputenc}
\usepackage{lmodern}
\usepackage[a4paper,margin=25mm]{geometry}
\usepackage{amsmath,amssymb,booktabs,tabularx,array,longtable,graphicx}
\usepackage{xcolor,microtype,placeins,xurl}
\usepackage[colorlinks=true,linkcolor=blue!45!black,citecolor=blue!45!black,urlcolor=blue!45!black,breaklinks=true]{hyperref}
\newcolumntype{Y}{>{\raggedright\arraybackslash}X}
\hypersetup{pdfauthor={Pavel Maslov; Mikhail Logunov; Alexander Shapeev; Nikita Orekhov}}

\newcommand{\costunit}{\ensuremath{\mu\mathrm{s}\,\mathrm{atom}^{-1}\,\mathrm{step}^{-1}}}
\journal{Computer Physics Communications}
\begin{document}
\begin{frontmatter}
\title{MTP-GPU: Accelerating moment tensor potential evaluation and training on graphics processors\tnoteref{abbreviations}}
\tnotetext[abbreviations]{Abbreviations: MTP, moment tensor potential; MD, molecular dynamics; LAMMPS, Large-scale Atomic/Molecular Massively Parallel Simulator; MPI, Message Passing Interface; NVE, constant particle number, volume and energy; NVT, constant particle number, volume and temperature; RMS, root mean square; OOD, out of distribution; BFGS, Broyden--Fletcher--Goldfarb--Shanno algorithm; FP64, double-precision floating-point arithmetic; FP32, single-precision floating-point arithmetic}%
\author[mcas]{Pavel Maslov}
\author[mcas,hse,bauman]{Mikhail Logunov\corref{corresponding}}
\ead{mikhail.logunov@phystech.edu}
\author[skoltech,digitalmaterials]{Alexander Shapeev}
\author[mcas,lebedev]{Nikita Orekhov}
\cortext[corresponding]{Corresponding author.}
\address[mcas]{Moscow Center for Advanced Studies, 20 Kulakova Street, Moscow 123592, Russia}
\address[hse]{National Research University Higher School of Economics, 34 Tallinskaya Street, Moscow 123458, Russia}
\address[bauman]{Bauman Moscow State Technical University, 5, Building 1, 2nd Baumanskaya Street, Moscow 105005, Russia}
\address[skoltech]{Skolkovo Institute of Science and Technology, Skolkovo Innovation Center, Bolshoy boulevard 30, Moscow 143026, Russia}
\address[digitalmaterials]{Digital Materials LLC, 4A Kutuzovskaya Street, Odintsovo, Moscow Region 143001, Russia}
\address[lebedev]{Lebedev Physical Institute, 53 Leninsky Prospekt, Moscow 119991, Russia}

\begin{abstract}
Universal machine-learning potentials can describe almost any chemistry, but their cost restricts them to modest system sizes and time scales. For large-scale molecular dynamics (MD), compact system-specific potentials such as moment tensor potentials (MTPs) remain the practical choice, but their speed advantage shrinks at high model levels. We present MTP-GPU, a CUDA implementation of MTP evaluation in LAMMPS and potential fitting in MLIP-3, which reaches 0.55~$\mu$s/day for a 1000-atom system with a level-12 potential on a single H200 and 0.26~$\mu$s/day on a lower-cost RTX 4500 Ada. The speedup comes from avoiding storage of the moment Jacobian, evaluating independent contractions in parallel at each dependency level and choosing shared- or global-memory storage at run time, so that large models are not limited by shared memory. Loss gradients and least-squares assembly for fitting also run on the GPU, and an optional single-precision mode is available for MD. We benchmarked MD against MTP-Kokkos for metals, silicon, silica and a Ta--V--Cr--W alloy. MTP-GPU is 2--3 times faster for level-16 metal potentials on A100 and H200 GPUs and leads in all tested comparisons at levels 16 and above, whereas MTP-Kokkos is faster for the level-8 alloy model. Single precision gives a further 1.5-fold speedup on data-centre GPUs and a 7-fold speedup on an RTX 4500 Ada, and for a level-24 model GPU least-squares assembly almost halves the total fitting time. The same algorithm also yields a faster CPU evaluator: on AMD EPYC Zen 4 processors it runs level-16 metal potentials 3.4--6.2 times faster than MLIP-2 and 2.1--3.6 times faster than the CPU version of MTP-Kokkos. Finally, for the multicomponent alloy we relate accuracy to MD cost from level 4 to 28, giving a practical basis for choosing the model level.

\end{abstract}
\end{frontmatter}

\section{Introduction}

Machine-learning interatomic potentials (MLIPs) have become the standard way to bring near first-principles accuracy to molecular dynamics (MD)~\cite{R19,R33,R34}. The frontier of the field is now occupied by universal potentials (also called foundation models) such as MACE and PET-MAD~\cite{Batatia2023MP,Mazitov2025PETMAD}. Built on higher-order equivariant message passing or transformer-based graph neural networks~\cite{R36,R37,R18} and trained on databases spanning most of the periodic table, they can be applied to a very wide range of chemistry~\cite{Batatia2023MP,Mazitov2025PETMAD}. This generality comes at a price: a force call of a large message-passing model costs orders of magnitude more than that of a compact system-specific MLIP~\cite{R10,R20}. Universal models remain far cheaper than density functional theory, but for simulations that need millions of atoms or nanosecond-to-microsecond trajectories their cost is often prohibitive~\cite{R23,R46}.

This is why the previous generation of system-specific potentials remains in wide use. Moment tensor potentials (MTPs)~\cite{R01}, DeepMD potentials~\cite{R25,R45,R31}, neuroevolution potentials~\cite{R50}, SNAP~\cite{R32} and many others are fitted to a targeted dataset, often generated by active learning~\cite{R17,R03}, and reach the accuracy needed for a specific problem at a fraction of the cost. Universal models do not replace them: for these potentials, speed is the main argument, and every factor gained in evaluation translates directly into larger systems or longer trajectories.

In this article we focus on MTPs, one of the most popular and fastest MLIPs of this generation~\cite{R10,R20}. An MTP expresses atomic energies through scalar contractions of neighborhood moment tensors~\cite{R01}, with species-dependent radial functions extending the construction to multicomponent systems~\cite{R51}. The MLIP package combines fitting, simulation and active learning~\cite{R02,R17}. MTP has been used to study thermal transport~\cite{R27}, silica and amorphous silicon~\cite{Zongo2024,Zongo2025}, defects in Ni--Al~\cite{R21} and chemically complex alloys~\cite{R51,Gubaev2023}. The accuracy of an MTP is controlled by a single parameter, the model level. Higher levels add basis functions and improve the fit, but the cost of both evaluation and fitting grows steeply. Complex multicomponent systems require exactly these high levels~\cite{Gubaev2023}, and this is where MTPs begin to lose their main speed advantage.

There are two ways to recover it. The first changes the model: optimized contraction graphs reduce the work needed to evaluate the basis~\cite{R21}, and post-training pruning with refitting removes basis functions altogether~\cite{R05}. The second keeps the model and changes how it is evaluated. The closest example is the MTP-Kokkos implementation of Meng et al.~\cite{R04,SW_MTPKokkos}, which builds on the Kokkos performance-portability layer~\cite{R42,R12} used throughout LAMMPS-Kokkos~\cite{R30}. It provides CPU, thread-per-atom and block-per-atom GPU paths and already evaluates the radial basis once per neighbor and radial channel. As a LAMMPS pair style, however, it accelerates MD but not fitting, which in active learning is repeated every time new reference configurations are added~\cite{R17,R03}. %

A faster potential kernel does not automatically give a proportionally faster simulation. In LAMMPS, the interaction model is combined with spatial decomposition, neighbor lists and time integration~\cite{R13,R38}, and the GPU package offers a heterogeneous execution route~\cite{R39}. Earlier GPU and vectorized implementations of many-body, three-body and neural-network potentials show how strongly work decomposition, force accumulation and communication shape the final performance~\cite{R24,R40,R41,R29,R26,R47}, and dedicated MLIP codes such as GPUMD and DeePMD-kit face the same questions~\cite{R08,R09,R31}. We therefore time complete MD runs rather than the kernel alone. Following the approach of TestSNAP~\cite{R07}, we evaluate unchanged fitted coefficients with different codes, so that the comparison isolates the implementation from the model. Agreement between implementations is, of course, a separate matter from the physical accuracy of the potentials~\cite{R14,R16}.

Here we present MTP-GPU, a CUDA implementation of MTP evaluation and fitting for MLIP-3 and LAMMPS~\cite{SW_MLIP3,SW_MTPGPU}. Its kernels reconstruct coordinate derivatives and contract them immediately with the moment adjoints, so the moment Jacobian is never stored. The contraction graph is evaluated by dependency level, and moments are placed in shared or global memory depending on which is faster at run time, so that high-level models are not limited by the available shared memory. Loss gradients and least-squares assembly for fitting also run on the GPU, and an optional mode evaluates each neighborhood in single precision while keeping sums over atoms in double precision. The same two-pass algorithm, combined with a cache-friendly data layout, also gives a substantially faster CPU evaluator.

With this implementation we address three questions. How much can evaluation be accelerated without changing the model? How does the best choice of code and hardware depend on model complexity? And how much does faster evaluation shorten a complete fit? Besides elemental metals, the tests include the unified Si--O potentials of Zongo et al.~\cite{Zongo2024} and newly fitted Ta--V--Cr--W models based on the dataset of Gubaev et al.~\cite{Gubaev2023,DaRUS3516}. For level-16 potentials trained for metals, MTP-GPU runs complete MD 2--3 times faster than MTP-Kokkos on A100 and H200 GPUs, and it is faster for every tested model from level 16 upward, whereas MTP-Kokkos remains the better choice at level 8. Single precision adds a further factor of about 1.5 on data-centre GPUs and about 7 on a workstation RTX 4500 Ada, with errors far below the fitting error. For the level-24 carbon--nitrogen fit, the H200 configuration with GPU least-squares assembly took about half as long as the H200 configuration with CPU assembly. A mixed-precision development build completed the fit about 49 times as fast as original MLIP-3 on one EPYC 9554 socket. The new CPU evaluator makes a 128-core node competitive with one H200 for most models below level 24. Finally, for the alloy we relate accuracy to MD cost from level 4 to 28, which gives a practical basis for choosing the model level. These gains come with the portability limitation of CUDA, whereas Kokkos supports several accelerator architectures~\cite{R42,R12,R30}.

The paper is organized as follows. Section~\ref{sec:formulation} summarizes the MTP formalism, and Section~\ref{sec:implementation} describes how MTP-GPU accelerates evaluation and fitting. Section~\ref{sec:methods} gives the benchmark protocol, and Section~\ref{sec:validation} validates the implementation against the reference code. Sections~\ref{sec:gpu} and~\ref{sec:cpu} report performance on GPUs and CPUs, Section~\ref{sec:application} uses the Ta--V--Cr--W series to relate model level, accuracy and cost, Section~\ref{sec:diamond-vacancies} shows application example of 1000-atom MD on a 1 $\mu$s timescale  and Sections~\ref{sec:limitations} and~\ref{sec:conclusions} discuss limitations and conclude.

\section{Moment tensor formulation}\label{sec:formulation}
An MTP writes the total energy as a sum of atomic contributions, each depending only on the neighborhood of one atom. For atom $i$, let $\mathcal{N}_i$ contain the displacement vectors $\mathbf{r}_{ij}=\mathbf{r}_j-\mathbf{r}_i$ and species labels of all neighbors within the cutoff $R_{\rm cut}$ (see Fig.~\ref{fig:algorithm}). The total energy is
\begin{equation}\label{eq:energy}
E=\sum_{i=1}^{N_{\mathrm{at}}}E_i,\qquad E_i=\xi_{z_i}+\sum_\alpha\xi_\alpha B_\alpha(\mathcal N_i),
\end{equation}
where $z_i$ denotes the central species and $B_\alpha$ are rotation-invariant basis functions obtained by contracting moment tensors~\cite{R01,R02,R51},
\begin{equation}\label{eq:moments}
M_{\mu,\nu}(\mathcal N_i)=\sum_{j\in\mathcal N_i}g_\mu(r_{ij},z_i,z_j)\,\widehat{\mathbf r}_{ij}^{\otimes\nu},\qquad r_{ij}=|\mathbf r_{ij}|.
\end{equation}
Here $\widehat{\mathbf r}_{ij}=\mathbf r_{ij}/r_{ij}$ {is the unit vector from atom $i$ to atom $j$. Following the convention used in MLIP-3, we form tensor products of these unit vectors. Equivalently, using $\mathbf r_{ij}^{\otimes\nu}$ requires the radial factor $g_\mu(r)/r^\nu$.}

The model level $L$ sets the maximum level of the scalar basis functions retained in Eq.~\eqref{eq:energy}~\cite{R02,R03}. MLIP assigns each moment $M_{\mu,\nu}$ the level $2+4\mu+\nu$, where $\mu$ indexes the radial function and $\nu$ is the tensor rank. The level of a scalar contraction is the sum of the levels of its factors. For example, $M_{0,1}\!\cdot M_{0,1}$ has level $3+3=6$ and can enter the basis for $L\geq6$. Raising $L$ admits additional basis functions, which makes the potential more flexible but increases the cost of both evaluation and fitting.

In the multicomponent Chebyshev representation the radial function within the cutoff can be written as
\begin{equation}\label{eq:radial}
g_\mu(r,z_i,z_j)=\sum_{\beta=0}^{n_{\mathrm{rad}}-1}c^{(\beta)}_{\mu,z_i,z_j}T_\beta(x(r))(R_{\mathrm{cut}}-r)^2,
\end{equation}
with $x(r)=[2r-(R_{\min}+R_{\mathrm{cut}})]/(R_{\mathrm{cut}}-R_{\min})$ and zero interaction beyond $R_{\mathrm{cut}}$. Equation~\eqref{eq:radial} states the mathematical convention; file-specific normalization factors can be absorbed into the radial coefficients. The derivative acts on both the mapped polynomial and the cutoff envelope:
\begin{equation}
g_\mu'(r)=\sum_\beta c^{(\beta)}_{\mu,z_i,z_j}\left[\frac{dT_\beta(x(r))}{dr}(R_{\mathrm{cut}}-r)^2-2T_\beta(x(r))(R_{\mathrm{cut}}-r)\right].
\end{equation}
{Computing forces requires differentiating both the radial functions and the tensor products of unit vectors with respect to atomic coordinates. In Cartesian components, these tensor products contain coordinate powers multiplied by $r^{-\nu}$, so both factors must be differentiated.} For the repulsive Chebyshev basis, the polynomial values are frozen at $R_{\min}$ below that radius, their radial derivatives are zero, and the original separate repulsive term is retained.

{Once the neighbor sums have been evaluated, the moment tensors are available through their Cartesian components. The scalar basis functions are formed by multiplying and summing these components. For example, $M_{0,1}\cdot M_{0,1}$ is the sum of the squares of the three components of $M_{0,1}$. More complex contractions require several successive operations, and intermediate results can be reused in different basis functions.}

{These dependencies define a computational graph, which we call the contraction graph. Its nodes represent moment components and the intermediate and final values computed from them; its directed edges indicate which values are needed to compute each result. Evaluating the graph from the moment components to the scalar basis functions gives the quantities needed to calculate the site energy.}

{To compute forces, we apply the chain rule through these operations in reverse order, obtaining the derivative of the site energy with respect to each moment component. Let $v_k$ denote the value at node $k$, and let $\bar v_k=\partial E_i/\partial v_k$. For a multiplication $v_k=a_kv_pv_q$, where $a_k$ is a fixed coefficient, the derivatives are accumulated as
\begin{equation}\label{eq:reverse}
\bar v_p\mathrel{+}=a_kv_q\bar v_k,\qquad \bar v_q\mathrel{+}=a_kv_p\bar v_k.
\end{equation}}
Both contributions are retained when $p=q$; contracted sums retain their multiplicities. If $\mathbf g_{ij}=\partial E_i/\partial\mathbf r_{ij}$, its contributions are $+\mathbf g_{ij}$ to the force on the central atom and $-\mathbf g_{ij}$ to the force on the neighboring atom. Summing all local environments gives the many-body force without an additional pairwise factor of one-half. Many-body force and virial definitions must be consistent with this energy decomposition~\cite{R43}.

Two parts of this calculation determine how much work can run in parallel. Each moment component requires a sum over neighbors. {The contraction graph determines which operations depend on the results of others.} At a given model level, the number of stored moments and the work required for their contractions can vary with {the choice of basis functions and contraction graph}. The cost of the neighbor sums also depends on the local environment. For example, the level-24 carbon/nitrogen (C/N) training model considered below contains 581 moment components, about 36\,000 {product terms in its contraction graph,} and 866 linear coefficients. We therefore examine several {model levels and chemical systems to capture this variation in computational cost.} Reusing graph values can reduce arithmetic at the expense of additional live storage, as illustrated by related graph optimizations and efficient explicit-basis implementations~\cite{R21,R06}.

{The site energy and its derivatives depend on the same moment components, while moments with a common radial index $\mu$ share radial function values. Section~\ref{sec:implementation} describes how we reuse these quantities to accelerate energy and force calculations.}

\begin{table}[!htbp]\centering\small
\caption{Notation used in the formulation and performance analysis.}
\begin{tabularx}{\linewidth}{p{38mm}Y}\toprule
Symbol & Definition\\\midrule
$N_{\mathrm{at}}$, $\mathcal N_i$ & Atom count and neighborhood of atom $i$\\
$\mathbf r_{ij}$, $r_{ij}$ & Neighbor displacement and its magnitude\\
$z_i$, $\xi_{z_i}$, $\xi_\alpha$ & Species, species constant and energy coefficients\\
$B_\alpha$, $M_{\mu,\nu}$ & Scalar basis function and moment tensor\\
$L$ & Maximum level of a scalar basis function in the model\\
$R_{\mathrm{cut}}$, $R_{\min}$ & Cutoff and lower radial-mapping endpoint\\
$T_\beta(x(r))$, $n_{\mathrm{rad}}$ & Mapped Chebyshev polynomial and radial-basis size\\
$n=|\mathcal{N}_i|$ & Number of neighbors of atom $i$\\
$\bar v_k$, $\mathbf g_{ij}$ & Energy derivative of a graph value and neighbor displacement\\
$c$, $R_{\mathrm{MD}}$, $S$ & Time per atom per MD step, throughput in atom-steps per second and speedup at fixed model, size and device\\\bottomrule
\end{tabularx}
\end{table}

\section{Accelerating MTP evaluation and fitting}\label{sec:implementation}
\begin{figure}[!t]\centering
\includegraphics[width=\linewidth]{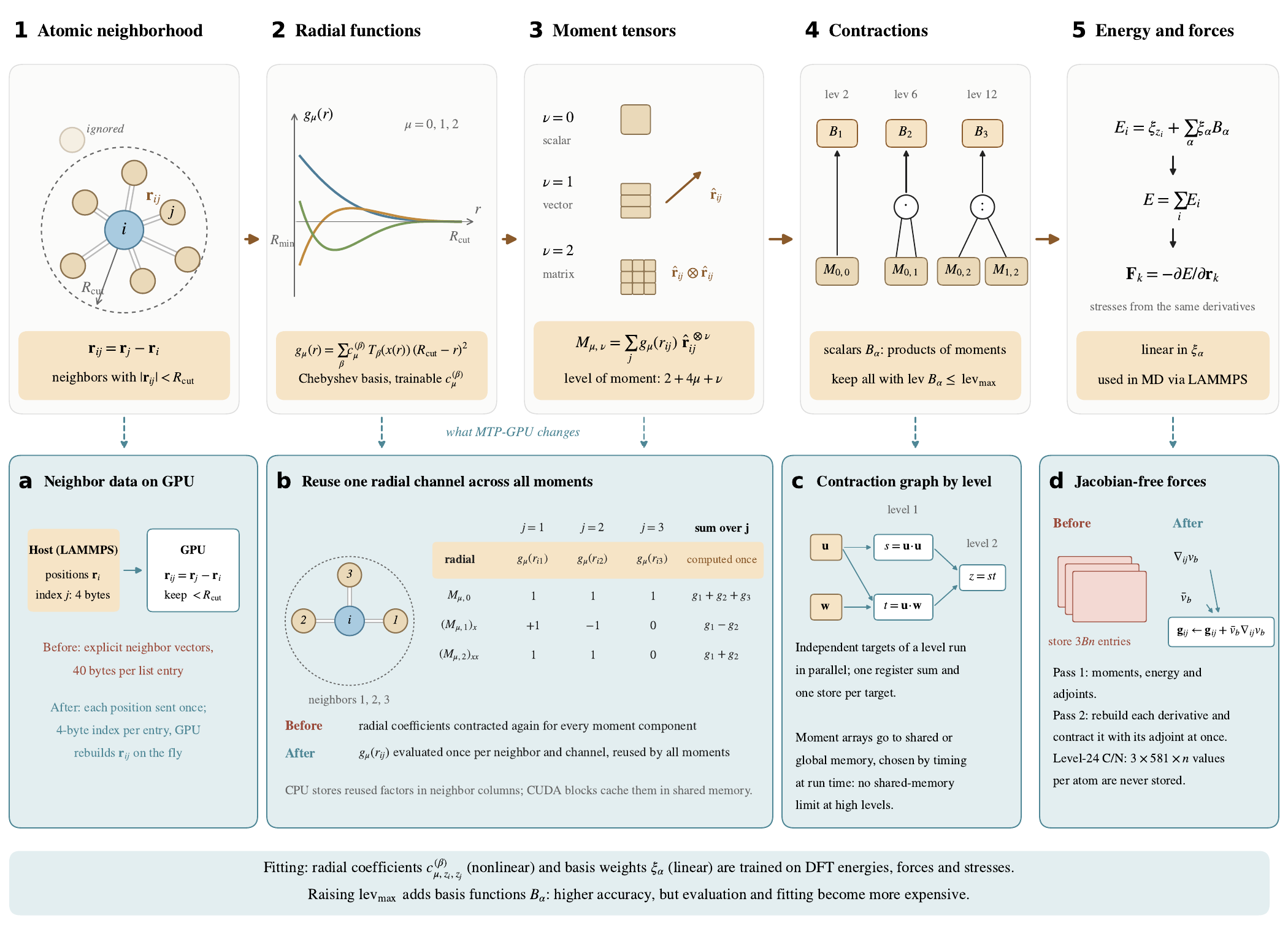}
\caption{Moment tensor potential evaluation and its implementation in MTP-GPU. The upper row follows one atomic neighborhood from the cutoff through radial functions, moment tensors and scalar contractions to the site energy and forces. The lower panels show (a) reconstruction of neighbor displacements on the GPU, (b) reuse of a radial channel across moments, (c) parallel evaluation of independent contraction targets and runtime selection of moment storage, and (d) force accumulation in a second neighbor pass without storing the moment Jacobian. The levels assigned to basis functions in step~4 determine which functions enter the model. The levels in panel~(c) specify the order in which dependent contractions are evaluated. We used Claude Fable 5.2 (Anthropic) to help write the script that draws this diagram.}\label{fig:algorithm}
\end{figure}

An interatomic force evaluation revisits the same neighborhood as it forms moments, contracts them into the site energy and differentiates that energy. MTP-GPU reduces the cost of these visits with four changes, placed on the MTP pipeline in Fig.~\ref{fig:algorithm} and described in the same order below: neighbor displacements are rebuilt on the GPU from atom positions and indices (Fig.~\ref{fig:algorithm}(a), Section~\ref{sec:lammps}), radial functions are computed once per neighbor and shared by all moments (Fig.~\ref{fig:algorithm}(b), Section~\ref{sec:radial-reuse}), independent contractions are evaluated in parallel with run-time placement of the moment arrays (Fig.~\ref{fig:algorithm}(c), Section~\ref{sec:gpu-graph}), and forces are accumulated in a second neighbor pass without storing the moment Jacobian (Fig.~\ref{fig:algorithm}(d), Section~\ref{sec:twopass}). Section~\ref{sec:gpu-fitting-method} explains how the loss gradient and least-squares assembly of the fit are moved to the GPU, and Section~\ref{sec:fp32-method} introduces an optional single-precision mode. We implement these operations in MLIP-3 for non-magnetic MTPs with Chebyshev or repulsive Chebyshev radial bases~\citep{SW_MLIP3,SW_MTPGPU}. %

\subsection{Passing neighbor data from LAMMPS to the GPU}\label{sec:lammps}
Every evaluation starts from neighbor displacements. In MD, these must be supplied by LAMMPS on the host at every step, so the amount of data sent per neighbor-list entry matters as much as the arithmetic that follows (Fig.~\ref{fig:algorithm}(a)). The \texttt{mlip} pair style enables GPU evaluation with \texttt{gpu=true}. One MPI rank drives one GPU. In two-GPU runs, LAMMPS spatial decomposition assigns one rank to each GPU; the engine exchanges ghost atoms through host-side MPI communication, and each rank evaluates its own sites. Neighbor-list construction and time integration remain on the host. Figure~\ref{fig:algorithm}(a) shows how the direct LAMMPS interface reuses atom positions across neighbor-list entries. Each evaluator call transfers positions and types of local and ghost atoms, site offsets and center indices, and one packed integer neighbor index per list entry. These are full neighbor lists built on the host. Both MTP-Kokkos GPU styles also request full lists, despite the \texttt{neigh half} package setting they require, but build them on the device~\citep{SW_MTPKokkos}. Periodic images are already represented by LAMMPS ghost coordinates. The general configuration path additionally transfers a packed lattice shift when reconstructing periodic images; it uses explicit neighbor vectors if that reconstruction is unsuitable.

Persistent pinned buffers stage transfers on one copy stream, with four compute streams processing chunks as their input events complete. The output comprises per-site energies, local/ghost forces and the virial tensor. In the positions path, the neighbor payload is 4 bytes per index, or 8 bytes with a lattice shift, rather than the explicit-vector payload of 40 bytes. Coefficients and graph tables are uploaded when the potential is initialized. The LAMMPS loop time includes host computation and data transfers as well as GPU force evaluation~\citep{R39,R30}. %

\subsection{Computing radial functions once per neighbor}\label{sec:radial-reuse}
Once the displacements are on the device, the evaluator forms the moments. Every {moment component} of a neighborhood is a sum over the same neighbors, and all {moment components} with the same radial index $\mu$ use the same radial function $g_\mu$ (Fig.~\ref{fig:algorithm}(b)). For a {moment component} indexed by $(\mu,a_x,a_y,a_z)$, let $k=a_x+a_y+a_z$, which plays the role of the rank $\nu$ in Eq.~\eqref{eq:moments}. Its neighbor contribution is
\begin{equation}\label{eq:cartmoment}
q_{\mu k}(r)\,x^{a_x}y^{a_y}z^{a_z},\qquad
q_{\mu k}(r)=g_\mu(r)r^{-k}.
\end{equation}
Figure~\ref{fig:algorithm}(b) illustrates radial reuse for three neighbors along $+x$, $-x$ and $+y$. All three contribute to the scalar moment. For the vector $x$ component, the first two enter with opposite signs, while for the tensor $xx$ component they enter with the same sign. Only the angular factor changes. The evaluator first computes the Chebyshev basis and its derivatives at the actual neighbor distance, then contracts the radial coefficients once per radial channel. The CPU evaluator reuses the per-neighbor radial factors
\begin{equation}\label{eq:radcache}
q_{\mu k}=g_\mu r^{-k},\qquad
h_{\mu k}=\frac{1}{r}\left(g_\mu' r^{-k}-\frac{kq_{\mu k}}{r}\right)
\end{equation}
across {moment components} with the same $(\mu,k)$. The repulsive basis uses the same below-$R_{\min}$ convention as the general evaluator. The same per-neighbor radial values also enter the force calculation of Section~\ref{sec:twopass}.

\subsection{Evaluating the contraction graph in parallel}\label{sec:gpu-graph}
Section~\ref{sec:radial-reuse} reduces the arithmetic per neighborhood. On the GPU, this work must also be distributed across threads. The default evaluator uses FP64 for coefficients, coordinates, radial quantities, moments, derivatives, forces and virials. Section~\ref{sec:fp32-method} specifies which operations change in single precision. To distribute the neighborhood work, the main kernel assigns one block to one atomic neighborhood at a time, using 128 threads on the devices in the main comparison. Threads first traverse neighbors to reconstruct displacements, apply the cutoff while preserving order, and evaluate radial functions. In the FP32 table variants, each block computes the powers of $1/r$, $x$, $y$ and $z$ once per neighbor and keeps them in shared memory when the neighborhood fits the cache. Other variants, and neighborhoods that exceed that capacity, reconstruct the powers for each {moment component}. Next, the threads process distinct {moment components} and sum the neighbor contributions to each moment in the same order as the CPU evaluator.

The neighbor sums are independent for different {moment components}, but the contractions depend on one another, so the graph needs a schedule. The graph contains parallel work even within a single site. In Fig.~\ref{fig:algorithm}(c), $s=\mathbf{u}\cdot\mathbf{u}$ and $t=\mathbf{u}\cdot\mathbf{w}$ depend only on the two vector moments. Grouping terms by target allows the two dot products to run concurrently, with one store per target. The product $st$ belongs to the next dependency level. These dependency levels order the evaluation and are distinct from the model level $L$ of Section~\ref{sec:formulation}. Within each level, threads process distinct target {nodes} and apply the terms for each target in their original order, with block barriers separating successive levels. Reverse propagation follows the corresponding reverse schedule; graphs that fail the scheduling checks instead use {serial evaluation of the contraction graph} on thread zero. After this propagation, threads traverse the neighbors again to reconstruct coordinate derivatives and contract them with the moment adjoints, derivatives of the site energy with respect to one moment component, as described in Section~\ref{sec:twopass}.

\label{sec:variant-selection}The placement of the moment arrays is the second part of this change. Evaluating the graph by dependency level requires the moment values and adjoints of a site to be accessible to all threads of its block. For high-level models these arrays become the largest per-block allocation, so where they are stored decides whether the block kernel can run at all (Fig.~\ref{fig:algorithm}(c)). In FP64, the six block variants are \texttt{shared}, \texttt{shared8}, \texttt{shared6}, \texttt{global}, \texttt{global8} and \texttt{global6}. Shared variants place moment values and adjoints in shared memory. Global variants store those two arrays in a workspace slot for each block of a fixed grid, whose blocks loop over successive sites. The suffixes 8 and 6 select \texttt{\_\_launch\_bounds\_\_} specializations targeting eight or six resident blocks of 128 threads; they constrain register allocation but do not guarantee this occupancy at every model size. Radial and geometry arrays remain in shared memory in both families.

For $K$ radial channels, $M$ moment slots and a neighbor-list capacity $n_{cap}$, the FP64 dynamic shared-memory allocation is
\begin{equation}\label{eq:sharedbytes}
S_{\mathrm{sh}}=8\big[(4+2K)n_{cap}+2M+12\big]+8n_{cap}\quad\text{bytes}.
\end{equation}
The final $8n_{cap}$ bytes hold two integer arrays. The part that grows with the contraction graph is the storage for moment values and adjoints. The global variants omit the $2M$ term from shared memory and allocate $2M$ doubles per block per compute stream. A separate static warp-count buffer also contributes to the launch limit. Global placement removes this moment-dependent shared-memory bottleneck at the cost of global accesses and workspace. The distributed level-16 template has $K=4$, eight radial-basis functions, {130 moment components}, 350 moment slots and 969 {product terms}. These structural counts describe that template; level alone does not uniquely identify the work of an arbitrary fitted potential. Supplementary Section~11 gives the array and source map.

Moving the moment arrays to global memory frees shared memory for other blocks, but each access then uses the global workspace. We time the eligible variants on the actual potential to decide which placement pays off. The first eligible call allocates buffers and is excluded from timing. After that, each valid candidate is timed once, and candidates within a factor of 1.25 of the best time are eligible for a second call. Selection uses the minimum observed complete evaluator-call wall time per site. Calls with fewer sites than eight times the device's multiprocessor count are not timed; for them, the resident-block configuration is chosen from the site count and the contraction {graph} is scheduled by term count within each dependency level. The resulting choice is cached per process, device, block size and potential fingerprint, including sizes and coefficients, so it can be reused in later LAMMPS setup calls. This internal procedure is separate from the independent benchmarking protocol described in Section~\ref{sec:methods}.

The global grid uses the device occupancy query with a reference capacity of 128 neighbors; actual chunk capacity is checked before every launch. If a shared candidate does not fit, automatic mode tries a global candidate, retaining the fastest timed global choice after selection. If no block variant fits, or if the radial-basis size exceeds 32 or the maximum coordinate-power table exceeds 16 entries, evaluation falls back to a thread-per-site implementation compiled from the same scalar core as the CPU evaluator. Buffers persist between calls and grow only when required.

\subsection{Computing forces without storing the moment Jacobian}\label{sec:twopass}
To compute forces, we need the derivatives of the moments with respect to each neighbor displacement (Fig.~\ref{fig:algorithm}(d)). The first pass over neighbors forms the {moment components}. A forward traversal of the contraction graph then gives the site energy, and a reverse traversal gives its derivatives with respect to those moments (the adjoints). At this point each force contribution can be completed independently. On a second pass over neighbors, we reconstruct the coordinate derivatives of Eq.~\eqref{eq:cartmoment}, multiply them by the adjoints and add their contributions directly to the force. This avoids writing and reading a Jacobian of $3Bn$ values for $B$ {moment components} and $n$ neighbors.

What makes the second pass economical depends on the processor. The CPU stores coordinate powers and the $(\mu,k)$ factors in Eq.~\eqref{eq:radcache} in contiguous columns (Section~\ref{sec:cpu-implementation}). A CUDA block keeps radial-channel values and derivatives and reconstructs the rank-dependent factors. The FP32 table variants (Section~\ref{sec:fp32-method}) also keep coordinate powers when the neighborhood fits in the cache.

On the GPU, the neighbor-force contributions are accumulated through FP64 atomics. Contributions to the force on the central atom are first reduced within warps and accumulated within the block before atomic addition, while a subsequent reduction kernel combines the per-site virials. These accumulation procedures permit last-bit differences from the CPU and between GPU calls because of atomics and floating-point contraction; FP64 arithmetic alone does not imply bitwise identity.

We used Claude Fable 5.2 (Anthropic) to generate code for the CUDA evaluation kernels. We checked the resulting implementation against the double-precision CPU reference using the energy, force and pressure comparisons described in Section~\ref{sec:validation}.

\subsection{Fitting potentials on the GPU}\label{sec:gpu-fitting-method}
The changes above accelerate a single evaluation of energies and forces. Fitting repeats such evaluations many times: it evaluates many trial coefficient sets on the same configurations. One MPI rank per group, the leader, gathers the configurations from the other ranks on the node and keeps their geometry on the GPU across evaluations. A forward kernel evaluates energies, forces and stresses. After this, the ranks form weighted loss derivatives with the existing host routines, and the leader gathers them for the coefficient-gradient kernel. Coefficients, scaling and radial limits are refreshed at each evaluation, while dataset fingerprints detect changes in geometry or in the selected training configurations. Per-block gradient contributions and training force/stress outputs use fixed-order reductions, distinguishing this path from the atomic force scatter used for inference.

Accelerating the loss gradient leaves a second expensive operation in a large fit. For least squares we construct the energy, force and stress rows for the linear coefficients and assemble the weighted normal matrix and right-hand side on the GPU. The small linear-system solve and the existing MPI reduction remain on the CPU. In the level-24 C/N example, this involves 866 linear coefficients and derivative propagation over about 5000 moment slots and 36\,000 {product terms in the contraction graph}. FP64 tiled symmetric-rank-update and matrix--vector kernels perform the assembly without a cuBLAS dependency. The Al and Mo fits use CPU least squares, while the C/N experiment compares CPU and GPU assembly. For MD, the evaluator selects a shared- or global-memory kernel at run time (Section~\ref{sec:variant-selection}).

\subsection{Running MD in single precision}\label{sec:fp32-method}
Double precision is the default for MD and fitting. An experimental mixed-precision fitting build is evaluated in Section~\ref{sec:gpu-fitting}. For MD, the optional single-precision mode (\texttt{precision=fp32}) is a mixed-precision scheme. It evaluates each atomic neighborhood in single precision, including the per-neighbor radial factors, {moment components}, contraction {graph} and coordinate derivatives. Positions come from LAMMPS in double precision, and each neighbor vector is rounded once when the kernel starts. The site-energy sum starts from the species constant and stays in double precision. Total energy, force scatter to neighbors and the final virial accumulation also use FP64, while the local reductions for the force on the central atom and for the virial use FP32 before conversion.

Changing the value type in the block-kernel template also changes how much work can reside on the device at once. In single precision a thread needs 32--56 registers instead of 64. The lower register demand permits variants targeting 12 or 16 resident blocks of 128 threads, in addition to the FP64 targets; actual residency also depends on the device and shared-memory use. Shared-memory FP32 variants can also retain the neighbor-power cache described in Section~\ref{sec:gpu-graph}. The residency variants have shared- and global-memory forms, and the runtime selection of Section~\ref{sec:variant-selection} chooses among them. On CPUs, the single-precision path is a reference implementation without the optimized {evaluation of the contraction graph} and runs about half as fast as the FP64 path, so it serves primarily for accuracy checks. Release builds use FP64 for fitting, active-learning selection and extrapolation control.

\section{Benchmark methodology}\label{sec:methods}
\subsection{Hardware and software}
We compared MTP-GPU with both GPU variants of MTP-Kokkos by measuring the LAMMPS loop time for the same MD systems on A100 80 GB PCIe, H200 NVL and RTX 4500 Ada GPUs (Table~\ref{tab:hardware}). We used one MPI rank per GPU for MTP-GPU and repeated the FP64 calculations on two devices of the same type on a single node. For the CPU comparison we used dual-socket AMD EPYC 9554 nodes (Zen 4, $2\times64$ cores) with one MPI rank per physical core. The runs on 32--128 cores had exclusive use of a node. The runs on one and 16 cores shared an H200 node equipped with the same CPU. Supplementary Section~3 describes the earlier development measurements on Xeon nodes.

\begin{table}[!htbp]\centering\small
\caption{Benchmark hardware. GPU memory is device capacity; the H200 entry gives the nominal NVL capacity. Host allocations for fitting are stated with each experiment.}\label{tab:hardware}
\begin{tabularx}{\linewidth}{p{25mm}Yr}\toprule
Resource & Configuration and role & Memory (GB)\\\midrule
CPU nodes & $2\times$ AMD EPYC 9554 (Zen 4), 128 cores/node; CPU MD & ---\\
A100 80 GB & PCIe; EPYC 7763 host; one- and two-GPU runs & 80\\
H200 & NVL; EPYC 9554 host; one/two GPUs and fitting & 141\\
RTX 4500 Ada & EPYC 7V12 host; one- and two-GPU runs & 24\\
\bottomrule
\end{tabularx}
\end{table}

We used LAMMPS 22 July 2025 update 1~\citep{SW_LAMMPS_update1} throughout the GPU comparison because MTP-Kokkos requires this release. Table~\ref{tab:software-builds} identifies the public MTP-GPU release~\citep{SW_MTPGPU} and the MTP-Kokkos revision used for comparison~\citep{SW_MTPKokkos}. We compiled both codes with GCC 11.5 and CUDA 12.9. MTP-GPU used Intel MPI 2021.17 on all three GPU models. The one-GPU MTP-Kokkos runs used serial LAMMPS with Kokkos 4.6.2. We tested both pair styles, \texttt{mtp/small/kk} (one block per atom, BP) and \texttt{mtp/kk} (one thread per atom, TP), with the run options \texttt{-k on g 1 -sf kk -pk kokkos newton on neigh half}. At the tested commit, the Kokkos pair style requires \texttt{newton on} and explicitly rejects \texttt{neigh full}~\citep{SW_MTPKokkos}. Chunking was either disabled or limited to 131\,072, 32\,768, 16\,384 or 8192 atoms, with smaller chunks used when memory ran out; the per-launch values are included in the timing data.

On EPYC we compiled the MTP-GPU CPU evaluator and the MTP-Kokkos CPU pair style into a single MPI executable using the same LAMMPS update, GCC 11.5, Intel MPI 2021.17 and MKL. We built MLIP-2 and its LAMMPS interface~\citep{SW_MLIP2} from source with the same compiler and LAMMPS release. MTP-GPU uses FP64 by default for MD and fitting. The benchmark includes the optional single-precision MD mode (Section~\ref{sec:fp32-method}) and a separate mixed-precision development build for the level-24 C/N fit (Section~\ref{sec:gpu-fitting}).

\begin{table}[!htbp]\centering\small
\caption{Software builds and the measurements to which they apply.}\label{tab:software-builds}
\begin{tabularx}{\linewidth}{p{31mm}p{20mm}Y}\toprule
Name & Commit & Used for\\\midrule
Release build & \texttt{b9beadb} & Public release source~\citep{SW_MTPGPU}; all GPU MD timing comparisons in FP64 and FP32 on one and two GPUs (Tables~\ref{tab:medians}--\ref{tab:fp32}); EPYC CPU MD (Table~\ref{tab:epyc})\\
Development build & \texttt{e182d95} & Al/Mo fits (Section~\ref{sec:gpu-fitting}); GPU profiles before runtime selection (Fig.~S4); CPU development benchmarks (Supplementary Section~3)\\
Ta--V--Cr--W fitting build & \texttt{92df8ee} & Training runs (Table~\ref{tab:alloy})\\
MLIP-3 upstream base & \texttt{7fe598d} & Starting point of MTP-GPU~\citep{SW_MLIP3}\\
MLIP-2 & \texttt{3bddf547} & Source-built EPYC CPU reference~\citep{SW_MLIP2}\\
MTP-Kokkos & \texttt{dad4365} & Comparator~\citep{SW_MTPKokkos}\\\bottomrule
\end{tabularx}
\end{table}

\subsection{Systems and simulation settings}
We chose three sets of potentials to examine how MD cost varies with cell size and model level (Table~\ref{tab:systems}): one for pure metals (Al and Mo), one for crystalline Si, amorphous Si and $\alpha$-quartz and one for a high-entropy alloy (Ta--V--Cr--W). For Al and Mo we replicated the simulation cells while keeping the published level-16 MTP for each metal fixed~\citep{R02}. For Si and SiO$_2$ we used the unified Si--O potentials of Zongo et al.~\citep{Zongo2024} 
available in the directory of the \texttt{MTPu} repository. These potentials have a common cutoff of 5.7 \AA\ and span levels 18--26. We relaxed crystalline Si and SiO$_2$ (quartz) with the level-26 potential and replicated amorphous Si from the published 4096-atom structure~\citep{Zongo2025} to required size. All three materials use the two-species potential, although only quartz contains oxygen. Finally, we fitted seven models of Ta--V--Cr--W at levels 4--28. This series allows us to compare the cost of each additional level with its effect on prediction errors for the same test configurations (Section~\ref{sec:application}).

\begin{table}[!htbp]\centering\small
\caption{Main MD workloads. Lattice parameters are in \AA. $N_{\mathrm{at}}$ denotes the tested atom-count range.}\label{tab:systems}
\begin{tabularx}{\linewidth}{p{22mm}p{15mm}p{18mm}Y}\toprule
System & Level & Cutoff (\AA) & Structure and size\\\midrule
Al & 16 & 5.5 & fcc, $a=4.05$; 500 to 500\,000 atoms; about 42 neighbors\\
Mo & 16 & 5.0 & bcc, $a=3.16$; 432 to 500\,094 atoms; 26 neighbors\\
c-Si & 18--26 & 5.7 & $a=5.469$; 512 to 262\,144 atoms\\
$\alpha$-quartz & 18--26 & 5.7 & $a=5.059$, $c=5.564$; 72-atom orthogonal seed; 576 to 124\,416 at level 26\\
a-Si & 26 & 5.7 & ARTn structure; 4096, 32\,768 and 110\,592 atoms\\
Ta--V--Cr--W & 4--28 & 5.0 & Equiatomic random bcc, $a=3.097$; 16\,000 and 128\,000 atoms; 26 neighbors\\\bottomrule
\end{tabularx}
\end{table}

We integrated all Al, Mo, Si--O and Ta--V--Cr--W benchmark trajectories in the NVE ensemble with a 1 fs time step. We initialized velocities at 600 K, corresponding to approximately 300 K after equilibration. The neighbor-list skin was 1.0 \AA, and LAMMPS checked at every step whether the list needed rebuilding~\citep{R49,R38}.

\subsection{Timing and comparison rules}\label{sec:timing}
On both GPUs and CPUs we measured the elapsed wall time for the LAMMPS time-stepping loop, including neighbor-list construction, force evaluation, communication and time integration. LAMMPS excludes initialization and setup from this timer. We targeted approximately 30 s on CPUs and 15--20 s on GPUs, with a five-minute cap for GPU runs. If $t_{\mathrm{loop}}$ is the elapsed time for $n_{\mathrm{step}}$ steps, the time per atom per MD step and the throughput are
\begin{equation}\label{eq:cost}
c=\frac{10^6t_{\mathrm{loop}}}{N_{\mathrm{at}}n_{\mathrm{step}}},\qquad R_{\mathrm{MD}}=\frac{10^6}{c},
\end{equation}
where $c$ is in \costunit\ and $R_{\mathrm{MD}}$ in atom-steps/s. At a 1 fs time step, simulated ns/day equals $86400/(cN_{\mathrm{at}})$.

For each GPU, model and system size, we timed five independent launches of each implementation and used the median loop cost. MTP-GPU and both MTP-Kokkos variants were timed in separate five-launch campaigns on the same GPU models and node types, with the same driver and LAMMPS release; unrelated jobs could share the node. Before timing, each MTP-GPU launch compared energies, forces and pressure for 21 model and structure families in both precisions with the FP64 CPU path on fixed coordinates (Section~\ref{sec:validation}). For a matched GPU condition we define the speedup over the faster MTP-Kokkos variant,
\begin{equation}\label{eq:speedup}
S=\frac{\min(c_{\mathrm{Kokkos,BP}},c_{\mathrm{Kokkos,TP}})}{c_{\mathrm{MTP-GPU}}},
\end{equation}
selecting that variant separately for each model, size and device. Each cost in Eq.~\eqref{eq:speedup} is a five-launch median; $S$ is a ratio of those medians, not the median of paired per-launch ratios. Values $S>1$ favor MTP-GPU, and $S<1$ favor MTP-Kokkos. We keep both comparator variants in the source data.

For the two-GPU measurements, we used the same inputs and timing procedure, with one MPI rank per GPU and step counts calibrated separately for each launch. On A100, one- and two-GPU launches alternated within one Slurm job, which was resumed after preemption; on H200 and RTX 4500 Ada they ran in separate jobs. All MTP-GPU launches used the same release executable. Two-GPU speedups are ratios of the one- and two-GPU medians.

CPU timings were single runs following warm-up and calibration, with the MPI launcher pinning ranks to cores; two independent FP64 runs of our CPU evaluator agree with a median ratio of 0.9997. CPU points exceeding 11\,000 atoms per core were skipped, with a stricter 2000-atom limit for Si--O level 26. Missing observations were not assigned zero cost or interpreted as evidence of insufficient device memory.

In discussing these measurements, we distinguish variation across conditions from run-to-run uncertainty~\citep{R15}. We calculate medians and ratios from the exported launch timings and round only for display. We flag a series when its slowest launch takes more than 1.05 times as long as its fastest. Medians and ranges for the larger Al and Mo workloads summarize six different system sizes, after taking the five-launch median for each code at each size. In FP64, the median relative timing spread (maximum divided by minimum minus one) for MTP-GPU is 0.25--0.42\% for every device and GPU count. Runtime kernel selection can, however, differ between launches and, on two GPUs, between the ranks of one launch. In 10 of the 62 one-GPU FP64 series on H200, one of the five launches selected a variant that was 20--25\% slower; the largest spread, 39\%, occurs in a two-GPU series on A100. A single slow launch does not determine a five-launch median, and the reported ranges include these observations. The data files give all five timings, their median, minimum and maximum, with Slurm job identifiers and anonymized node identifiers where recorded. Supplementary Table~S2 gives the median and range for each case in which MTP-Kokkos is faster. Cost-plot error bars span the observed minimum and maximum. For speedup plots, we hold the median-selected Kokkos variant fixed and use the conservative bounds $[c_{K,\min}/c_{M,\max},\,c_{K,\max}/c_{M,\min}]$, where $K$ and $M$ denote that comparator and MTP-GPU. These bounds describe the spread obtained by combining extrema from separate campaigns. They have no assigned confidence level.

We plotted the benchmark data with Python and Matplotlib. We used Claude Fable 5.2 (Anthropic) to help write the plotting scripts, which accompany the timing data.

\subsection{Fitting protocol and error metrics}\label{sec:fitting-protocol}
We performed three sets of fits and calculated the corresponding performance for both speed and accuracy. We fitted level-16 Al and Mo potentials to measure end-to-end training times for standard models. For the level-24 carbon--nitrogen (C/N) potential, we compared original MLIP-3 on one EPYC 9554 socket with three H200 configurations spanning CPU and GPU least-squares assembly and two precision settings. All C/N runs used the same 476 diamond configurations, including structures with nitrogen defects. The seven Ta--V--Cr--W fits in Section~\ref{sec:application} quantify how prediction error and MD cost vary with model level.

The Al and Mo fitting calculations used the published training sets and initially untrained level-16 models~\citep{R02}. Unless stated otherwise, the energy/force/stress weights were 1/0.01/0.001, with 75 pre-training iterations and a maximum of 1000 main BFGS algorithm iterations. MTP-GPU and the reference codes compared in Supplementary Section~4 were each run with their own default initialization, and fits using random initialization are identified separately. The timed BFGS phase includes pre-training, whereas the reported time per iteration refers only to main iterations. The C/N fitting runs used 250 main BFGS iterations. The FP64 H200 runs used 12 rescaling trials. GPU fits used eight host ranks, except for C/N with CPU least-squares assembly, which used 48.

We evaluated all fitting errors with MLIP-3 \texttt{check\_errors}. For energy, we report the root-mean-square error (RMSE) of the energy per atom across configurations, in meV/atom. For forces, we report the square root of the mean squared norm of the atomic force error, in eV/\AA. For the same atoms and weights, this vector RMSE is $\sqrt{3}$ times the RMSE over individual Cartesian components. Al was evaluated on its training set, while Mo also has a test set.

Fitting retains the upstream normalization by the MPI-padded configuration count, so a change in rank count can affect both the objective scale and summation order, with consequences for line search and stopping. The H200 C/N runs used a padded count of 480 configurations. The 64-rank original MLIP-3 baseline used 512. We nevertheless compare fitting times together with initialization, stopping conditions and achieved training and test errors. The development-era CPU fitting comparisons are presented in Supplementary Section~4.

\section{Validation against the reference implementation}\label{sec:validation}\label{sec:agreement}
Before comparing execution times, we checked that the different implementations give the same results for a given potential (Table~\ref{tab:validation}). We first compare MD observables and forces in double precision, then the gradients used in fitting, and finally the effect of the optional single-precision mode.

\subsection{Molecular dynamics in double precision}
We compared thermodynamic output from short NVE runs started from identical configurations (Table~\ref{tab:validation}). For Al and Mo, the MTP-GPU GPU path, MLIP-2, and both MTP-Kokkos GPU variants agreed with the MTP-GPU CPU reference to all 12 printed significant digits in temperature, potential energy, total energy, and pressure over 20 steps. On EPYC, the three CPU implementations also agreed to this precision for both metals at one and 16 MPI ranks. For Si--O and Ta--V--Cr--W, we compared the same observables over ten steps. They agreed to the printed precision except for pressure in crystalline Si at levels 20 and 24, where the largest relative difference was $1.8\times10^{-12}$.

For the release build we checked the quantities entering the dynamics directly on fixed coordinates before each timing run (Section~\ref{sec:timing}). On all three GPU models, with both one and two ranks, the FP64 differences from the CPU reference satisfied the energy, force and pressure tolerances. Their absolute terms were $10^{-9}$ eV/atom, $10^{-7}$ eV/\AA\ and $10^{-4}$ bar, respectively. Supplementary Table~S18 gives the relative terms as well.

\begin{table}[!htbp]\centering\small
\caption{Implementation checks. Thermodynamic and training checks predate the release timing campaign; the release pre-timing and single-precision checks are listed separately. Zero discrepancy refers to the stated output precision.}\label{tab:validation}
\begin{tabularx}{\linewidth}{>{\raggedright\arraybackslash}p{25mm}>{\raggedright\arraybackslash}p{28mm}Y}\toprule
System/check & Extent & Agreement\\\midrule
Al and Mo & 20 NVE steps & 12-digit thermodynamic output; MTP-GPU CPU/GPU, MLIP-2 and both MTP-Kokkos GPU variants, with corresponding EPYC CPU checks\\
Si--O & 10 NVE steps & 12-digit output, except near-zero pressure; c-Si levels 18--24 and c-Si/quartz/a-Si at level 26\\
Ta--V--Cr--W & 10 NVE steps & 1024-atom checks, levels 4--24; level 28 on H200; Kokkos excludes unsupported level 4\\
Pre-benchmark checks & 21 families; one and two ranks on three GPU models & FP64 CPU reference; energy, force and pressure tolerances in Table~S18; both precisions pass\\
CPU evaluator & 9 potential and configuration pairs & Zero discrepancy from the original general loop; separate force dumps identical at \texttt{\%.17g}\\
Training gradient & Code-level comparison & Random energy/force/stress weights; array-scaled maximum differences given in Section~\ref{sec:val-training}\\
Single precision & Ta--V--Cr--W L4--28, C/N L24, Si--O L18--26; 50 ps NVE & CPU: energy $\leq0.0053$ meV/atom, force-component RMS $\leq0.016$ meV/\AA; GPU: energy $\leq0.007$ meV/atom and maximum absolute force-component difference $\leq0.12$ meV/\AA; drift values in Table~S17\\\bottomrule
\end{tabularx}
\end{table}

\subsection{Gradients for fitting}\label{sec:val-training}
Fitting relies on derivatives of the loss with respect to the potential coefficients rather than on forces alone, so we checked these gradients separately. For coefficient-gradient checks we use $\delta_\infty=\max_j|a_j-b_j|/\max_j|b_j|$, with a nonzero reference scale. Randomly weighted energy/force/stress tests of the regrouped CPU gradient give $4\times10^{-16}$ to $3\times10^{-14}$ on six non-magnetic potential/configuration pairs; the magnetic fallback gives zero difference. GPU training checks include a level-24 C/N set of 863 atoms on A100, with relative differences of $2.0\times10^{-14}$ in the gradient, $1.2\times10^{-14}$ in force components and $6.7\times10^{-14}$ in stress components. These dimensionless quantities use separate reference scales for each array and are not absolute force errors in eV/\AA. Supplementary Table~S15 records their scope. Weighted least-squares matrix/vector checks give maximum differences relative to the largest reference element of $10^{-15}$ to $1.4\times10^{-14}$.

\subsection{Single precision}
The checks above confirm agreement to round-off in double precision. Single precision changes the arithmetic deliberately, so the question is whether its errors are small compared with the errors of the potential itself. To determine the scale of the error introduced by single precision, we evaluated the same configurations in both precisions before the final timing campaign. We used 1455 configurations for models of Ta--V--Cr--W spanning levels 4--28, 476 configurations for the level-24 C/N model and the test sets for the level-18 to level-26 Si--O models. On the CPU, the largest differences were 0.0053 meV/atom in energy, 0.016 meV/\AA\ in force-component RMS and 0.34 meV/\AA\ for an individual force component. The largest GPU differences relative to the double-precision CPU evaluator were 0.007 meV/atom in energy and 0.12 meV/\AA\ for an individual Cartesian force component. The precision test kept the coefficients of a previously fitted C/N potential fixed. Its errors against the reference data were 5.5 meV/atom in energy and 217 meV/\AA\ RMS per Cartesian force component, three to four orders of magnitude larger than the numerical differences. Section~\ref{sec:gpu-fitting} reports the errors of new fits on the same 476 configurations.

We also tested how these differences accumulate along a trajectory. In four 50 ps NVE runs (Supplementary Table~S17), the FP32 drift magnitude does not exceed that of the unperturbed FP64 trajectory; changing the last digit of the initial velocities also changes the measured drift. Across the saved frames of the four trajectories, the largest absolute FP32--FP64 difference in any Cartesian force component was approximately $1.0\times10^{-4}$ eV/\AA. The RMS pressure difference was below 0.8 bar in each run. The single-precision energy carries noise of a few $\mu$eV per atom, so line searches that compare energies cannot resolve small steps: conjugate-gradient minimization stalls, whereas the fast inertial relaxation engine (FIRE) converges to $10^{-3}$ eV/\AA\ in the same number of iterations as in double precision. We therefore recommend the mode for MD and FIRE relaxation only.

The codes agree to the precision and tolerances reported above for the quantities and configurations we checked. The physical accuracy of the fitted potential remains a separate question~\citep{R14,R16}.

\section{Performance on GPUs}\label{sec:performance}\label{sec:gpu}

In this section we analyze the performance of MTP-GPU on three GPU models: A100, H200 and RTX 4500 Ada. All MD timings refer to the complete LAMMPS time-stepping loop rather than to the potential kernel alone. We first show that potential evaluation dominates this loop in sense of time consumption (Section~\ref{sec:earlier-profiles}) and then compare MTP-GPU with MTP-Kokkos for level-16 metal potentials, where MTP-GPU appears to be 2--3 times faster in double precision (Section~\ref{sec:metals}). Varying the model level for Si--O and Ta--V--Cr--W shows where this advantage holds: MTP-Kokkos remains faster for the level-8 alloy potential, whereas MTP-GPU is faster for every tested model from level 16 upward (Section~\ref{sec:crossover}). We then examine scaling to a second GPU, which nearly doubles throughput for large cells (Section~\ref{sec:two-gpu}), and the optional single-precision mode, which gives a further 1.5-fold speedup on A100 and H200 and 7-fold on RTX 4500 Ada (Section~\ref{sec:fp32-performance}). Finally, we measure end-to-end fitting of a level-24 C/N potential, where moving least-squares assembly to the GPU halves the fitting time  (Section~\ref{sec:gpu-fitting}).

\subsection{Where the MD step spends its time}\label{sec:earlier-profiles}

Accelerating only the evaluation of the potential shortens the MD step in proportion to the share of the step that this evaluation occupies: even an infinitely fast evaluator cannot save more than that share of the runtime. To determine this share, we profiled the MD step on the GPU and separated potential evaluation from the remaining operations (Supplementary Fig.~S4).
For Al, pair evaluation including transfers takes 80--91\% of A100 loop time and 75--86\% on H200; neighbor construction contributes 6--16\% and 9--22\%, respectively. For Mo, the corresponding pair fractions are 92--96\% and 90--96\%, with neighbor construction at most 3\% and 2\%. Al rebuilds its neighbor lists more often under these conditions and therefore spends a larger fraction of each step on the host. Potential evaluation thus dominates the step, and the loop times below mainly reflect the evaluator.

\subsection{Large systems with level-16 potentials for metals}\label{sec:metals}
\begin{figure}[!htbp]\centering
\includegraphics[width=\linewidth]{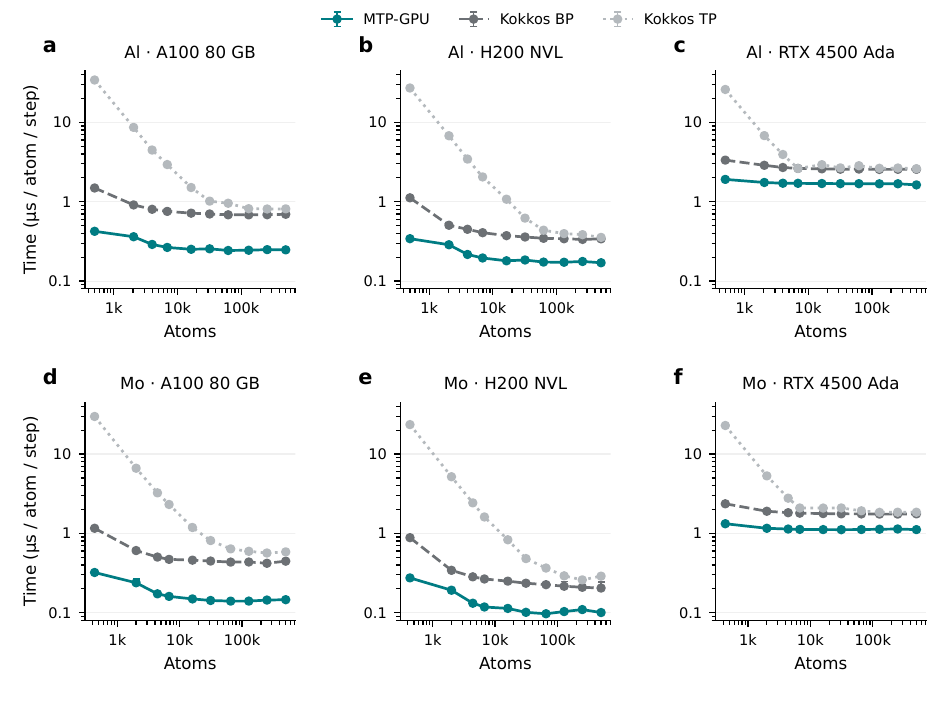}
\caption{MD time per atom per step for level-16 Al (top) and Mo (bottom) on A100, H200 and RTX 4500 Ada. BP and TP denote MTP-Kokkos block-per-atom and thread-per-atom paths. Lower is faster. Each marker is the median of five independent launches; error bars span their minimum and maximum, and lines connect measured sizes. Both axes are logarithmic. All implementations use the same fitted potential within each workload.}\label{fig:metals}
\end{figure}

We first compared MTP-GPU with both MTP-Kokkos pair styles for the level-16 models of Al and Mo. Figure~\ref{fig:metals} shows that MTP-GPU has the lowest time per atom per step at all ten sizes for each metal on each GPU. Above about 16\,000 atoms this time varies little with system size. We therefore summarize the six larger cells of each metal by their median speedup over the faster MTP-Kokkos variant (Table~\ref{tab:medians}). For Al and Mo, respectively, we obtain factors of 2.80 and 3.09 on A100, 1.99 and 2.15 on H200, and 1.52 and 1.58 on RTX 4500 Ada. Each factor refers to the full LAMMPS time-stepping loop.

\begin{table}[!htbp]\centering\small
\caption{Speedup $S$ over the faster measured MTP-Kokkos variant for the six larger level-16 metal systems, $N_{\mathrm{at}}\geq16000$. Each cost is a five-launch median. Parentheses give the minimum--maximum speedup across different sizes.}\label{tab:medians}
\begin{tabular}{lcc}\toprule
GPU & Al: median (range) & Mo: median (range)\\\midrule
A100 80 GB & 2.80 (2.75--2.86) & 3.09 (2.91--3.14)\\
H200 NVL & 1.99 (1.90--2.07) & 2.15 (1.91--2.33)\\
RTX 4500 Ada & 1.52 (1.52--1.57) & 1.58 (1.54--1.59)\\\bottomrule
\end{tabular}
\end{table}

For the largest Al system (500\,000 atoms), MTP-GPU costs 0.25 \costunit\ on A100 and 0.17 on H200; the corresponding Mo costs at about 500\,000 atoms are 0.15 and 0.10. We return to the comparison with a CPU node at matched system sizes in Section~\ref{sec:cpu-epyc}.

\subsection{Model complexity and the implementation crossover}\label{sec:crossover}

\begin{figure}[!htbp]\centering
\includegraphics[width=\linewidth]{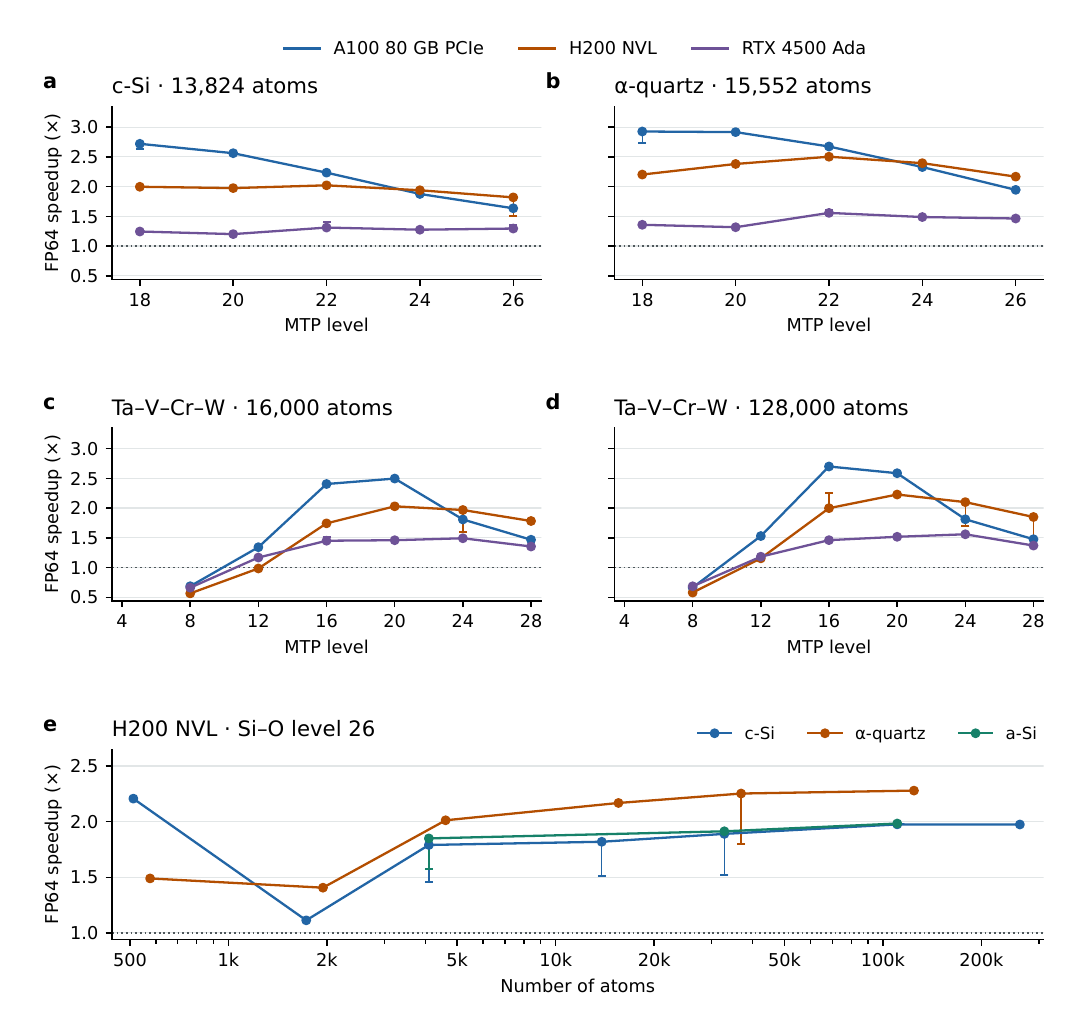}
\caption{FP64 MD speedup $S$ over the faster MTP-Kokkos variant (Eq.~\eqref{eq:speedup}). (a,b) Si--O model-level sweeps for c-Si with 13\,824 atoms and $\alpha$-quartz with 15\,552 atoms, respectively. (c,d) Ta--V--Cr--W model-level sweeps at 16\,000 and 128\,000 atoms, respectively. Level 4 lacks a supported Kokkos comparator. (e) Level-26 Si--O size sweeps on H200 for c-Si, $\alpha$-quartz and a-Si. Each ratio uses five-launch medians. Error bars combine observed timing extrema for the fixed median-selected comparator (Section~\ref{sec:timing}).}\label{fig:scope}
\end{figure}

Figure~\ref{fig:scope} shows the speedup of MTP-GPU over MTP-Kokkos for Si--O and Ta--V--Cr--W systems over different levels of potential. The tests were performed on A100, H200 and RTX 4500 Ada.
MTP-GPU was faster in every measured Si--O case. Figures~\ref{fig:scope}a,b show the model-level sweeps for c-Si and $\alpha$-quartz. 

For Ta--V--Cr--W, we varied the model level at two fixed cell sizes (Fig.~\ref{fig:scope}c,d). MTP-Kokkos was faster at level 8 on all three GPU models at both sizes. At level 12 it retained a narrow lead only for the 16\,000-atom H200 case ($S=0.98$). MTP-GPU was faster in every tested case from level 16 through 28. MTP-Kokkos does not support the level-4 model.

Additionally we analysed speedup over the system size for Si--O (Fig.~\ref{fig:scope}e). For the level-26 potential on H200, the speedup varied with cell size and reached 1.97--2.28 at the largest measured size of each structure. Supplementary Fig.~S1 gives the size sweeps on all three GPU models.

\subsection{Scaling to two GPUs}\label{sec:two-gpu}
The comparisons above use one GPU. To test scaling on a single node, we ran each simulation cell on one and two GPUs using the same MPI executable and timing procedure, with step counts calibrated separately for each launch (Table~\ref{tab:two-gpu}). For cells with at least 16\,000 atoms, the median speedup from a second GPU was 1.92 on A100, 1.89 on H200 and 1.91 on RTX 4500 Ada. For example, in the 128\,000-atom cell the level-28 model of Ta--V--Cr--W took 2.82 \costunit\ on one H200 and 1.44 on two, giving a speedup of 1.96.

The benefit of a second GPU is smallest for the small metal cells: Mo with 432 atoms runs 1.09 times faster on two A100 GPUs and 1.14 times faster on two H200 GPUs, as fixed per-step costs become more important when the system is small. A few small Si--O cells scale slightly above two, up to 2.11. Splitting such a cell halves the number of sites per rank and can change the selection regime or resident-block configuration, so these ratios include a change of kernel (Supplementary Table~S23). The two ranks of one launch can also select different variants; for level-18 $\alpha$-quartz with 15\,552 atoms on two A100 GPUs, one rank selected \texttt{shared8} and the other \texttt{global8}. In single precision, two RTX 4500 Ada GPUs give a median speedup of 1.79 for cells with at least 16\,000 atoms. We did not run MTP-Kokkos on two GPUs; Meng et al. report its multi-GPU scaling~\citep{R04}.

\begin{table}[!htbp]\centering\small
\caption{Two-GPU speedup over one GPU on the same node in FP64: the one-GPU median cost divided by the two-GPU median cost, each from five launches, for 62 cells per device. Ranges describe variation across workloads. Full costs, launch ranges and spread flags are in Supplementary Tables S7--S9.}\label{tab:two-gpu}
\begin{tabularx}{\linewidth}{Ycc}\toprule
GPU & $\geq16\,000$ atoms & $<16\,000$ atoms\\
 & 37 cells: median (range) & 25 cells: median (range)\\\midrule
A100 80 GB & 1.92 (1.74--2.00) & 1.76 (1.09--2.11)\\
H200 NVL & 1.89 (1.69--2.00) & 1.86 (1.11--2.11)\\
RTX 4500 Ada & 1.91 (1.72--1.93) & 1.90 (1.65--2.05)\\\bottomrule
\end{tabularx}
\end{table}

\subsection{MD performance in single precision}\label{sec:fp32-performance}
All results so far use double precision. We repeated the 62 one-GPU benchmarks with each neighborhood evaluated in single precision and measured the change in the full MD loop time. These factors compare two precision settings of MTP-GPU; the comparisons with MTP-Kokkos above use double precision for both codes. The median speedup was 7.4 on RTX 4500 Ada (range 1.9--9.8), 1.55 on A100 (1.13--1.95) and 1.53 on H200 (1.09--2.15). This ordering is consistent with the devices' arithmetic rates: the FP64 rate is 1/64 of the FP32 rate on RTX 4500 Ada and half the FP32 rate on A100 and H200. For the models of Ta--V--Cr--W in Table~\ref{tab:fp32}, the gain was smaller at levels 4 and 28 than at level 20 on all three devices. At level 4, little of the MD step is spent in the kernel. At levels 24--28 the backward contraction pass occupied 45--75\% of the single-precision kernel time.

As a result, one RTX 4500 Ada in single precision is faster than one A100 in double precision in 56 of the 62 cases (median ratio 1.25); for c-Si at level 26 with 110\,592 atoms the RTX 4500 Ada in FP32 and the A100 in FP64 cost 3.26 and 3.27 \costunit, respectively.

\begin{table}[!htbp]\centering\small
\caption{FP64 cost divided by FP32 cost on one GPU; cells of 110\,592--131\,072 atoms. Each cost is a median of five launches.}\label{tab:fp32}
\begin{tabular}{lrrr}\toprule
Potential & A100 80 GB & H200 NVL & RTX 4500 Ada\\\midrule
Al, level 16 & 1.68 & 1.60 & 8.40\\
Mo, level 16 & 1.86 & 2.07 & 9.83\\
Ta--V--Cr--W, level 4 & 1.17 & 1.15 & 2.12\\
Ta--V--Cr--W, level 12 & 1.53 & 1.47 & 5.51\\
Ta--V--Cr--W, level 20 & 1.95 & 1.73 & 8.23\\
Ta--V--Cr--W, level 28 & 1.15 & 1.09 & 2.64\\
c-Si, Si--O level 18 & 1.73 & 1.68 & 9.20\\
c-Si, Si--O level 22 & 1.50 & 1.46 & 8.39\\
c-Si, Si--O level 26 & 1.47 & 1.43 & 3.87\\
$\alpha$-quartz, Si--O level 26 & 1.38 & 1.53 & 5.77\\\bottomrule\end{tabular}\end{table}

\subsection{End-to-end fitting performance}\label{sec:gpu-fitting}
\begin{figure}[!htbp]\centering
\includegraphics[width=0.95\linewidth]{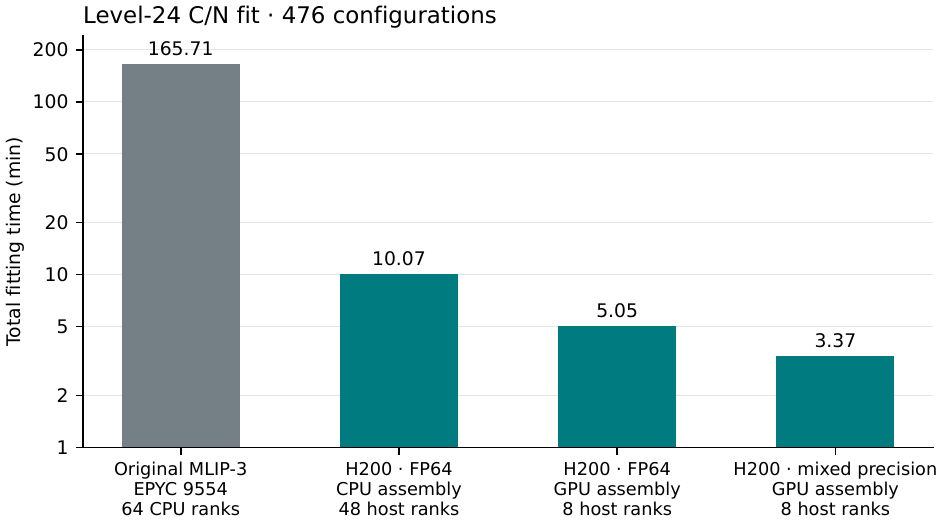}
\caption{Total wall time for four level-24 C/N fits on 476 configurations. The first bar shows original MLIP-3 on one 64-core EPYC 9554 socket. The other bars show development builds on one H200 with the indicated assembly device, arithmetic precision and host rank count. Each bar represents a single fit. The vertical axis is logarithmic.}\label{fig:training}
\end{figure}

Because MTP-Kokkos implements only the LAMMPS pair style and not the fitting procedure, the fitting performance of MTP-GPU can only be compared with CPU codes, namely the original MLIP-3 and MLIP-2. Such comparisons therefore combine the effect of the implementation with that of the hardware, and we report them as end-to-end times of complete fits on the stated CPU and GPU configurations. The level-24 C/N fit on 476 configurations took 165.71 min with original MLIP-3 on one 64-core EPYC 9554 socket (Fig.~\ref{fig:training}). On one H200, the FP64 fit took 10.07 min with CPU least-squares assembly and 5.05 min with GPU assembly. Across these two runs, assembly time fell from 372 to 61 s as the host allocation changed from 48 to eight ranks. The mixed-precision development build completed the fit in 3.37 min, about 49 times as fast as the original CPU run. Loss and gradient evaluation accounted for 166 of its 202 s. Across the plotted runs, training RMSEs were 4.33--4.34 meV/atom for energy and 0.332--0.333 eV/\AA\ for the force vector.

The mixed-precision build also reused the assembled least-squares system across rescaling trials. The reduction from 5.05 to 3.37 min therefore reflects changes in both arithmetic precision and implementation. Supplementary Section~4 gives the additional C/N fitting comparisons.

Supplementary Section~4 reports additional level-16 Al and Mo fitting experiments, including complete fitting times, achieved errors, and comparisons with MLIP-2 and the CPU evaluator.
\FloatBarrier

\section{Performance on CPUs}\label{sec:cpu-epyc}\label{sec:cpu}

In this section we analyze the CPU evaluator of MTP-GPU. We first describe how the evaluator is organized and measure the contribution of each change during development: together they make MD 6.2 times faster than the original MLIP-3 evaluator on 24 Xeon cores (Section~\ref{sec:cpu-implementation}). We then compare it with MLIP-2 and the CPU version of MTP-Kokkos on AMD EPYC nodes, where it runs level-16 metal potentials 3.4--6.2 and 2.1--3.6 times faster, respectively (Section~\ref{sec:cpu-comparison}). Finally, we compare a full 128-core node with H200 GPUs running the same evaluator: the node is faster for small models, whereas one H200 is faster for the largest ones (Section~\ref{sec:cpu-vs-gpu}).

\subsection{CPU evaluator}\label{sec:cpu-implementation}
The CPU evaluator uses the same radial reuse and two-pass force calculation as the GPU kernels (Sections~\ref{sec:radial-reuse} and~\ref{sec:twopass}), but arranges the data for a single core and its vector units rather than for a thread block. Several {moment components} use the same coordinate powers and radial factors for a given neighbor. We store the coordinate powers and the $(\mu,k)$ radial factors in contiguous columns and interleave four independent moment sums. This preserves neighbor order within each sum while allowing additions from different sums to overlap. We align the scratch buffer on a 64-byte boundary, fuse the inner loops and handle zero powers at compile time so that the compiler can vectorize the loops over neighbors. Removing the Jacobian initially slowed the CPU kernel in the development tests. The two-pass version became faster after the change to column storage.

The contraction graph is reorganized in a similar way. At potential initialization we group contraction terms by target and schedule the targets by dependency level. Four targets with similar term counts advance together. Each target accumulates its terms in a register, in the original order, and writes its result once. The regrouped {graph evaluation} gives bitwise-identical results to the general loop. In LAMMPS we use the existing neighbor lists and return per-atom energies in the force pass, avoiding both configuration reconstruction and a second site-energy evaluation. The optional AVX build uses \texttt{-mavx}. Development checks without fused multiply--add instructions preserved arithmetic order and gave bitwise-identical results. During fitting, loss and gradient evaluations share the forward-pass cache. The gradient propagates through the graph and contracts derivatives by neighbor and radial channel; Supplementary Section~4 reports the resulting CPU fitting times.

Unlike the GPU speedups, which combine all changes, the CPU changes were introduced one at a time and can be timed separately. To identify which changes accelerated the CPU evaluator, we timed successive implementations on the same 802-atom Au/Cu slab using 24 Xeon cores during development (Supplementary Section~3). Computing each radial channel once per neighbor raised throughput from 155 to 525 steps/s, the largest individual increase in this series. Direct integration with LAMMPS, two-pass evaluation with a revised data layout, loop fusion and AVX together brought the final throughput to 961 steps/s, 6.2 times that of the original MLIP-3 evaluator and 4.4 times that of MLIP-2 (220 steps/s) on the same cores.

\subsection{Comparison with other CPU implementations}\label{sec:cpu-comparison}
The measurements above were made on older Xeon nodes during development. For the final comparison we used the AMD EPYC nodes of Section~\ref{sec:methods} and compared three CPU evaluators, MLIP-2, the MTP-Kokkos CPU pair style and the MTP-GPU CPU evaluator, at the same core count, with the same potential, system size and LAMMPS release. For the level-16 models of Al and Mo, the MTP-GPU CPU evaluator ran MD 3.4--6.2 times faster than MLIP-2 and 2.1--3.6 times faster than MTP-Kokkos CPU across 82 conditions on 1--128 EPYC cores (Supplementary Table~S10). The largest speedup over MTP-Kokkos CPU was for 4000 Al atoms on 16 cores. For the level-26 Si--O potential, the corresponding ranges over 55 conditions on 1--128 cores were 3.0--4.6 and 2.4--3.9. The upper value of 3.9 came from a single timing of quartz with 15\,552 atoms on 16 cores. All other Si--O speedups over MTP-Kokkos CPU were at most 3.3 (Table~S11).

On a full 128-core node, the speedups for the level-8 through level-28 models of Ta--V--Cr--W were 2.0--4.7 over MLIP-2 and 1.3--3.0 over MTP-Kokkos CPU (Table~S13). Supplementary Fig.~S5 shows how the three CPU costs vary with cell size for Al and Mo and with model level for Ta--V--Cr--W.

\subsection{A full CPU node compared with GPUs}\label{sec:cpu-vs-gpu}
Because both evaluators share the same algorithm and source, the CPU and GPU paths of MTP-GPU can also be compared directly. We compared the MTP-GPU evaluator on the full node with the same evaluator on H200 (Table~\ref{tab:epyc} and Supplementary Tables~S10--S13). As the model level increases, the advantage shifts from the CPU node to the GPU. In double precision the node was 1.4 times faster than one H200 for level-16 Al, and the Mo timings agreed to within 2\%. For Si--O the node was about 1.2 times faster at levels 18--20 and 1.06--1.11 times faster at levels 22--24. At level 26 one H200 was 1.03--1.14 times faster at the largest matched cell for each material (Tables~S11 and S12).

The 128\,000-atom cell of Ta--V--Cr--W lets us follow this shift at fixed composition and size. In double precision the node was 1.7--2.9 times faster than one H200 at levels 4--12. Its advantage narrowed to factors of 1.20 and 1.08 at levels 16 and 20. One H200 was faster at levels 24 and 28, by factors of 1.09 and 1.31, respectively. For the level-16 to level-28 workloads in Table~\ref{tab:epyc}, two H200 GPUs in double precision were 1.4--2.6 times faster than the node. One H200 in single precision was 1.1--2.0 times faster than the node for the same workloads.

Graph evaluation offers one possible explanation for the shift with level. Each CPU core accumulates the terms for a target locally, while a GPU block can distribute independent targets across threads (Section~\ref{sec:gpu-graph}). A larger graph can therefore expose more parallel work. Quantifying this contribution would require a CPU profile of the release build that separates graph evaluation from the rest of the MD step.

\begin{table}[!htbp]\centering\small
\caption{Cost in \costunit\ on one 128-core EPYC 9554 node and H200. CPU costs are single runs in FP64; GPU costs are five-launch medians in FP64 except the last column, which uses single precision. MTP-Kokkos CPU uses \texttt{pair\_style mtp}. For reference, the faster MTP-Kokkos GPU variant costs 0.0386 on H200 for the level-8 model of Ta--V--Cr--W.}\label{tab:epyc}
\setlength{\tabcolsep}{3pt}
\begin{tabularx}{\linewidth}{Yrrrrrrr}\toprule
Workload & Atoms & MLIP-2 & Kokkos & This work (CPU) & 1 H200 & 2 H200 & 1 H200\\
 & & & & & & & FP32\\\midrule
Al, L16 & 131\,072 & 0.688 & 0.375 & 0.122 & 0.173 & 0.0896 & 0.108\\
Mo, L16 & 128\,000 & 0.396 & 0.240 & 0.102 & 0.103 & 0.0568 & 0.0500\\
c-Si, L26 & 110\,592 & 5.24 & 4.21 & 1.73 & 1.52 & 0.790 & 1.07\\
Ta--V--Cr--W, L8 & 128\,000 & 0.0545 & 0.0362 & 0.0275 & 0.0667 & 0.0364 & 0.0517\\
Ta--V--Cr--W, L16 & 128\,000 & 0.468 & 0.283 & 0.101 & 0.121 & 0.0639 & 0.0757\\
Ta--V--Cr--W, L24 & 128\,000 & 3.03 & 2.33 & 0.862 & 0.790 & 0.404 & 0.516\\
Ta--V--Cr--W, L28 & 128\,000 & 8.65 & 8.14 & 3.69 & 2.82 & 1.44 & 2.59\\\bottomrule
\end{tabularx}
\end{table}
\FloatBarrier

\section{Choosing the model level: accuracy versus cost for Ta--V--Cr--W}\label{sec:application}\label{sec:alloy}
Sections~\ref{sec:gpu} and~\ref{sec:cpu-epyc} show how fast a given model can be evaluated. In practice, one first has to choose the model level, and a higher level is worth its cost only if it improves the accuracy enough. To compare the gain in accuracy with the additional cost per MD step, we fitted seven models of Ta--V--Cr--W to the same 5373 training configurations (about 201\,000 atoms) and evaluated each on the same 1338 held-out configurations. These are the training and test sets of split 0 from the dataset of Gubaev et al.~\citep{Gubaev2023,DaRUS3516}. To test transfer to ternary compositions, we also evaluated two out-of-distribution (OOD) sets, with nine configurations at 0 K and 108 at 2000 K.

We used a 5.0 \AA\ cutoff, random initialization and the fitting protocol of Section~\ref{sec:fitting-protocol} for levels 4, 8, 12, 16, 20, 24 and 28. With eight host ranks in each case, we fitted the first six models on A100 and the level-28 model on H200. Loss and gradient evaluation ran on the GPU for all training configurations. The fitting time grew from 105 s at level 4 to about 3.9 h at level 28 (Table~\ref{tab:alloy}), where each main iteration took 11.7 s on average. At level 28 the forward and gradient kernels used about 278 kB of global workspace per site, and least-squares assembly used 556 kB per site. The level-4 fit stopped early, the level-8 fit converged, and the fits at levels 12--28 reached the limit of 1000 main iterations.

The MD costs in Table~\ref{tab:alloy} were measured on a common starting structure. We relaxed an equiatomic random 128-atom bcc cell ($a=3.097$ \AA) with the level-20 potential, then replicated it to obtain cells of 16\,000 and 128\,000 atoms. At each level all MD implementations used the same fitted coefficients.

\begin{figure}[!htbp]\centering
\includegraphics[width=\linewidth]{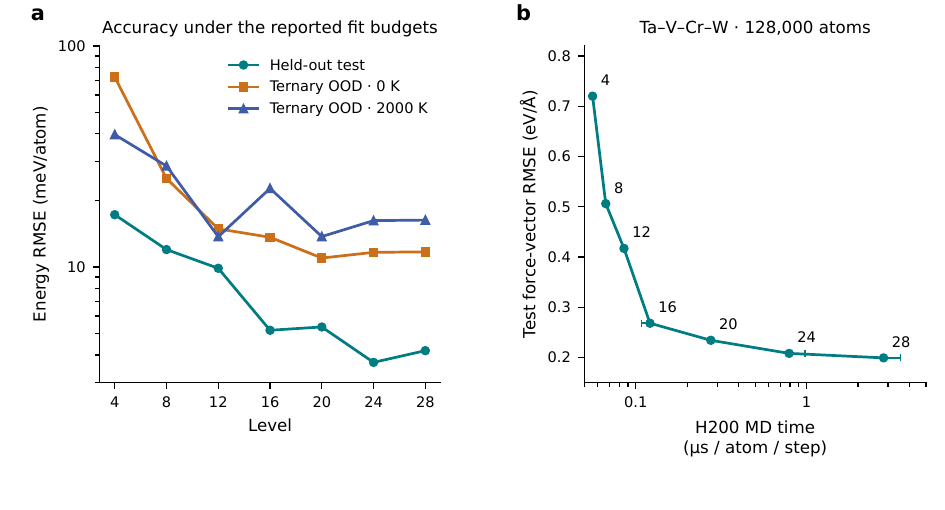}
\caption{Prediction errors and MD simulation times for the seven Ta--V--Cr--W models. (a) Held-out and ternary OOD energy RMSEs; the vertical axis is logarithmic. (b) Held-out force-vector RMSE versus MD time per atom per step on H200 for 128\,000 atoms; the horizontal axis is logarithmic and labels denote model level. MD costs are five-launch medians; horizontal bars span their observed minimum and maximum. Points use the same fitted models in both panels and in the MD comparison. Lines connect observed levels and do not represent interpolation or a fitted scaling law. Fits above level 8 are limited to 1000 main iterations.}\label{fig:alloy}
\end{figure}

Table~\ref{tab:alloy} shows why the choice of level depends on the observable. The held-out energy RMSE was 17.2 meV/atom at level 4, reached its lowest value of 3.7 meV/atom at level 24 and rose to 4.2 meV/atom at level 28. The held-out force-vector RMSE decreased at every measured level, from 0.72 to 0.20 eV/\AA\ (Fig.~\ref{fig:alloy}b). The energy RMSEs for the ternary OOD sets were larger than the held-out values and varied nonmonotonically with level (Fig.~\ref{fig:alloy}a).

\begin{table}[!htbp]\centering\small
\caption{Fit time, held-out errors, and MD cost of the Ta--V--Cr--W models. Energy and force columns are held-out RMS errors; force is the per-atom vector metric. MD cost $c$ is the median of five launches in \costunit\ for 128\,000 atoms on H200. Levels 4--24 use A100 GPU fits and level 28 an H200 GPU fit with global training workspace, all with eight CPU ranks.}\label{tab:alloy}
\setlength{\tabcolsep}{3.5pt}
\begin{tabular}{rrrrrr}\toprule
Level & Parameters & Fit time (s) & $E$ (meV/atom) & $F$ (eV/\AA) & MD cost $c$ (\costunit)\\\midrule
4 & 134 & 105 & 17.23 & 0.720 & 0.0559\\
8 & 269 & 296 & 11.98 & 0.506 & 0.0667\\
12 & 417 & 401 & 9.86 & 0.417 & 0.0853\\
16 & 608 & 592 & 5.17 & 0.268 & 0.121\\
20 & 932 & 1032 & 5.35 & 0.234 & 0.275\\
24 & 1636 & 2868 & 3.70 & 0.208 & 0.790\\
28 & 3217 & 14\,132$^{a}$ & 4.18 & 0.199 & 2.82\\\bottomrule
\end{tabular}
\par\smallskip\begin{minipage}{\linewidth}\footnotesize
$^{a}$ H200 GPU fit with global training workspace and eight CPU ranks. Levels 4--24 use A100 GPU fits with eight CPU ranks.
\end{minipage}
\end{table}

The MD cost grows much faster than the accuracy improves. For the 128\,000-atom cell on H200, increasing the model level from 4 to 28 raised the time per atom per step from 0.056 to 2.8 \costunit, a factor of about 50. From level 4 to 16, the held-out force-vector RMSE fell by 63\% while the cost increased 2.2 times. From level 16 to 24, the error fell by a further 22\% at 6.5 times the cost. The last increase, from level 24 to 28, reduced the held-out force-vector RMSE by 4.3\% and increased the MD cost by a factor of 3.57. Thus, if the force error at level 24 meets the accuracy requirement, that model also gives a smaller held-out energy error and a shorter MD step than level 28. The levels at which accuracy still improves noticeably, 16 and above, are also those at which MTP-GPU is faster than MTP-Kokkos (Section~\ref{sec:crossover}).

The errors in Table~\ref{tab:alloy} characterize the fits obtained on split 0 within the stated iteration budget. A different split or further optimization could change their ranking, particularly for the fits that reached the iteration limit. The MD timings compare the cost of evaluating the fitted models listed in the table.

\FloatBarrier

\section{MD on the microsecond timescale: vacancy aggregation in diamond}
\label{sec:diamond-vacancies}

To illustrate the time scales accessible for a routine MD task on a single GPU, we simulated vacancy aggregation in diamond with a target production time of $1\,\mu\mathrm{s}$, or $10^9$ MD steps at a time step of 1~fs. We removed ten dispersed carbon atoms from a periodic 1000-atom diamond cell and simulated it at 2500~K in the NVT ensemble, on a single H200 and on a single RTX 4500 Ada. With the level-12 carbon MTP in single precision, the simulation advanced at 553~ns/day on H200 and 262~ns/day on RTX 4500 Ada, so one microsecond takes about 1.8 and 3.8 days, respectively.

\begin{figure}[!htbp]
\centering
\includegraphics[width=0.85\linewidth]{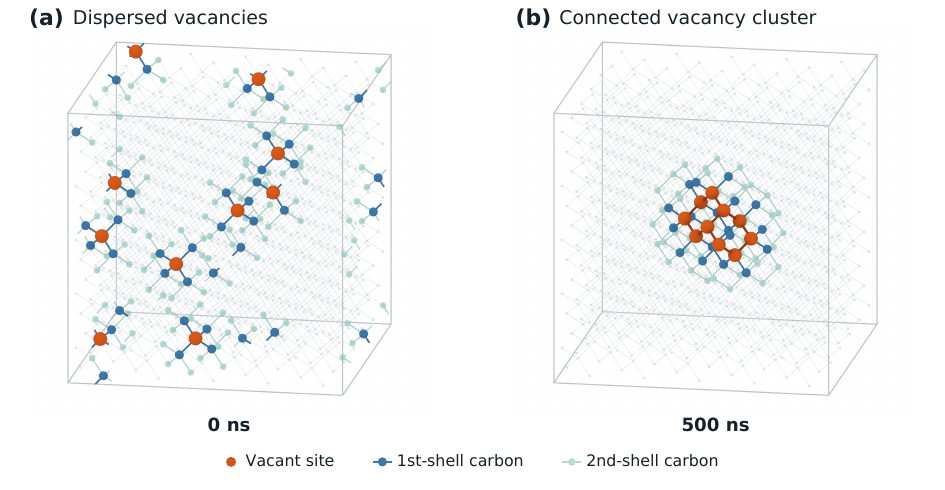}
\caption{Vacancy aggregation in diamond at 2500~K. (a) Ten dispersed vacancies at the start of production. (b) A single ten-vacancy cluster at 500~ns. Orange spheres mark vacant reference sites. Blue and pale teal spheres mark occupied sites in the first and second shells of the nearest vacancy, respectively. Sticks connect nearest-neighbor sites of the reference lattice. Both panels show the same periodic cell in the same orientation.}
\label{fig:diamond-vacancies}
\end{figure}

Figure~\ref{fig:diamond-vacancies} shows the initial configuration and the configuration at 500~ns, by which time the vacancies had diffused and aggregated into a single cluster. An animation of the complete $1\,\mu\mathrm{s}$ trajectory is available in the supplementary video (Video 1).

\section{Limitations and outlook}\label{sec:discussion}\label{sec:limitations}
The comparison with MTP-Kokkos covers one GPU per run. For each condition we used the faster of its two GPU variants and reduced the chunk size only when memory required it, so a systematic search over chunk sizes could still shorten the comparator time. The two codes were timed in separate five-launch campaigns on the same node types, so the speedups are ratios of medians rather than of paired launches, and the reported ranges describe the variability within each campaign. The CPU timings are single runs. The two-GPU measurements describe MTP-GPU on one node; scaling across nodes was not measured.

The GPU speedups combine all changes of Fig.~\ref{fig:algorithm} and include every stage of the LAMMPS loop. Unlike the CPU evaluator, whose changes were timed one at a time (Section~\ref{sec:cpu-implementation}), the GPU kernels were not timed with individual changes switched off, so we cannot say how much of the gain each of them gives. Two observations remain unexplained: the advantage over MTP-Kokkos for the level-16 metals is smaller on H200 than on A100, and MTP-Kokkos is faster for the level-8 model of Ta--V--Cr--W. The available profiles cover the development build and the single-precision kernels (Section~\ref{sec:fp32-performance}). A roofline analysis of the double-precision release kernel~\citep{Roofline2009} would show whether these cases are limited by arithmetic or by memory traffic.

The GPU path is written in CUDA and runs only on NVIDIA hardware, whereas Kokkos supports several accelerator architectures~\citep{R42,R12,R30}. It also covers only non-magnetic potentials with Chebyshev radial bases; other potentials fall back to the CPU evaluator.

Several extensions follow directly from these limitations. Porting the kernels to other accelerators, either through HIP or by carrying the algorithmic changes of Section~\ref{sec:implementation} into the Kokkos implementation, would remove the dependence on CUDA. Building neighbor lists on the GPU would reduce the host share of the MD step, which reaches about a fifth of the loop time for Al on H200 (Section~\ref{sec:earlier-profiles}). Multi-node runs and support for magnetic potentials would widen the range of applications. The largest practical benefit may come from active learning~\citep{R17,R03}, in which the potential is refitted every time new configurations are added: with both MD and fitting on the GPU, the complete active-learning cycle of MLIP-3 could run on the same accelerators.

\section{Conclusions}\label{sec:conclusions}

We have presented MTP-GPU, a CUDA implementation of moment tensor potential evaluation in LAMMPS and of potential fitting in MLIP-3. For a routine MD simulation of 1000 atoms with a level-12 potential, MTP-GPU reaches the microsecond timescale in less than 2 days on an H200 and in less than 4 days on a much cheaper RTX 4500 Ada. This performance comes from four changes: MTP-GPU rebuilds neighbor displacements on the GPU, computes radial functions once per neighbor and shares them across all moments, evaluates independent contractions in parallel with run-time placement of the moment arrays, and accumulates forces in a second neighbor pass without storing the moment Jacobian. Radial reuse is new with respect to MLIP-3, whereas MTP-Kokkos already uses it; the other changes distinguish MTP-GPU from both codes. The same algorithm also gives a faster CPU evaluator. Overall, the new implementation leads to two main results.

\begin{enumerate}
\item \textit{Two- to threefold faster MD on GPUs compared to MTP-Kokkos.} With the same fitted coefficients and the faster of the two MTP-Kokkos GPU variants as the reference, MTP-GPU was faster in 173 of 180 matched comparisons in double precision. For level-16 Al and Mo systems with at least 16\,000 atoms, the median speedup was 2.8--3.1 on A100 and 1.5--1.6 on RTX 4500 Ada. For the Si--O potentials of levels 18--26 MTP-GPU was faster in every measured case. A second GPU nearly doubled throughput for the larger cells. Evaluating each neighborhood in single precision added a factor of about 1.5 on A100 and H200 and about 7 on RTX 4500 Ada, while changing energies and forces by three to four orders of magnitude less than the fitting errors.
\item \textit{Faster fitting.} For the level-24 C/N fit, original MLIP-3 took 165.71~min on one EPYC 9554. On one H200, the FP64 fit with GPU least-squares assembly took 5.05~min, about half the time of the fit with CPU assembly, and the mixed-precision development build took 3.37~min, about 49 times as fast as the original CPU run, with similar training errors across the four fits. A level-28 model of Ta--V--Cr--W with 3217 parameters could be fitted on a single GPU in about 4~h.

\end{enumerate}

In addition, our tests on the multicomponent Ta--V--Cr--W system show how accuracy and cost trade off. Raising the level from 4 to 16 reduced the held-out force-vector RMSE by 63\% at about twice the MD cost, whereas raising it from 24 to 28 reduced the error by only 4\% at more than three times the cost. Level 24 also gave the lowest held-out energy error for the split studied. Faster evaluation makes high-level MTPs practical, but the most efficient choice remains the lowest level that meets the accuracy target, run with the code and hardware that are fastest at that level.

\section*{Code and data availability}
The MTP-GPU release source (Table~\ref{tab:software-builds}), including the LAMMPS interface and validation programs, is available on GitHub at tag \href{https://github.com/Masvelll/mlip-3-gpu/tree/paper-2026-11-fp32}{\texttt{paper-2026-11-fp32}}~\citep{SW_MTPGPU}. The accompanying benchmark archive contains the revised evaluation example, reference outputs, and benchmark tables, all 4900 GPU launch timings (3100 for MTP-GPU in FP64 and FP32 on one and two GPUs and 1800 for MTP-Kokkos) with job identifiers and anonymized node identifiers where recorded, medians, observed ranges and spread flags, the EPYC CPU timings with skipped and unsupported conditions identified, and figure-generation scripts~\citep{SW_MTPGPU}. The package manifest records checksums of the distributed files. The Ta--V--Cr--W reference dataset is available through DaRUS~\citep{DaRUS3516}, and the Si--O models and amorphous-Si structures through \url{https://gitlab.com/Kazongogit/MTPu}. The seven fitted models of Ta--V--Cr--W are included with checksums matching the benchmark input record. Auxiliary production datasets and full raw-run logs are not part of this archive.
\section{Acknowledgments}

The calculations were carried out using the computer cluster "Lomonosov-2”
(Moscow State University). This research was supported by Russian Science Foundation (project No. 25-73-20143); \url{https://rscf.ru/project/25-73-20143/}

\section*{CRediT authorship contribution statement}
\noindent\textbf{Pavel Maslov}\enspace Software, Validation, Writing -- review \& editing.

\noindent\textbf{Mikhail Logunov}\enspace Conceptualization, Investigation (literature review), Writing -- original draft, Writing -- review \& editing.

\noindent\textbf{Alexander Shapeev}\enspace Writing -- review \& editing.

\noindent\textbf{Nikita Orekhov}\enspace Conceptualization, Writing -- review \& editing.

\section*{Declaration of competing interest}
The authors declare that they have no known competing financial interests or personal relationships that could have appeared to influence the work reported in this paper.

\section*{Declaration of generative AI and AI-assisted technologies in manuscript preparation}
We used Claude Fable 5.2 (Anthropic) to help write the scripts used to produce the plots and diagrams in this article. We also used Codex (OpenAI) to help revise the manuscript text. The authors take responsibility for the final text and figures.

\FloatBarrier
{\small
\bibliographystyle{elsarticle-num}
\bibliography{references_cpc}
}
\end{document}


\begin{frontmatter}
\title{Supplementary material: MTP-GPU: Accelerating moment tensor potential evaluation and training on graphics processors\tnoteref{abbreviations}}
\tnotetext[abbreviations]{Abbreviations: MTP, moment tensor potential; MD, molecular dynamics; LAMMPS, Large-scale Atomic/Molecular Massively Parallel Simulator; MPI, Message Passing Interface; NVE and NVT, constant particle number, volume and energy or temperature; RMS and RMSE, root mean square and root-mean-square error; OOD, out of distribution; BFGS, Broyden--Fletcher--Goldfarb--Shanno algorithm; FP64 and FP32, double- and single-precision floating-point arithmetic; BP and TP, block-per-atom and thread-per-atom variants of MTP-Kokkos; c-Si and a-Si, crystalline and amorphous silicon; C/N, carbon/nitrogen; Au/Cu, gold/copper; AVX, Advanced Vector Extensions; FMA, fused multiply--add; FIRE, fast inertial relaxation engine}
\author[mcas]{Pavel Maslov}
\author[mcas,hse,bauman]{Mikhail Logunov\corref{corresponding}}
\ead{mikhail.logunov@phystech.edu}
\author[skoltech,digitalmaterials]{Alexander Shapeev}
\author[mcas,lebedev]{Nikita Orekhov}
\cortext[corresponding]{Corresponding author.}
\address[mcas]{Moscow Center for Advanced Studies, 20 Kulakova Street, Moscow 123592, Russia}
\address[hse]{National Research University Higher School of Economics, 34 Tallinskaya Street, Moscow 123458, Russia}
\address[bauman]{Bauman Moscow State Technical University, 5, Building 1, 2nd Baumanskaya Street, Moscow 105005, Russia}
\address[skoltech]{Skolkovo Institute of Science and Technology, Skolkovo Innovation Center, Bolshoy boulevard 30, Moscow 143026, Russia}
\address[digitalmaterials]{Digital Materials LLC, 4A Kutuzovskaya Street, Odintsovo, Moscow Region 143001, Russia}
\address[lebedev]{Lebedev Physical Institute, 53 Leninsky Prospekt, Moscow 119991, Russia}

\end{frontmatter}
\section{Benchmark data and analysis}
We measured the time per atom per MD step for each combination of material, potential, cell size and GPU. To compare the two codes, we first took the median of five independent launches for each implementation. We then divided the lower of the two MTP-Kokkos median costs by the MTP-GPU median cost for the same system and device (Section~4.3 of the main text). A ratio above one favors MTP-GPU.

The 62 combinations of material, potential level and cell size were run on A100 80 GB, H200 NVL and RTX 4500 Ada. For MTP-GPU we tested double (FP64) and single (FP32) precision on one GPU, FP64 on two GPUs of the same node, and FP32 on two RTX 4500 Ada GPUs. This gave 3100 launch timings in 620 series. The two MTP-Kokkos variants each ran on one GPU in FP64. They support 60 of the 62 combinations, giving 1800 launch timings in 360 series. Both variants reject the level-4 model of Ta--V--Cr--W at both cell sizes. This leaves 180 matched comparisons across the three GPU models.

Table~\ref{tab:files} identifies the files containing the individual timings, summary statistics and fitting results. Each launch has a cost and, where recorded, a job identifier and an anonymized node identifier. For each series we report the median, the minimum and the maximum. A series is flagged when its slowest launch took more than 1.05 times as long as its fastest; Section~\ref{sec:supp-spread} summarizes the flagged series.

The earlier development tests on the 40 GB A100 are described separately in Section~\ref{sec:supp-xeon}.

For EPYC, the tables contain 634 single-run costs, including 318 FP64 and FP32 timings from paired measurements of our evaluator. A further 116 entries identify skipped or unsupported conditions. We use 159 independent FP64 timings of the same evaluator to assess repeatability (Section~\ref{sec:supp-epyc}).

\begin{table}[!htbp]\centering\small
\caption{Machine-readable analysis files. Workload identifiers link observations to the corresponding materials, models, resources and figures.}\label{tab:files}
\begin{tabularx}{\linewidth}{p{51mm}Y}\toprule
File in \texttt{data/} & Contents\\\midrule
\texttt{gpu\_runs.csv} & All 3100 MTP-GPU launch costs and job IDs\\
\texttt{gpu\_medians.csv} & MTP-GPU medians, minima, maxima and spreads\\
\texttt{kokkos\_runs.csv} & All 1800 MTP-Kokkos launch costs with jobs and anonymized nodes\\
\texttt{kokkos\_comparison.csv} & Exported Kokkos variants and matched FP64 comparisons\\
\texttt{gpu\_comparisons.csv} & Comparisons reconstructed from individual launch costs\\
\texttt{gpu\_job\_provenance.csv} & Job provenance for the GPU launches\\
\texttt{a100\_kernel\_choices.csv} & A100 kernel choices for all 930 timings\\
\texttt{cpu\_timings.csv} & Paired FP64/FP32 and earlier FP64 CPU timings\\
\texttt{cpu\_epyc\_*.csv} & EPYC comparisons, including the MLIP-2 and MTP-Kokkos baselines and the missing conditions\\
\texttt{sources.sha256.json} & Original input paths and SHA256 hashes\\
\texttt{cpu\_metals.csv}, \texttt{cpu\_sio.csv} & Xeon development timings by model, size, allocation and implementation\\
\texttt{cpu\_alloy.csv} & 24-core timings for Ta--V--Cr--W\\
\texttt{cpu\_ablation.csv}, \texttt{kernel\_ablation.csv} & Sequential CPU changes, including reported range endpoints\\
\texttt{training\_metals.csv} & Fitting phases, main-iteration time, stopping condition, initialization and errors\\
\texttt{training\_cn.csv} & Complete C/N fitting and least-squares times\\
\texttt{training\_alloy.csv} & Split-0 fits, model size, timing, held-out and out-of-distribution energy errors\\
\texttt{profile\_components.csv} & Pair and neighbor timer fractions for the earlier GPU build\\\bottomrule
\end{tabularx}
\end{table}

\section{MTP-Kokkos settings and cases in which it is faster}
The MTP-Kokkos calculations used the revision identified in Table~3 of the main text. We measured both \texttt{mtp/small/kk} (block per atom, BP) and \texttt{mtp/kk} (thread per atom, TP), using the runtime flags \texttt{-k on g 1 -sf kk -pk kokkos newton on neigh half}. Chunking was disabled or limited to 131\,072, 32\,768, 16\,384 or 8192 atoms; the limit of each launch is given in the timing data. For each model, size and device we used the lower of the two five-launch median costs as the MTP-Kokkos comparator.

\begin{table}[!htbp]\centering\small
\caption{The seven GPU conditions with $S<1$ all use models of Ta--V--Cr--W. Costs in \costunit\ are five-launch medians with [minimum, maximum]. The MTP-Kokkos variant has the lower of the BP and TP medians. RTX denotes RTX 4500 Ada. Every listed Kokkos range lies below the corresponding MTP-GPU range.}\label{tab:negative}
\begin{tabular}{lrrlrrr}\toprule
GPU & Level & Atoms & Variant & MTP-GPU & Kokkos & $S$\\\midrule
A100 & 8 & 16\,000 & BP & 0.1097 [0.1095, 0.1161] & 0.07524 [0.07519, 0.0754] & 0.69\\
A100 & 8 & 128\,000 & TP & 0.08636 [0.08598, 0.08886] & 0.0572 [0.05695, 0.05727] & 0.66\\
H200 & 8 & 16\,000 & BP & 0.08995 [0.08994, 0.0903] & 0.05083 [0.05082, 0.05167] & 0.57\\
H200 & 8 & 128\,000 & TP & 0.06672 [0.06662, 0.06731] & 0.03859 [0.03856, 0.03892] & 0.58\\
H200 & 12 & 16\,000 & BP & 0.1098 [0.1094, 0.1101] & 0.1081 [0.108, 0.1091] & 0.98\\
RTX & 8 & 16\,000 & TP & 0.2689 [0.2679, 0.2694] & 0.1777 [0.1769, 0.1778] & 0.66\\
RTX & 8 & 128\,000 & TP & 0.25 [0.2489, 0.2508] & 0.1711 [0.1709, 0.1713] & 0.68\\\bottomrule\end{tabular}\end{table}

\begin{figure}[p]\centering
\includegraphics[width=\linewidth]{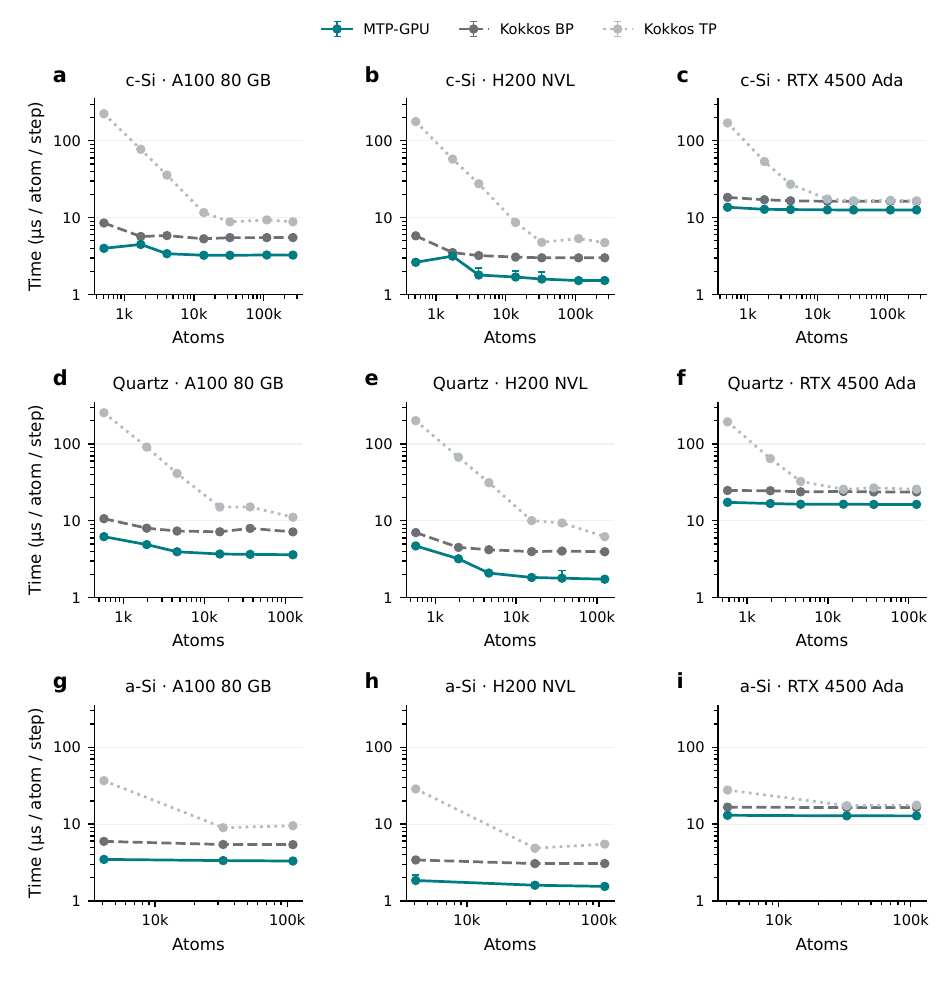}
\caption{Complete level-26 Si--O size sweeps for c-Si, quartz and a-Si. Columns show A100 80 GB, H200 NVL and RTX 4500 Ada; rows show the three materials. BP and TP denote Kokkos block- and thread-per-atom variants. Axes are logarithmic. Points are medians of five launches; bars span the observed minimum and maximum. Lines join measured sizes.}\label{fig:sio}
\end{figure}

MTP-Kokkos was faster in seven of the 180 matched comparisons (Table~\ref{tab:negative}). All seven used Ta--V--Cr--W. Six used the level-8 model, at both cell sizes on all three GPU models. The seventh used the level-12 model with 16\,000 atoms on H200. In each case, even the slowest launch of the selected Kokkos variant cost less than the fastest MTP-GPU launch. Figure~\ref{fig:sio} shows the corresponding size dependence for the level-26 Si--O potential across crystalline Si, quartz and amorphous Si.

\FloatBarrier

\section{Development benchmarks on Xeon nodes}\label{sec:supp-xeon}
During development we measured the CPU evaluator on dual-socket Xeon E5-2695 v2 nodes (Ivy Bridge, 2.4 GHz, 24 physical cores per node, AVX without FMA, exclusive nodes, 1--96 cores). The CPU evaluator used GCC 9, Intel MPI 5.0.3 and embedded BLAS in LAMMPS 22 July 2025 update 3~\citep{S_LAMMPS}, with the MTP-Kokkos CPU pair style in the same binary. MLIP-2 used its production binary with LAMMPS 29 August 2024 and, for training, \texttt{mlp} 2.1.2 with OpenMPI 4.0.3. These are single-run measurements on the older architecture.

\subsection{Optimization stages}
\begin{figure}[!htbp]\centering
\includegraphics[width=\linewidth]{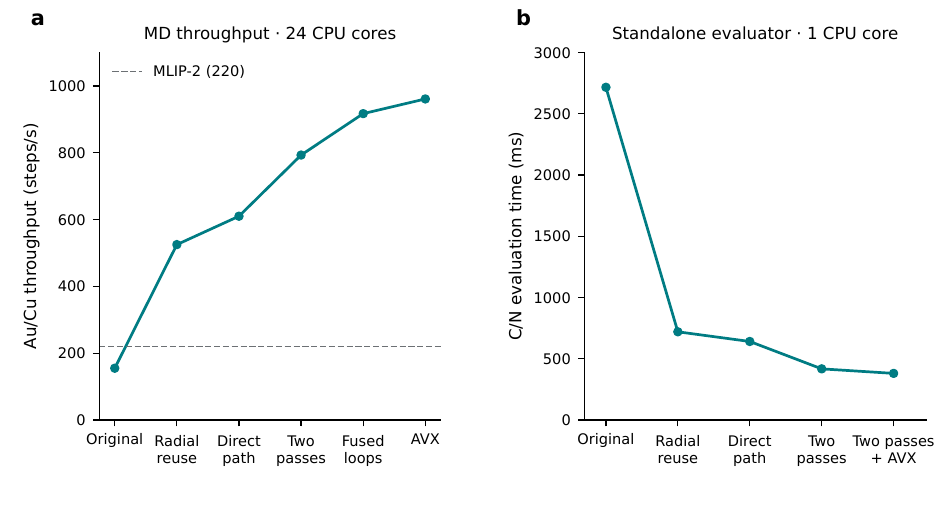}
\caption{Successive CPU optimization stages. (a) Au/Cu MD throughput on 24 Xeon cores; the dashed line is MLIP-2. (b) Standalone C/N evaluation on one core. Points at reported ranges use their midpoint for display; the underlying endpoints are preserved in the data. The stages are cumulative. A separate fused-loop measurement was not made for the standalone C/N evaluator, so panel (b) retains the measured sequence without an inferred point.}\label{fig:cpu}
\end{figure}

To identify the change that saved the most time in MD, we ran successive versions of the CPU evaluator on the same 802-atom Au/Cu slab. Each moment component is a sum over neighbors. Components with the same radial index $\mu$ use the same radial function, even when they contain different coordinate powers. On 24 Xeon cores, evaluating this function once per neighbor and reusing it across those components raised throughput from 155 to 525 steps/s. This was the largest individual gain. The final AVX build reached 961 steps/s, 6.20 times the original MLIP-3 throughput and 4.37 times the MLIP-2 throughput of 220 steps/s (Table~\ref{tab:stages} and Fig.~\ref{fig:cpu}a). On one core the corresponding throughputs were 47.1, 7.26 and 10.3 steps/s for the final build, original MLIP-3 and MLIP-2. On 48 cores the final build reached 1225--1280 steps/s. With only 16--17 atoms per rank, communication occupied about half of each step.

We then timed the evaluator alone on a single core for a 4096-atom carbon/nitrogen (C/N) configuration (Fig.~\ref{fig:cpu}b). Radial reuse reduced the time from 2716 to 720 ms. The direct path took 641 ms, two-pass evaluation took 414--421 ms, and the AVX build took 379--382 ms. The resulting speedup of 7.11--7.17 applies to potential evaluation. The Au/Cu measurements include neighbor-list construction and communication as well.

\begin{table}[!htbp]\centering\small
\caption{Cumulative CPU optimization stages for the 802-atom Au/Cu slab on 24 Xeon cores. Ranges are observed repeat-run extrema.}\label{tab:stages}
\begin{tabularx}{\linewidth}{Yl}\toprule
Stage & Steps/s\\\midrule
Original MLIP-3 & 155\\
Radial reuse & 525\\
Direct LAMMPS path & 610\\
Two-pass kernel & 788--798\\
Fused loops & 914--920\\
AVX compilation & 961\\\bottomrule
\end{tabularx}
\end{table}

\subsection{CPU comparisons at matched resources}
For the matched-resource comparison, our CPU evaluator and the MTP-Kokkos CPU pair style were run in the same LAMMPS binary on the same Xeon nodes. At the same system size and core count, our evaluator was 2.0--2.9 times faster for Al and Mo across the tested sizes and 1--96 cores, and 2.5--2.9 times faster for systems containing at least 16\,000 atoms. In this larger-system regime, the speedup over MLIP-2 was 4.6--5.3. For the level-26 Si--O systems, the corresponding factors are 1.7--3.4 and 3.3--4.0. The comparison for Ta--V--Cr--W on 24 cores gives factors of 1.4--2.6 over MTP-Kokkos at levels 8--28 and 1.6--4.9 over MLIP-2 at levels 4--28 (Table~\ref{tab:cpu-comparison}). These development measurements characterize the Xeon platform; the EPYC comparison is presented in the main text.

\begin{table}[!htbp]\centering\small
\caption{Speedup of the CPU evaluator, defined as comparator cost divided by our CPU-evaluator cost at matched model, size and core count. Values are ranges across measured conditions, not repeat-run uncertainty. Each comparator has the stated number of matched conditions; the counts for Ta--V--Cr--W differ because Kokkos does not support level 4.}\label{tab:cpu-comparison}
\begin{tabularx}{\linewidth}{Yrrr}\toprule
Workload & Matched cases & MTP-Kokkos & MLIP-2\\\midrule
Al/Mo, all measured sizes & 66 & 2.0--2.9 & 3.5--5.3\\
Al/Mo, $N_{\mathrm{at}}\geq16000$ & 34 & 2.5--2.9 & 4.6--5.3\\
Si--O, level 26 & 43 & 1.7--3.4 & 3.3--4.0\\
Ta--V--Cr--W, 24 cores & 6 / 7 & 1.4--2.6 & 1.6--4.9\\\bottomrule
\end{tabularx}
\end{table}

In the earlier GPU campaign, the 500\,000-atom Al cell cost 0.264 \costunit\ on A100 and 0.184 on H200. For 500\,094 Mo atoms the costs were 0.168 and 0.114, respectively. On 96 Xeon cores our CPU evaluator took 0.451 for Al and 0.313 for Mo in the same units. One H200 therefore ran these trajectories 2.45 and 2.73 times as fast as the 96-core node, respectively. In the release build the same cells cost 0.25 and 0.17 \costunit\ for Al on A100 and H200, and 0.15 and 0.10 for Mo (Section~6.2 of the main text). The full-node EPYC comparison used the release evaluator (Section~7.3 of the main text).

For C/N, one 40 GB A100 advanced the 4097- and 13\,825-atom systems at 25.0 and 8.09 ns/day, respectively. The two-pass CPU evaluator on 24 Xeon cores reached 4.44 and 1.41 ns/day for the same cells. The resulting speedups of 5.63 and 5.74 apply to these development runs.

Repeat measurements on Au/Cu give an indication of timing variability in the development runs. Throughput ranged from 788 to 798 steps/s on 24 cores (about 1\%). The 40 GB A100 gave 2964 and 3130 steps/s on different days, a difference of 5.6\% relative to the lower value. On 48 cores the variation reached about 10\%.

On one rank, the Au/Cu thermodynamic output agreed with original MLIP-3 and MLIP-2 to the default printed precision over 300 steps. Table~5 of the main text gives the separate 12-digit checks for Al and Mo. Speedups quoted here use the unrounded timings.
\FloatBarrier
\section{Training comparisons and normalization}\label{sec:supp-fit}
We compared fitting times together with the errors reached by each fit. For Al we evaluated errors on the training set. For Mo we also used a held-out test set. MLIP-3 \texttt{check\_errors} gives the root-mean-square error (RMSE) of the energy per atom over configurations and the RMSE of the atomic force vector over atoms. For Ta--V--Cr--W, we used the training and test sets of split 0 of the public dataset throughout and evaluated the same fitted coefficients on every MD implementation at a given level. We report held-out energy and force errors and out-of-distribution (OOD) energy errors.

Table~\ref{tab:training-full} gives the total fitting times for Al and Mo. For Al and Mo, the time before BFGS includes loading and initial least-squares rescaling. The BFGS phase includes both pre-training and main iterations. Final least squares, rescaling and saving complete the fit. The time per main iteration excludes pre-training. The rounded phase times can differ slightly from the reported total when added.

The number of MPI ranks affects the normalization of the fitting objective because MLIP-3 pads the configuration count. For the 476-configuration C/N fits, the H200 runs and the 96-core Xeon run used a padded count of 480. Original MLIP-3 on 64 EPYC ranks used 512. Rank count also affects the summation order, so fitting time alone gives an incomplete comparison.

\begin{table}[!htbp]\centering\footnotesize
\caption{Total fitting times with separate training and held-out test errors. Energy RMSE is in meV/atom and force-vector RMSE is in eV/\AA. CPU allocations are Xeon cores; GPU runs use eight host ranks. Al has no held-out test set in this comparison (dashes). ``Default (3000)'' changes the main-iteration limit, not the initialization method.}
\label{tab:training-full}
\setlength{\tabcolsep}{3pt}
\begin{tabularx}{\linewidth}{lp{31mm}Yrrrrr}\toprule
 & & & & \multicolumn{2}{c}{Training} & \multicolumn{2}{c}{Test}\\
Model & Resource & Initialization & Time (s) & $E$ & $F$ & $E$ & $F$\\\midrule
Mo & MLIP-2, 48 Xeon & Default & 455 & 5.51 & 0.302 & 5.08 & 0.318\\
Mo & CPU evaluator, 48 Xeon & Default & 59.8 & 4.35 & 0.304 & 4.24 & 0.308\\
Mo & A100 + 8 & Default & 55 & 4.34 & 0.304 & 4.37 & 0.308\\
Mo & H200 + 8 & Default & 40.2 & 4.35 & 0.304 & 4.25 & 0.309\\
Al & MLIP-2, 48 Xeon & Default & 2228 & 0.68 & 0.051 & --- & ---\\
Al & CPU evaluator, 48 Xeon & Default & 192 & 1.04 & 0.056 & --- & ---\\
Al & CPU evaluator, 48 Xeon & Random & 192 & 0.67 & 0.051 & --- & ---\\
Al & CPU evaluator, 48 Xeon & Default (3000) & 445 & 0.67 & 0.051 & --- & ---\\
Al & A100 + 8 & Default & 176 & 1.04 & 0.056 & --- & ---\\
Al & H200 + 8 & Default & 132 & 1.01 & 0.055 & --- & ---\\
\bottomrule\end{tabularx}\end{table}

We next examined how reusing radial factors and regrouping the derivative calculations affected fitting. For the auxiliary Pd set, 100 BFGS iterations on 48 Xeon cores took 784 s in original MLIP-3, 405 s with cached radial factors and 136--142 s after regrouping the gradient calculation. The 24-rank regrouped run costs 284 s. Later stages were not rerun end to end on this set. For the level-24 C/N potential on 96 configurations, a BFGS iteration took 38.1 s in the original CPU code, 5.09 s with the regrouped gradient and 3.21 s in the final CPU code. The corresponding least-squares times were 27.0, 19.4 and 10.1 s. These measurements are distinct from the 476-configuration full-fit experiment.

\begin{figure}[!htbp]\centering
\includegraphics[width=\linewidth]{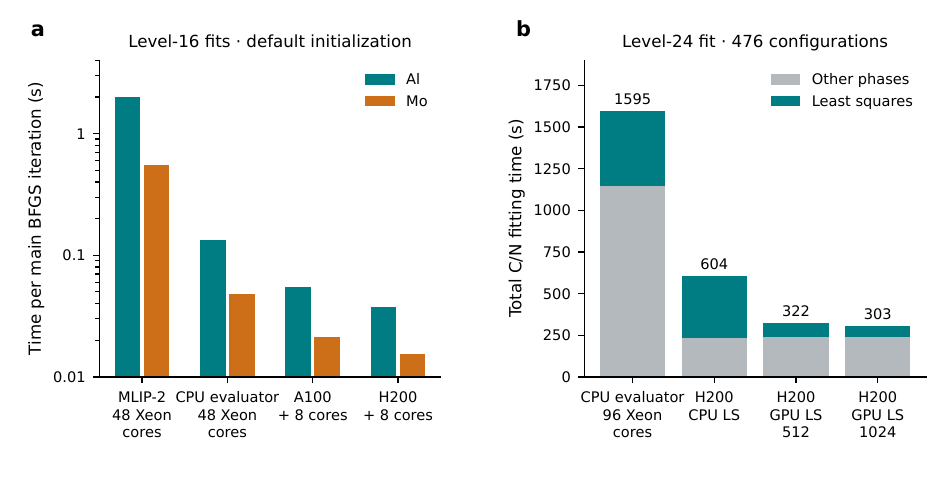}
\caption{Potential-fitting performance. (a) Main BFGS iteration times for default-initialized level-16 Al and Mo fits; the vertical axis is logarithmic. GPU runs use eight host ranks. The Al initialization and accuracy distinction is discussed in the text. (b) Total wall time for the level-24 C/N fit, partitioned into least squares and remaining phases. The optimized CPU reference uses 96 Xeon cores. H200 runs use 48 EPYC cores for CPU assembly or eight for GPU assembly. LS denotes least squares. Numbers above bars give total seconds; 512 and 1024 denote the GPU thread settings.}\label{fig:training-development}
\end{figure}

For Al, the optimized CPU evaluator took 0.134 s per main iteration on 48 Xeon cores, compared with 2.01 s for MLIP-2 (Fig.~\ref{fig:training-development}a). The default settings gave different training energy errors: 1.04 meV/atom after 1000 iterations for our evaluator and 0.68 meV/atom for MLIP-2. The MTP-GPU training code inherits the deterministic default initialization of MLIP-3, whereas MLIP-2 uses random initialization. With \texttt{-{}-init\_random=true}, our fit reached 0.67 meV/atom and 0.051 eV/\AA\ in 192 s. MLIP-2 reached 0.68 meV/atom and 0.051 eV/\AA\ in 2228 s. At this accuracy, the complete fit with our evaluator was 11.6 times faster than with MLIP-2. Both Al runs with our evaluator rounded to 192 s.

For Mo on 48 cores, the complete fitting time decreased from 455 to 59.8 s, a 7.61-fold reduction, while the main-iteration time decreased from 0.553 to 0.0477 s, a factor of 11.6. The corresponding test errors are 5.08 versus 4.24 meV/atom and 0.318 versus 0.308 eV/\AA. A further comparison with one H200 and eight host ranks gave a fitting time of 40.2 s and test errors of 4.25 meV/atom and 0.309 eV/\AA. For default Al fits, H200 reduced the total time to 132 s, although the training energy error remains higher at 1.01 meV/atom. The two systems therefore illustrate why fitting time must be considered together with the accuracy attained.

Figure~\ref{fig:training-development}b separates least squares from the other fitting phases for the level-24 C/N potential. The optimized CPU evaluator took 1595 s on 96 Xeon cores, including 447 s for least squares. In the three FP64 H200 runs in Fig.~\ref{fig:training-development}b the GPU evaluated the loss and gradient on the same 476 configurations. With CPU assembly on 48 EPYC ranks, least squares took 372 s of the 604 s total. With GPU assembly and eight host ranks, the 512- and 1024-thread settings reduced least squares to 80 and 61 s, and the full fit to 322 and 303 s. The 303 s run was 5.26 times faster than the 96-core Xeon run. This ratio includes the differences in hardware, host allocation and implementation. The CPU and GPU training energy RMSEs both rounded to 4.340 meV/atom. Their force-vector RMSEs were 0.3326 and 0.3327 eV/\AA, respectively.

Fig.~4 of the main text compares these H200 fitting methods with original MLIP-3, which took 165.71 min on one 64-core EPYC 9554 socket. The FP64 H200 fits took 10.07 min with CPU assembly and 5.05 min with GPU assembly at 1024 threads. The mixed-precision development build took 3.37 min, including 166 s for loss and gradient evaluation. It also reused the assembled least-squares system across rescaling trials. Both changes contribute to the reduction from 5.05 to 3.37 min. Across these four fits, the training errors ranged from 4.33 to 4.34 meV/atom and from 0.332 to 0.333 eV/\AA\ for the force vector.

\FloatBarrier
\section{Software builds for supplementary comparisons}
Table~3 of the main text identifies the release, the development build used for profiling and the build used to fit Ta--V--Cr--W. Table~\ref{tab:supp-builds} identifies the earlier CPU optimization stages and the codes used for the precision and fitting checks. We passed \texttt{-{}-avx} to the MLIP-3 \texttt{configure} script for the AVX build.
\begin{table}[!htbp]\centering\small
\caption{Additional software stages and reference configurations.}\label{tab:supp-builds}
\begin{tabularx}{\linewidth}{p{45mm}p{22mm}Y}\toprule
Name & Commit & Use\\\midrule
GPU precision-validation build & \texttt{32fd0ab} & FP32 NVE and relaxation checks\\
C/N reference build & \texttt{733d3ac} & 96-core C/N fit\\
Radial-reuse stage & \texttt{81f7496} & Au/Cu and C/N ablations\\
Direct-path stage & \texttt{f23f1cc} & Au/Cu and C/N ablations\\
Two-pass stage & \texttt{b9a9c03} & CPU ablations and C/N MD\\
Fused-loop stage & \texttt{9ded1c9} & Au/Cu ablation\\
AVX build & \texttt{84c4b2c} & Au/Cu and C/N ablations\\
Cached-radial gradient & \texttt{4cce528} & Pd ablation\\
Regrouped gradient & \texttt{67e120d} & Pd ablation\\
LAMMPS update 3 & --- & Xeon CPU runs~\citep{S_LAMMPS}\\
MLIP-2 production binary & --- & Xeon MD; \texttt{mlp} 2.1.2 for fitting\\\bottomrule
\end{tabularx}
\end{table}
\FloatBarrier
\section{Time spent in potential evaluation and neighbor-list construction}
\begin{figure}[!htbp]\centering
\includegraphics[width=\linewidth]{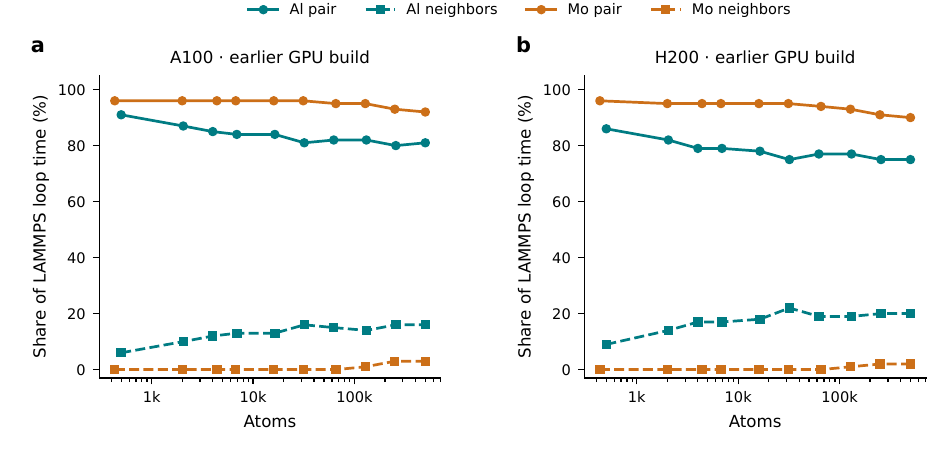}
\caption{Pair and neighbor fractions of LAMMPS loop time for the earlier build on A100 and H200. Solid circles denote the pair timer, including transfers; dashed squares denote host neighbor construction. Colors denote Al and Mo. The remainder includes integration and output.}\label{fig:profiles}
\end{figure}

To determine which part of the MD loop benefits from a faster evaluator, we profiled Al and Mo on A100 and H200 before runtime kernel selection was introduced (Fig.~\ref{fig:profiles}). The LAMMPS pair timer includes potential evaluation and transfers. LAMMPS times host neighbor-list construction separately. On H200, neighbor-list construction occupied 9--22\% of the loop for Al and at most 2\% for Mo. Al rebuilt its lists more often under these conditions. Section~6.1 of the main text gives the corresponding fractions for both devices.
\FloatBarrier

\section{Scaling from one to two GPUs}
For each cell we divided the median single-GPU cost by the median two-GPU cost on the same device type. Each median represents five launches, and the bounds in the tables are the observed minimum and maximum. A dagger marks a series with a spread above 5\%. The A100 launches alternated between one and two GPUs in a single Slurm job, resumed after preemption following the second launch. On H200 and RTX 4500 Ada the two allocations ran in separate jobs. All used the same release executable.

Runtime kernel selection can change between launches or between ranks within one launch. On A100 the set of selected variants differed across launches in 5 of 62 single-GPU FP64 cases, 13 of 62 single-GPU FP32 cases and 10 of 62 two-GPU FP64 cases. A change in kernel need not produce a large change in time: the single-GPU spread was 0.13\% for level-26 quartz with 1944 atoms. Tables~\ref{tab:two-metals}--\ref{tab:two-alloy} give the one- and two-GPU costs of every cell. Section~\ref{sec:supp-spread} examines four small Si--O cells for which two GPUs gave a speedup above two.
\begingroup\small\setlength{\tabcolsep}{4pt}
\begin{longtable}{lrrlrrr}
\caption{Al and Mo, level 16: one- and two-GPU FP64 costs (\costunit), five-launch medians with [minimum, maximum] below. $S_2=c_1/c_2$. A100: 80 GB; RTX: RTX 4500 Ada. Daggers mark slowest/fastest ratios above 1.05; ranges are not confidence intervals.}\label{tab:two-metals}\\
\toprule System & Level & Atoms & GPU & One GPU & Two GPUs & $S_2$\\\midrule\endfirsthead
\toprule System & Level & Atoms & GPU & One GPU & Two GPUs & $S_2$\\\midrule\endhead
\bottomrule\endfoot
Al & 16 & 500 & A100 & \shortstack[r]{0.4232\\{\footnotesize [0.4225, 0.4424]}} & \shortstack[r]{0.3619$^{\dagger}$\\{\footnotesize [0.3616, 0.5016]}} & 1.17\\[3pt]
Al & 16 & 500 & H200 & \shortstack[r]{0.3418\\{\footnotesize [0.3411, 0.3432]}} & \shortstack[r]{0.2937\\{\footnotesize [0.293, 0.2939]}} & 1.16\\[3pt]
Al & 16 & 500 & RTX & \shortstack[r]{1.909\\{\footnotesize [1.906, 1.911]}} & \shortstack[r]{1.158\\{\footnotesize [1.156, 1.16]}} & 1.65\\[3pt]
Al & 16 & 2\,048 & A100 & \shortstack[r]{0.3616\\{\footnotesize [0.3611, 0.3695]}} & \shortstack[r]{0.2453\\{\footnotesize [0.2445, 0.255]}} & 1.47\\[3pt]
Al & 16 & 2\,048 & H200 & \shortstack[r]{0.2866\\{\footnotesize [0.2862, 0.29]}} & \shortstack[r]{0.2081\\{\footnotesize [0.2077, 0.2083]}} & 1.38\\[3pt]
Al & 16 & 2\,048 & RTX & \shortstack[r]{1.746\\{\footnotesize [1.744, 1.753]}} & \shortstack[r]{0.9472\\{\footnotesize [0.9467, 0.9498]}} & 1.84\\[3pt]
Al & 16 & 4\,000 & A100 & \shortstack[r]{0.2893\\{\footnotesize [0.2884, 0.2975]}} & \shortstack[r]{0.194\\{\footnotesize [0.1938, 0.1945]}} & 1.49\\[3pt]
Al & 16 & 4\,000 & H200 & \shortstack[r]{0.2162\\{\footnotesize [0.216, 0.2165]}} & \shortstack[r]{0.1542\\{\footnotesize [0.1537, 0.1543]}} & 1.40\\[3pt]
Al & 16 & 4\,000 & RTX & \shortstack[r]{1.708\\{\footnotesize [1.706, 1.712]}} & \shortstack[r]{0.9159\\{\footnotesize [0.9151, 0.9175]}} & 1.86\\[3pt]
Al & 16 & 6\,912 & A100 & \shortstack[r]{0.2651\\{\footnotesize [0.2648, 0.2652]}} & \shortstack[r]{0.1616\\{\footnotesize [0.1612, 0.1638]}} & 1.64\\[3pt]
Al & 16 & 6\,912 & H200 & \shortstack[r]{0.1951\\{\footnotesize [0.1948, 0.1952]}} & \shortstack[r]{0.1201\\{\footnotesize [0.1199, 0.1204]}} & 1.62\\[3pt]
Al & 16 & 6\,912 & RTX & \shortstack[r]{1.703\\{\footnotesize [1.702, 1.711]}} & \shortstack[r]{0.9002\\{\footnotesize [0.8981, 0.9006]}} & 1.89\\[3pt]
Al & 16 & 16\,384 & A100 & \shortstack[r]{0.2511\\{\footnotesize [0.2508, 0.2511]}} & \shortstack[r]{0.1382\\{\footnotesize [0.1379, 0.1401]}} & 1.82\\[3pt]
Al & 16 & 16\,384 & H200 & \shortstack[r]{0.1798\\{\footnotesize [0.1797, 0.1799]}} & \shortstack[r]{0.09809\\{\footnotesize [0.09791, 0.09824]}} & 1.83\\[3pt]
Al & 16 & 16\,384 & RTX & \shortstack[r]{1.693\\{\footnotesize [1.691, 1.696]}} & \shortstack[r]{0.8876\\{\footnotesize [0.8863, 0.8906]}} & 1.91\\[3pt]
Al & 16 & 32\,000 & A100 & \shortstack[r]{0.2545\\{\footnotesize [0.2542, 0.2546]}} & \shortstack[r]{0.1368\\{\footnotesize [0.1359, 0.1385]}} & 1.86\\[3pt]
Al & 16 & 32\,000 & H200 & \shortstack[r]{0.1841\\{\footnotesize [0.1837, 0.186]}} & \shortstack[r]{0.09777\\{\footnotesize [0.09753, 0.09792]}} & 1.88\\[3pt]
Al & 16 & 32\,000 & RTX & \shortstack[r]{1.688\\{\footnotesize [1.688, 1.693]}} & \shortstack[r]{0.8864\\{\footnotesize [0.8859, 0.8869]}} & 1.90\\[3pt]
Al & 16 & 62\,500 & A100 & \shortstack[r]{0.2427\\{\footnotesize [0.2425, 0.2521]}} & \shortstack[r]{0.1294\\{\footnotesize [0.1288, 0.1311]}} & 1.88\\[3pt]
Al & 16 & 62\,500 & H200 & \shortstack[r]{0.1732\\{\footnotesize [0.1725, 0.1734]}} & \shortstack[r]{0.09063\\{\footnotesize [0.09052, 0.0907]}} & 1.91\\[3pt]
Al & 16 & 62\,500 & RTX & \shortstack[r]{1.686\\{\footnotesize [1.686, 1.692]}} & \shortstack[r]{0.8806\\{\footnotesize [0.8803, 0.882]}} & 1.91\\[3pt]
Al & 16 & 131\,072 & A100 & \shortstack[r]{0.2444\\{\footnotesize [0.2425, 0.2446]}} & \shortstack[r]{0.1279\\{\footnotesize [0.1278, 0.1282]}} & 1.91\\[3pt]
Al & 16 & 131\,072 & H200 & \shortstack[r]{0.1725\\{\footnotesize [0.1717, 0.1736]}} & \shortstack[r]{0.08962\\{\footnotesize [0.08927, 0.09001]}} & 1.92\\[3pt]
Al & 16 & 131\,072 & RTX & \shortstack[r]{1.679\\{\footnotesize [1.678, 1.685]}} & \shortstack[r]{0.877\\{\footnotesize [0.8746, 0.8797]}} & 1.91\\[3pt]
Al & 16 & 256\,000 & A100 & \shortstack[r]{0.2486\\{\footnotesize [0.2483, 0.2488]}} & \shortstack[r]{0.1293\\{\footnotesize [0.1293, 0.1295]}} & 1.92\\[3pt]
Al & 16 & 256\,000 & H200 & \shortstack[r]{0.1764\\{\footnotesize [0.1761, 0.1768]}} & \shortstack[r]{0.09078\\{\footnotesize [0.09069, 0.09126]}} & 1.94\\[3pt]
Al & 16 & 256\,000 & RTX & \shortstack[r]{1.682\\{\footnotesize [1.681, 1.686]}} & \shortstack[r]{0.8791\\{\footnotesize [0.8786, 0.8803]}} & 1.91\\[3pt]
Al & 16 & 500\,000 & A100 & \shortstack[r]{0.2471\\{\footnotesize [0.2463, 0.2516]}} & \shortstack[r]{0.1281\\{\footnotesize [0.1279, 0.1291]}} & 1.93\\[3pt]
Al & 16 & 500\,000 & H200 & \shortstack[r]{0.17\\{\footnotesize [0.1696, 0.1709]}} & \shortstack[r]{0.09139\\{\footnotesize [0.09102, 0.09239]}} & 1.86\\[3pt]
Al & 16 & 500\,000 & RTX & \shortstack[r]{1.627\\{\footnotesize [1.627, 1.628]}} & \shortstack[r]{0.8797\\{\footnotesize [0.8746, 0.8803]}} & 1.85\\[3pt]
Mo & 16 & 432 & A100 & \shortstack[r]{0.3213\\{\footnotesize [0.3192, 0.3221]}} & \shortstack[r]{0.2943$^{\dagger}$\\{\footnotesize [0.2934, 0.3523]}} & 1.09\\[3pt]
Mo & 16 & 432 & H200 & \shortstack[r]{0.2747\\{\footnotesize [0.2739, 0.2752]}} & \shortstack[r]{0.2412\\{\footnotesize [0.2409, 0.2442]}} & 1.14\\[3pt]
Mo & 16 & 432 & RTX & \shortstack[r]{1.322\\{\footnotesize [1.322, 1.324]}} & \shortstack[r]{0.759\\{\footnotesize [0.7573, 0.7652]}} & 1.74\\[3pt]
Mo & 16 & 2\,000 & A100 & \shortstack[r]{0.2383$^{\dagger}$\\{\footnotesize [0.2366, 0.2649]}} & \shortstack[r]{0.1356\\{\footnotesize [0.1353, 0.1403]}} & 1.76\\[3pt]
Mo & 16 & 2\,000 & H200 & \shortstack[r]{0.1921\\{\footnotesize [0.1918, 0.1943]}} & \shortstack[r]{0.1158\\{\footnotesize [0.1156, 0.1159]}} & 1.66\\[3pt]
Mo & 16 & 2\,000 & RTX & \shortstack[r]{1.159\\{\footnotesize [1.157, 1.16]}} & \shortstack[r]{0.6251\\{\footnotesize [0.6235, 0.6259]}} & 1.85\\[3pt]
Mo & 16 & 4\,394 & A100 & \shortstack[r]{0.173\\{\footnotesize [0.1725, 0.1751]}} & \shortstack[r]{0.121$^{\dagger}$\\{\footnotesize [0.1193, 0.1287]}} & 1.43\\[3pt]
Mo & 16 & 4\,394 & H200 & \shortstack[r]{0.1317\\{\footnotesize [0.1314, 0.1324]}} & \shortstack[r]{0.09595\\{\footnotesize [0.09542, 0.09708]}} & 1.37\\[3pt]
Mo & 16 & 4\,394 & RTX & \shortstack[r]{1.133\\{\footnotesize [1.131, 1.135]}} & \shortstack[r]{0.6023\\{\footnotesize [0.601, 0.6026]}} & 1.88\\[3pt]
Mo & 16 & 6\,750 & A100 & \shortstack[r]{0.1606\\{\footnotesize [0.1604, 0.1609]}} & \shortstack[r]{0.09876\\{\footnotesize [0.09798, 0.0993]}} & 1.63\\[3pt]
Mo & 16 & 6\,750 & H200 & \shortstack[r]{0.1181\\{\footnotesize [0.1178, 0.1185]}} & \shortstack[r]{0.07522\\{\footnotesize [0.07505, 0.0753]}} & 1.57\\[3pt]
Mo & 16 & 6\,750 & RTX & \shortstack[r]{1.122\\{\footnotesize [1.122, 1.125]}} & \shortstack[r]{0.5984\\{\footnotesize [0.5957, 0.5989]}} & 1.88\\[3pt]
Mo & 16 & 16\,000 & A100 & \shortstack[r]{0.1492\\{\footnotesize [0.1477, 0.1507]}} & \shortstack[r]{0.08328\\{\footnotesize [0.08264, 0.08542]}} & 1.79\\[3pt]
Mo & 16 & 16\,000 & H200 & \shortstack[r]{0.1133\\{\footnotesize [0.1118, 0.1148]}} & \shortstack[r]{0.06319\\{\footnotesize [0.06304, 0.06333]}} & 1.79\\[3pt]
Mo & 16 & 16\,000 & RTX & \shortstack[r]{1.116\\{\footnotesize [1.115, 1.121]}} & \shortstack[r]{0.5878\\{\footnotesize [0.5872, 0.5915]}} & 1.90\\[3pt]
Mo & 16 & 31\,250 & A100 & \shortstack[r]{0.1426\\{\footnotesize [0.1426, 0.1441]}} & \shortstack[r]{0.07748\\{\footnotesize [0.07744, 0.07947]}} & 1.84\\[3pt]
Mo & 16 & 31\,250 & H200 & \shortstack[r]{0.1011\\{\footnotesize [0.101, 0.1012]}} & \shortstack[r]{0.05465\\{\footnotesize [0.05451, 0.05471]}} & 1.85\\[3pt]
Mo & 16 & 31\,250 & RTX & \shortstack[r]{1.113\\{\footnotesize [1.112, 1.113]}} & \shortstack[r]{0.5851\\{\footnotesize [0.5843, 0.5861]}} & 1.90\\[3pt]
Mo & 16 & 65\,536 & A100 & \shortstack[r]{0.14\\{\footnotesize [0.1399, 0.1408]}} & \shortstack[r]{0.07396\\{\footnotesize [0.07386, 0.074]}} & 1.89\\[3pt]
Mo & 16 & 65\,536 & H200 & \shortstack[r]{0.09702\\{\footnotesize [0.09698, 0.09736]}} & \shortstack[r]{0.05755\\{\footnotesize [0.05738, 0.05791]}} & 1.69\\[3pt]
Mo & 16 & 65\,536 & RTX & \shortstack[r]{1.117\\{\footnotesize [1.117, 1.12]}} & \shortstack[r]{0.5839\\{\footnotesize [0.5832, 0.5841]}} & 1.91\\[3pt]
Mo & 16 & 128\,000 & A100 & \shortstack[r]{0.1401\\{\footnotesize [0.1398, 0.1404]}} & \shortstack[r]{0.07278\\{\footnotesize [0.07278, 0.07328]}} & 1.92\\[3pt]
Mo & 16 & 128\,000 & H200 & \shortstack[r]{0.1034\\{\footnotesize [0.1032, 0.1036]}} & \shortstack[r]{0.05676\\{\footnotesize [0.05667, 0.05699]}} & 1.82\\[3pt]
Mo & 16 & 128\,000 & RTX & \shortstack[r]{1.127\\{\footnotesize [1.124, 1.127]}} & \shortstack[r]{0.585\\{\footnotesize [0.5848, 0.5857]}} & 1.93\\[3pt]
Mo & 16 & 250\,000 & A100 & \shortstack[r]{0.1443\\{\footnotesize [0.1441, 0.1447]}} & \shortstack[r]{0.0737\\{\footnotesize [0.07361, 0.07378]}} & 1.96\\[3pt]
Mo & 16 & 250\,000 & H200 & \shortstack[r]{0.1095\\{\footnotesize [0.1092, 0.1098]}} & \shortstack[r]{0.05475\\{\footnotesize [0.05455, 0.05478]}} & 2.00\\[3pt]
Mo & 16 & 250\,000 & RTX & \shortstack[r]{1.135\\{\footnotesize [1.135, 1.137]}} & \shortstack[r]{0.5896\\{\footnotesize [0.5892, 0.5905]}} & 1.92\\[3pt]
Mo & 16 & 500\,094 & A100 & \shortstack[r]{0.1459\\{\footnotesize [0.1452, 0.1463]}} & \shortstack[r]{0.07402\\{\footnotesize [0.07398, 0.07437]}} & 1.97\\[3pt]
Mo & 16 & 500\,094 & H200 & \shortstack[r]{0.1005\\{\footnotesize [0.1003, 0.1013]}} & \shortstack[r]{0.05727\\{\footnotesize [0.05688, 0.05747]}} & 1.75\\[3pt]
Mo & 16 & 500\,094 & RTX & \shortstack[r]{1.115\\{\footnotesize [1.114, 1.116]}} & \shortstack[r]{0.5848\\{\footnotesize [0.5836, 0.585]}} & 1.91\\[3pt]
\end{longtable}\endgroup

\begingroup\small\setlength{\tabcolsep}{4pt}
\begin{longtable}{lrrlrrr}
\caption{Si--O, levels 18--26: one- and two-GPU FP64 costs (\costunit), five-launch medians with [minimum, maximum] below. $S_2=c_1/c_2$. A100: 80 GB; RTX: RTX 4500 Ada. Daggers mark slowest/fastest ratios above 1.05; ranges are not confidence intervals.}\label{tab:two-sio}\\
\toprule System & Level & Atoms & GPU & One GPU & Two GPUs & $S_2$\\\midrule\endfirsthead
\toprule System & Level & Atoms & GPU & One GPU & Two GPUs & $S_2$\\\midrule\endhead
\bottomrule\endfoot
c-Si & 18 & 13\,824 & A100 & \shortstack[r]{0.3138\\{\footnotesize [0.3134, 0.3238]}} & \shortstack[r]{0.1712\\{\footnotesize [0.1711, 0.1783]}} & 1.83\\[3pt]
c-Si & 18 & 13\,824 & H200 & \shortstack[r]{0.2168\\{\footnotesize [0.2166, 0.2172]}} & \shortstack[r]{0.1152\\{\footnotesize [0.1149, 0.1154]}} & 1.88\\[3pt]
c-Si & 18 & 13\,824 & RTX & \shortstack[r]{2.3\\{\footnotesize [2.299, 2.305]}} & \shortstack[r]{1.207\\{\footnotesize [1.205, 1.208]}} & 1.91\\[3pt]
c-Si & 18 & 110\,592 & A100 & \shortstack[r]{0.3039\\{\footnotesize [0.3035, 0.3046]}} & \shortstack[r]{0.1587\\{\footnotesize [0.1585, 0.1589]}} & 1.91\\[3pt]
c-Si & 18 & 110\,592 & H200 & \shortstack[r]{0.2072$^{\dagger}$\\{\footnotesize [0.1732, 0.2076]}} & \shortstack[r]{0.1072\\{\footnotesize [0.1071, 0.1074]}} & 1.93\\[3pt]
c-Si & 18 & 110\,592 & RTX & \shortstack[r]{2.271\\{\footnotesize [2.263, 2.271]}} & \shortstack[r]{1.187\\{\footnotesize [1.187, 1.188]}} & 1.91\\[3pt]
c-Si & 20 & 13\,824 & A100 & \shortstack[r]{0.5197\\{\footnotesize [0.5196, 0.5238]}} & \shortstack[r]{0.2824$^{\dagger}$\\{\footnotesize [0.2795, 0.3042]}} & 1.84\\[3pt]
c-Si & 20 & 13\,824 & H200 & \shortstack[r]{0.3459\\{\footnotesize [0.3457, 0.3467]}} & \shortstack[r]{0.186\\{\footnotesize [0.1856, 0.1862]}} & 1.86\\[3pt]
c-Si & 20 & 13\,824 & RTX & \shortstack[r]{3.645\\{\footnotesize [3.645, 3.647]}} & \shortstack[r]{1.903\\{\footnotesize [1.902, 1.908]}} & 1.92\\[3pt]
c-Si & 20 & 110\,592 & A100 & \shortstack[r]{0.5225\\{\footnotesize [0.5224, 0.525]}} & \shortstack[r]{0.2676\\{\footnotesize [0.2675, 0.2677]}} & 1.95\\[3pt]
c-Si & 20 & 110\,592 & H200 & \shortstack[r]{0.3094\\{\footnotesize [0.3092, 0.3096]}} & \shortstack[r]{0.1602$^{\dagger}$\\{\footnotesize [0.1598, 0.1701]}} & 1.93\\[3pt]
c-Si & 20 & 110\,592 & RTX & \shortstack[r]{3.617\\{\footnotesize [3.607, 3.618]}} & \shortstack[r]{1.872\\{\footnotesize [1.871, 1.873]}} & 1.93\\[3pt]
c-Si & 22 & 13\,824 & A100 & \shortstack[r]{0.8842\\{\footnotesize [0.8841, 0.8861]}} & \shortstack[r]{0.4704$^{\dagger}$\\{\footnotesize [0.4702, 0.5103]}} & 1.88\\[3pt]
c-Si & 22 & 13\,824 & H200 & \shortstack[r]{0.5468\\{\footnotesize [0.5462, 0.5474]}} & \shortstack[r]{0.2831\\{\footnotesize [0.2825, 0.2832]}} & 1.93\\[3pt]
c-Si & 22 & 13\,824 & RTX & \shortstack[r]{5.489\\{\footnotesize [5.477, 5.489]}} & \shortstack[r]{2.87\\{\footnotesize [2.868, 2.87]}} & 1.91\\[3pt]
c-Si & 22 & 110\,592 & A100 & \shortstack[r]{0.8845\\{\footnotesize [0.8841, 0.8875]}} & \shortstack[r]{0.4536\\{\footnotesize [0.453, 0.4542]}} & 1.95\\[3pt]
c-Si & 22 & 110\,592 & H200 & \shortstack[r]{0.4872\\{\footnotesize [0.4868, 0.4881]}} & \shortstack[r]{0.2513\\{\footnotesize [0.2508, 0.2516]}} & 1.94\\[3pt]
c-Si & 22 & 110\,592 & RTX & \shortstack[r]{5.455\\{\footnotesize [5.454, 5.472]}} & \shortstack[r]{2.831\\{\footnotesize [2.83, 2.831]}} & 1.93\\[3pt]
c-Si & 24 & 13\,824 & A100 & \shortstack[r]{1.725\\{\footnotesize [1.725, 1.725]}} & \shortstack[r]{0.8902\\{\footnotesize [0.8901, 0.8938]}} & 1.94\\[3pt]
c-Si & 24 & 13\,824 & H200 & \shortstack[r]{0.9464\\{\footnotesize [0.9456, 0.9474]}} & \shortstack[r]{0.4921\\{\footnotesize [0.491, 0.4921]}} & 1.92\\[3pt]
c-Si & 24 & 13\,824 & RTX & \shortstack[r]{8.655\\{\footnotesize [8.635, 8.657]}} & \shortstack[r]{4.516\\{\footnotesize [4.516, 4.563]}} & 1.92\\[3pt]
c-Si & 24 & 110\,592 & A100 & \shortstack[r]{1.705\\{\footnotesize [1.704, 1.705]}} & \shortstack[r]{0.8622\\{\footnotesize [0.8619, 0.8623]}} & 1.98\\[3pt]
c-Si & 24 & 110\,592 & H200 & \shortstack[r]{0.8464\\{\footnotesize [0.8452, 0.847]}} & \shortstack[r]{0.4385$^{\dagger}$\\{\footnotesize [0.4382, 0.5585]}} & 1.93\\[3pt]
c-Si & 24 & 110\,592 & RTX & \shortstack[r]{8.642\\{\footnotesize [8.601, 8.642]}} & \shortstack[r]{4.468\\{\footnotesize [4.459, 4.48]}} & 1.93\\[3pt]
c-Si & 26 & 512 & A100 & \shortstack[r]{3.994\\{\footnotesize [3.987, 3.999]}} & \shortstack[r]{2.896\\{\footnotesize [2.891, 2.898]}} & 1.38\\[3pt]
c-Si & 26 & 512 & H200 & \shortstack[r]{2.634\\{\footnotesize [2.633, 2.635]}} & \shortstack[r]{2.364\\{\footnotesize [2.362, 2.367]}} & 1.11\\[3pt]
c-Si & 26 & 512 & RTX & \shortstack[r]{13.67\\{\footnotesize [13.64, 13.68]}} & \shortstack[r]{7.089\\{\footnotesize [7.085, 7.092]}} & 1.93\\[3pt]
c-Si & 26 & 1\,728 & A100 & \shortstack[r]{4.493\\{\footnotesize [4.491, 4.515]}} & \shortstack[r]{2.242\\{\footnotesize [2.241, 2.261]}} & 2.00\\[3pt]
c-Si & 26 & 1\,728 & H200 & \shortstack[r]{3.162\\{\footnotesize [3.161, 3.163]}} & \shortstack[r]{1.499\\{\footnotesize [1.497, 1.5]}} & 2.11\\[3pt]
c-Si & 26 & 1\,728 & RTX & \shortstack[r]{12.86\\{\footnotesize [12.83, 12.95]}} & \shortstack[r]{6.924\\{\footnotesize [6.918, 6.925]}} & 1.86\\[3pt]
c-Si & 26 & 4\,096 & A100 & \shortstack[r]{3.403\\{\footnotesize [3.402, 3.411]}} & \shortstack[r]{2.113\\{\footnotesize [2.112, 2.116]}} & 1.61\\[3pt]
c-Si & 26 & 4\,096 & H200 & \shortstack[r]{1.798$^{\dagger}$\\{\footnotesize [1.796, 2.21]}} & \shortstack[r]{1.384\\{\footnotesize [1.383, 1.386]}} & 1.30\\[3pt]
c-Si & 26 & 4\,096 & RTX & \shortstack[r]{12.77\\{\footnotesize [12.77, 12.8]}} & \shortstack[r]{6.745\\{\footnotesize [6.745, 6.76]}} & 1.89\\[3pt]
c-Si & 26 & 13\,824 & A100 & \shortstack[r]{3.25\\{\footnotesize [3.249, 3.252]}} & \shortstack[r]{1.665\\{\footnotesize [1.665, 1.667]}} & 1.95\\[3pt]
c-Si & 26 & 13\,824 & H200 & \shortstack[r]{1.691$^{\dagger}$\\{\footnotesize [1.689, 2.036]}} & \shortstack[r]{0.8829\\{\footnotesize [0.8818, 0.8832]}} & 1.92\\[3pt]
c-Si & 26 & 13\,824 & RTX & \shortstack[r]{12.64\\{\footnotesize [12.64, 12.64]}} & \shortstack[r]{6.596\\{\footnotesize [6.586, 6.607]}} & 1.92\\[3pt]
c-Si & 26 & 32\,768 & A100 & \shortstack[r]{3.245\\{\footnotesize [3.243, 3.245]}} & \shortstack[r]{1.634\\{\footnotesize [1.634, 1.638]}} & 1.99\\[3pt]
c-Si & 26 & 32\,768 & H200 & \shortstack[r]{1.592$^{\dagger}$\\{\footnotesize [1.591, 1.973]}} & \shortstack[r]{0.8272$^{\dagger}$\\{\footnotesize [0.8261, 1.009]}} & 1.92\\[3pt]
c-Si & 26 & 32\,768 & RTX & \shortstack[r]{12.62\\{\footnotesize [12.62, 12.62]}} & \shortstack[r]{6.582\\{\footnotesize [6.576, 6.597]}} & 1.92\\[3pt]
c-Si & 26 & 110\,592 & A100 & \shortstack[r]{3.273\\{\footnotesize [3.272, 3.274]}} & \shortstack[r]{1.64\\{\footnotesize [1.64, 1.641]}} & 2.00\\[3pt]
c-Si & 26 & 110\,592 & H200 & \shortstack[r]{1.521\\{\footnotesize [1.521, 1.522]}} & \shortstack[r]{0.7896\\{\footnotesize [0.789, 0.7903]}} & 1.93\\[3pt]
c-Si & 26 & 110\,592 & RTX & \shortstack[r]{12.62\\{\footnotesize [12.62, 12.62]}} & \shortstack[r]{6.539\\{\footnotesize [6.524, 6.552]}} & 1.93\\[3pt]
c-Si & 26 & 262\,144 & A100 & \shortstack[r]{3.259\\{\footnotesize [3.258, 3.26]}} & \shortstack[r]{1.658\\{\footnotesize [1.657, 1.659]}} & 1.97\\[3pt]
c-Si & 26 & 262\,144 & H200 & \shortstack[r]{1.525\\{\footnotesize [1.523, 1.526]}} & \shortstack[r]{0.7749\\{\footnotesize [0.7744, 0.7757]}} & 1.97\\[3pt]
c-Si & 26 & 262\,144 & RTX & \shortstack[r]{12.62\\{\footnotesize [12.62, 12.62]}} & \shortstack[r]{6.526\\{\footnotesize [6.525, 6.553]}} & 1.93\\[3pt]
$\alpha$-quartz & 18 & 15\,552 & A100 & \shortstack[r]{0.4673$^{\dagger}$\\{\footnotesize [0.4671, 0.4999]}} & \shortstack[r]{0.2663\\{\footnotesize [0.2656, 0.2702]}} & 1.75\\[3pt]
$\alpha$-quartz & 18 & 15\,552 & H200 & \shortstack[r]{0.3105\\{\footnotesize [0.3103, 0.3106]}} & \shortstack[r]{0.1658\\{\footnotesize [0.1655, 0.1668]}} & 1.87\\[3pt]
$\alpha$-quartz & 18 & 15\,552 & RTX & \shortstack[r]{3.292\\{\footnotesize [3.292, 3.298]}} & \shortstack[r]{1.723\\{\footnotesize [1.72, 1.724]}} & 1.91\\[3pt]
$\alpha$-quartz & 20 & 15\,552 & A100 & \shortstack[r]{0.6858\\{\footnotesize [0.685, 0.6891]}} & \shortstack[r]{0.3616\\{\footnotesize [0.3613, 0.3733]}} & 1.90\\[3pt]
$\alpha$-quartz & 20 & 15\,552 & H200 & \shortstack[r]{0.4414\\{\footnotesize [0.4412, 0.442]}} & \shortstack[r]{0.237\\{\footnotesize [0.2367, 0.2396]}} & 1.86\\[3pt]
$\alpha$-quartz & 20 & 15\,552 & RTX & \shortstack[r]{5.23\\{\footnotesize [5.22, 5.231]}} & \shortstack[r]{2.725\\{\footnotesize [2.725, 2.729]}} & 1.92\\[3pt]
$\alpha$-quartz & 22 & 15\,552 & A100 & \shortstack[r]{1.143\\{\footnotesize [1.143, 1.144]}} & \shortstack[r]{0.5977\\{\footnotesize [0.5975, 0.6]}} & 1.91\\[3pt]
$\alpha$-quartz & 22 & 15\,552 & H200 & \shortstack[r]{0.6609\\{\footnotesize [0.6596, 0.6622]}} & \shortstack[r]{0.3515\\{\footnotesize [0.351, 0.3518]}} & 1.88\\[3pt]
$\alpha$-quartz & 22 & 15\,552 & RTX & \shortstack[r]{7.71\\{\footnotesize [7.695, 7.712]}} & \shortstack[r]{4.015\\{\footnotesize [4.013, 4.016]}} & 1.92\\[3pt]
$\alpha$-quartz & 24 & 15\,552 & A100 & \shortstack[r]{2.065\\{\footnotesize [2.064, 2.066]}} & \shortstack[r]{1.066\\{\footnotesize [1.065, 1.07]}} & 1.94\\[3pt]
$\alpha$-quartz & 24 & 15\,552 & H200 & \shortstack[r]{1.082\\{\footnotesize [1.081, 1.083]}} & \shortstack[r]{0.5737\\{\footnotesize [0.5729, 0.5743]}} & 1.89\\[3pt]
$\alpha$-quartz & 24 & 15\,552 & RTX & \shortstack[r]{11.83\\{\footnotesize [11.83, 11.86]}} & \shortstack[r]{6.154\\{\footnotesize [6.152, 6.157]}} & 1.92\\[3pt]
$\alpha$-quartz & 26 & 576 & A100 & \shortstack[r]{6.23\\{\footnotesize [6.229, 6.232]}} & \shortstack[r]{2.947\\{\footnotesize [2.944, 2.948]}} & 2.11\\[3pt]
$\alpha$-quartz & 26 & 576 & H200 & \shortstack[r]{4.725\\{\footnotesize [4.722, 4.731]}} & \shortstack[r]{2.426\\{\footnotesize [2.422, 2.426]}} & 1.95\\[3pt]
$\alpha$-quartz & 26 & 576 & RTX & \shortstack[r]{17.42\\{\footnotesize [17.42, 17.43]}} & \shortstack[r]{8.484\\{\footnotesize [8.48, 8.486]}} & 2.05\\[3pt]
$\alpha$-quartz & 26 & 1\,944 & A100 & \shortstack[r]{4.91\\{\footnotesize [4.908, 4.915]}} & \shortstack[r]{2.488\\{\footnotesize [2.487, 2.494]}} & 1.97\\[3pt]
$\alpha$-quartz & 26 & 1\,944 & H200 & \shortstack[r]{3.21\\{\footnotesize [3.207, 3.213]}} & \shortstack[r]{1.536\\{\footnotesize [1.534, 1.537]}} & 2.09\\[3pt]
$\alpha$-quartz & 26 & 1\,944 & RTX & \shortstack[r]{16.8\\{\footnotesize [16.8, 16.81]}} & \shortstack[r]{9.035\\{\footnotesize [9.035, 9.036]}} & 1.86\\[3pt]
$\alpha$-quartz & 26 & 4\,608 & A100 & \shortstack[r]{3.961\\{\footnotesize [3.96, 3.968]}} & \shortstack[r]{2.31\\{\footnotesize [2.309, 2.315]}} & 1.71\\[3pt]
$\alpha$-quartz & 26 & 4\,608 & H200 & \shortstack[r]{2.095\\{\footnotesize [2.091, 2.097]}} & \shortstack[r]{1.435\\{\footnotesize [1.431, 1.435]}} & 1.46\\[3pt]
$\alpha$-quartz & 26 & 4\,608 & RTX & \shortstack[r]{16.44\\{\footnotesize [16.44, 16.45]}} & \shortstack[r]{8.648\\{\footnotesize [8.64, 8.652]}} & 1.90\\[3pt]
$\alpha$-quartz & 26 & 15\,552 & A100 & \shortstack[r]{3.705\\{\footnotesize [3.704, 3.705]}} & \shortstack[r]{1.91\\{\footnotesize [1.908, 1.913]}} & 1.94\\[3pt]
$\alpha$-quartz & 26 & 15\,552 & H200 & \shortstack[r]{1.836\\{\footnotesize [1.835, 1.838]}} & \shortstack[r]{0.9725$^{\dagger}$\\{\footnotesize [0.9709, 1.16]}} & 1.89\\[3pt]
$\alpha$-quartz & 26 & 15\,552 & RTX & \shortstack[r]{16.47\\{\footnotesize [16.47, 16.47]}} & \shortstack[r]{8.534\\{\footnotesize [8.533, 8.55]}} & 1.93\\[3pt]
$\alpha$-quartz & 26 & 36\,864 & A100 & \shortstack[r]{3.669\\{\footnotesize [3.668, 3.671]}} & \shortstack[r]{1.871\\{\footnotesize [1.871, 1.873]}} & 1.96\\[3pt]
$\alpha$-quartz & 26 & 36\,864 & H200 & \shortstack[r]{1.796$^{\dagger}$\\{\footnotesize [1.793, 2.243]}} & \shortstack[r]{0.9183$^{\dagger}$\\{\footnotesize [0.9144, 1.153]}} & 1.96\\[3pt]
$\alpha$-quartz & 26 & 36\,864 & RTX & \shortstack[r]{16.37\\{\footnotesize [16.36, 16.37]}} & \shortstack[r]{8.51\\{\footnotesize [8.509, 8.534]}} & 1.92\\[3pt]
$\alpha$-quartz & 26 & 124\,416 & A100 & \shortstack[r]{3.624\\{\footnotesize [3.623, 3.626]}} & \shortstack[r]{1.863\\{\footnotesize [1.863, 1.867]}} & 1.94\\[3pt]
$\alpha$-quartz & 26 & 124\,416 & H200 & \shortstack[r]{1.742\\{\footnotesize [1.741, 1.743]}} & \shortstack[r]{0.8858$^{\dagger}$\\{\footnotesize [0.8834, 1.11]}} & 1.97\\[3pt]
$\alpha$-quartz & 26 & 124\,416 & RTX & \shortstack[r]{16.38\\{\footnotesize [16.37, 16.38]}} & \shortstack[r]{8.471\\{\footnotesize [8.47, 8.5]}} & 1.93\\[3pt]
a-Si & 26 & 4\,096 & A100 & \shortstack[r]{3.466\\{\footnotesize [3.46, 3.468]}} & \shortstack[r]{2.167\\{\footnotesize [2.166, 2.168]}} & 1.60\\[3pt]
a-Si & 26 & 4\,096 & H200 & \shortstack[r]{1.844$^{\dagger}$\\{\footnotesize [1.841, 2.168]}} & \shortstack[r]{1.391\\{\footnotesize [1.39, 1.393]}} & 1.33\\[3pt]
a-Si & 26 & 4\,096 & RTX & \shortstack[r]{12.98\\{\footnotesize [12.98, 13.01]}} & \shortstack[r]{6.823\\{\footnotesize [6.822, 6.831]}} & 1.90\\[3pt]
a-Si & 26 & 32\,768 & A100 & \shortstack[r]{3.344\\{\footnotesize [3.341, 3.347]}} & \shortstack[r]{1.671\\{\footnotesize [1.67, 1.672]}} & 2.00\\[3pt]
a-Si & 26 & 32\,768 & H200 & \shortstack[r]{1.598\\{\footnotesize [1.597, 1.601]}} & \shortstack[r]{0.8202$^{\dagger}$\\{\footnotesize [0.8195, 0.9665]}} & 1.95\\[3pt]
a-Si & 26 & 32\,768 & RTX & \shortstack[r]{12.78\\{\footnotesize [12.78, 12.82]}} & \shortstack[r]{6.655\\{\footnotesize [6.649, 6.678]}} & 1.92\\[3pt]
a-Si & 26 & 110\,592 & A100 & \shortstack[r]{3.301\\{\footnotesize [3.301, 3.303]}} & \shortstack[r]{1.675\\{\footnotesize [1.674, 1.675]}} & 1.97\\[3pt]
a-Si & 26 & 110\,592 & H200 & \shortstack[r]{1.545\\{\footnotesize [1.544, 1.547]}} & \shortstack[r]{0.7943$^{\dagger}$\\{\footnotesize [0.7938, 0.9517]}} & 1.94\\[3pt]
a-Si & 26 & 110\,592 & RTX & \shortstack[r]{12.77\\{\footnotesize [12.76, 12.78]}} & \shortstack[r]{6.606\\{\footnotesize [6.606, 6.646]}} & 1.93\\[3pt]
\end{longtable}\endgroup

\begingroup\small\setlength{\tabcolsep}{4pt}
\begin{longtable}{lrrlrrr}
\caption{Ta--V--Cr--W level sweep: one- and two-GPU FP64 costs (\costunit), five-launch medians with [minimum, maximum] below. $S_2=c_1/c_2$. A100: 80 GB; RTX: RTX 4500 Ada. Daggers mark slowest/fastest ratios above 1.05; ranges are not confidence intervals.}\label{tab:two-alloy}\\
\toprule System & Level & Atoms & GPU & One GPU & Two GPUs & $S_2$\\\midrule\endfirsthead
\toprule System & Level & Atoms & GPU & One GPU & Two GPUs & $S_2$\\\midrule\endhead
\bottomrule\endfoot
Ta--V--Cr--W & 4 & 16\,000 & A100 & \shortstack[r]{0.09063$^{\dagger}$\\{\footnotesize [0.09045, 0.09794]}} & \shortstack[r]{0.05213\\{\footnotesize [0.05209, 0.0537]}} & 1.74\\[3pt]
Ta--V--Cr--W & 4 & 16\,000 & H200 & \shortstack[r]{0.07593\\{\footnotesize [0.07586, 0.07598]}} & \shortstack[r]{0.04339\\{\footnotesize [0.04317, 0.04361]}} & 1.75\\[3pt]
Ta--V--Cr--W & 4 & 16\,000 & RTX & \shortstack[r]{0.184\\{\footnotesize [0.1836, 0.1874]}} & \shortstack[r]{0.107\\{\footnotesize [0.1067, 0.1071]}} & 1.72\\[3pt]
Ta--V--Cr--W & 4 & 128\,000 & A100 & \shortstack[r]{0.07072\\{\footnotesize [0.07048, 0.07371]}} & \shortstack[r]{0.0386\\{\footnotesize [0.03856, 0.03887]}} & 1.83\\[3pt]
Ta--V--Cr--W & 4 & 128\,000 & H200 & \shortstack[r]{0.05587\\{\footnotesize [0.05578, 0.05628]}} & \shortstack[r]{0.0309\\{\footnotesize [0.03073, 0.03096]}} & 1.81\\[3pt]
Ta--V--Cr--W & 4 & 128\,000 & RTX & \shortstack[r]{0.1663\\{\footnotesize [0.1656, 0.1665]}} & \shortstack[r]{0.09217\\{\footnotesize [0.09175, 0.09232]}} & 1.80\\[3pt]
Ta--V--Cr--W & 8 & 16\,000 & A100 & \shortstack[r]{0.1097$^{\dagger}$\\{\footnotesize [0.1095, 0.1161]}} & \shortstack[r]{0.06261\\{\footnotesize [0.06258, 0.06404]}} & 1.75\\[3pt]
Ta--V--Cr--W & 8 & 16\,000 & H200 & \shortstack[r]{0.08995\\{\footnotesize [0.08994, 0.0903]}} & \shortstack[r]{0.05052\\{\footnotesize [0.05047, 0.05069]}} & 1.78\\[3pt]
Ta--V--Cr--W & 8 & 16\,000 & RTX & \shortstack[r]{0.2689\\{\footnotesize [0.2679, 0.2694]}} & \shortstack[r]{0.152\\{\footnotesize [0.1519, 0.1539]}} & 1.77\\[3pt]
Ta--V--Cr--W & 8 & 128\,000 & A100 & \shortstack[r]{0.08636\\{\footnotesize [0.08598, 0.08886]}} & \shortstack[r]{0.0473\\{\footnotesize [0.04728, 0.0474]}} & 1.83\\[3pt]
Ta--V--Cr--W & 8 & 128\,000 & H200 & \shortstack[r]{0.06672\\{\footnotesize [0.06662, 0.06731]}} & \shortstack[r]{0.03643\\{\footnotesize [0.03617, 0.03649]}} & 1.83\\[3pt]
Ta--V--Cr--W & 8 & 128\,000 & RTX & \shortstack[r]{0.25\\{\footnotesize [0.2489, 0.2508]}} & \shortstack[r]{0.1363\\{\footnotesize [0.1357, 0.1379]}} & 1.83\\[3pt]
Ta--V--Cr--W & 12 & 16\,000 & A100 & \shortstack[r]{0.1386\\{\footnotesize [0.1384, 0.1387]}} & \shortstack[r]{0.07891\\{\footnotesize [0.07874, 0.08021]}} & 1.76\\[3pt]
Ta--V--Cr--W & 12 & 16\,000 & H200 & \shortstack[r]{0.1098\\{\footnotesize [0.1094, 0.1101]}} & \shortstack[r]{0.06142\\{\footnotesize [0.06123, 0.06157]}} & 1.79\\[3pt]
Ta--V--Cr--W & 12 & 16\,000 & RTX & \shortstack[r]{0.5513\\{\footnotesize [0.551, 0.5513]}} & \shortstack[r]{0.3032\\{\footnotesize [0.3029, 0.3038]}} & 1.82\\[3pt]
Ta--V--Cr--W & 12 & 128\,000 & A100 & \shortstack[r]{0.1151\\{\footnotesize [0.1145, 0.1161]}} & \shortstack[r]{0.06395\\{\footnotesize [0.06183, 0.06417]}} & 1.80\\[3pt]
Ta--V--Cr--W & 12 & 128\,000 & H200 & \shortstack[r]{0.0853\\{\footnotesize [0.08459, 0.08562]}} & \shortstack[r]{0.04606\\{\footnotesize [0.04571, 0.04608]}} & 1.85\\[3pt]
Ta--V--Cr--W & 12 & 128\,000 & RTX & \shortstack[r]{0.5363\\{\footnotesize [0.5352, 0.5379]}} & \shortstack[r]{0.2838\\{\footnotesize [0.2826, 0.2852]}} & 1.89\\[3pt]
Ta--V--Cr--W & 16 & 16\,000 & A100 & \shortstack[r]{0.2007\\{\footnotesize [0.2005, 0.2008]}} & \shortstack[r]{0.1125\\{\footnotesize [0.1125, 0.1135]}} & 1.78\\[3pt]
Ta--V--Cr--W & 16 & 16\,000 & H200 & \shortstack[r]{0.1471\\{\footnotesize [0.147, 0.1476]}} & \shortstack[r]{0.0816\\{\footnotesize [0.08149, 0.08171]}} & 1.80\\[3pt]
Ta--V--Cr--W & 16 & 16\,000 & RTX & \shortstack[r]{1.235\\{\footnotesize [1.234, 1.238]}} & \shortstack[r]{0.6701\\{\footnotesize [0.6696, 0.6721]}} & 1.84\\[3pt]
Ta--V--Cr--W & 16 & 128\,000 & A100 & \shortstack[r]{0.1765\\{\footnotesize [0.1755, 0.1766]}} & \shortstack[r]{0.09363\\{\footnotesize [0.09319, 0.09481]}} & 1.89\\[3pt]
Ta--V--Cr--W & 16 & 128\,000 & H200 & \shortstack[r]{0.1211$^{\dagger}$\\{\footnotesize [0.1077, 0.1213]}} & \shortstack[r]{0.06392\\{\footnotesize [0.06372, 0.06409]}} & 1.89\\[3pt]
Ta--V--Cr--W & 16 & 128\,000 & RTX & \shortstack[r]{1.215\\{\footnotesize [1.214, 1.217]}} & \shortstack[r]{0.6426\\{\footnotesize [0.6418, 0.6429]}} & 1.89\\[3pt]
Ta--V--Cr--W & 20 & 16\,000 & A100 & \shortstack[r]{0.4836\\{\footnotesize [0.4835, 0.4859]}} & \shortstack[r]{0.2624\\{\footnotesize [0.2598, 0.2645]}} & 1.84\\[3pt]
Ta--V--Cr--W & 20 & 16\,000 & H200 & \shortstack[r]{0.3123\\{\footnotesize [0.3116, 0.313]}} & \shortstack[r]{0.1719\\{\footnotesize [0.1717, 0.172]}} & 1.82\\[3pt]
Ta--V--Cr--W & 20 & 16\,000 & RTX & \shortstack[r]{2.979\\{\footnotesize [2.973, 2.98]}} & \shortstack[r]{1.603\\{\footnotesize [1.601, 1.604]}} & 1.86\\[3pt]
Ta--V--Cr--W & 20 & 128\,000 & A100 & \shortstack[r]{0.4641\\{\footnotesize [0.4633, 0.4674]}} & \shortstack[r]{0.2344\\{\footnotesize [0.2342, 0.2351]}} & 1.98\\[3pt]
Ta--V--Cr--W & 20 & 128\,000 & H200 & \shortstack[r]{0.275\\{\footnotesize [0.2746, 0.2755]}} & \shortstack[r]{0.1424\\{\footnotesize [0.1423, 0.1426]}} & 1.93\\[3pt]
Ta--V--Cr--W & 20 & 128\,000 & RTX & \shortstack[r]{2.839\\{\footnotesize [2.838, 2.846]}} & \shortstack[r]{1.532\\{\footnotesize [1.531, 1.533]}} & 1.85\\[3pt]
Ta--V--Cr--W & 24 & 16\,000 & A100 & \shortstack[r]{1.661\\{\footnotesize [1.661, 1.663]}} & \shortstack[r]{0.8653\\{\footnotesize [0.8652, 0.9019]}} & 1.92\\[3pt]
Ta--V--Cr--W & 24 & 16\,000 & H200 & \shortstack[r]{0.8689$^{\dagger}$\\{\footnotesize [0.8682, 1.068]}} & \shortstack[r]{0.4687$^{\dagger}$\\{\footnotesize [0.4679, 0.5655]}} & 1.85\\[3pt]
Ta--V--Cr--W & 24 & 16\,000 & RTX & \shortstack[r]{7.413\\{\footnotesize [7.412, 7.424]}} & \shortstack[r]{3.922\\{\footnotesize [3.921, 3.922]}} & 1.89\\[3pt]
Ta--V--Cr--W & 24 & 128\,000 & A100 & \shortstack[r]{1.631\\{\footnotesize [1.63, 1.631]}} & \shortstack[r]{0.8237\\{\footnotesize [0.8236, 0.8238]}} & 1.98\\[3pt]
Ta--V--Cr--W & 24 & 128\,000 & H200 & \shortstack[r]{0.7902$^{\dagger}$\\{\footnotesize [0.7897, 0.979]}} & \shortstack[r]{0.404$^{\dagger}$\\{\footnotesize [0.4036, 0.5046]}} & 1.96\\[3pt]
Ta--V--Cr--W & 24 & 128\,000 & RTX & \shortstack[r]{6.949\\{\footnotesize [6.946, 6.956]}} & \shortstack[r]{3.643\\{\footnotesize [3.642, 3.643]}} & 1.91\\[3pt]
Ta--V--Cr--W & 28 & 16\,000 & A100 & \shortstack[r]{6.165\\{\footnotesize [6.165, 6.166]}} & \shortstack[r]{3.19\\{\footnotesize [3.189, 3.194]}} & 1.93\\[3pt]
Ta--V--Cr--W & 28 & 16\,000 & H200 & \shortstack[r]{3.004\\{\footnotesize [2.999, 3.006]}} & \shortstack[r]{1.603\\{\footnotesize [1.603, 1.604]}} & 1.87\\[3pt]
Ta--V--Cr--W & 28 & 16\,000 & RTX & \shortstack[r]{17.89\\{\footnotesize [17.88, 17.92]}} & \shortstack[r]{9.575\\{\footnotesize [9.545, 9.58]}} & 1.87\\[3pt]
Ta--V--Cr--W & 28 & 128\,000 & A100 & \shortstack[r]{6.045\\{\footnotesize [6.044, 6.046]}} & \shortstack[r]{3.038\\{\footnotesize [3.034, 3.042]}} & 1.99\\[3pt]
Ta--V--Cr--W & 28 & 128\,000 & H200 & \shortstack[r]{2.823$^{\dagger}$\\{\footnotesize [2.821, 3.539]}} & \shortstack[r]{1.438\\{\footnotesize [1.437, 1.439]}} & 1.96\\[3pt]
Ta--V--Cr--W & 28 & 128\,000 & RTX & \shortstack[r]{17.46\\{\footnotesize [17.44, 17.54]}} & \shortstack[r]{9.077\\{\footnotesize [9.031, 9.094]}} & 1.92\\[3pt]
\end{longtable}\endgroup

\FloatBarrier
\section{Comparing CPU evaluators on EPYC}\label{sec:supp-epyc}
The EPYC runs on 32--128 cores occupied an entire node, while one- and 16-core runs used a slot of an H200 node with the same processor, shared with other jobs. The MPI launcher pinned ranks to cores, and the pin maps were saved. All three codes used the same LAMMPS release as the GPU comparison (22 July 2025, update 1); the earlier CPU validation reproduced the thermodynamic output in 12 digits. Our evaluator was timed in FP64 and FP32 in one paired run; Tables~\ref{tab:epyc-metals}--\ref{tab:epyc-alloy} give its FP64 values. A second FP64 run agreed with the first to a median ratio of 0.9997, and 15 of 159 conditions differed by more than 5\%. In FP32, the CPU path is a reference implementation and ran at 0.52--0.54 of the FP64 speed (median over conditions at each core count).

\begin{figure}[!htbp]\centering
\includegraphics[width=\linewidth]{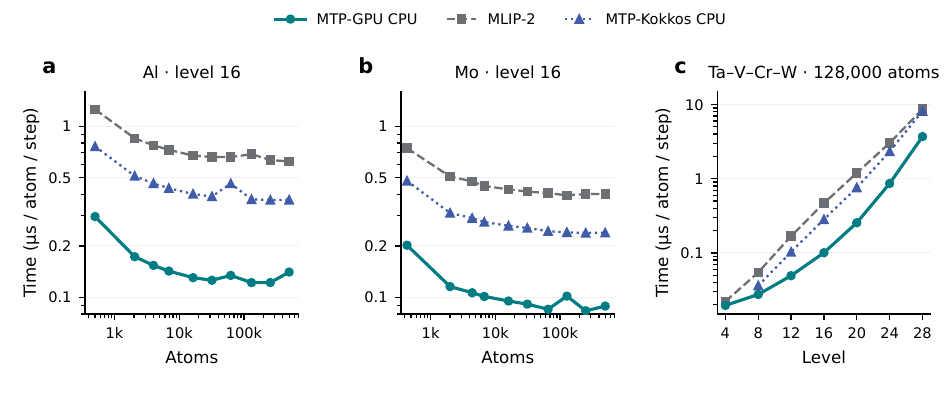}
\caption{MD time per atom per step on one 128-core EPYC 9554 node. (a) Al and (b) Mo at level 16 across all ten measured sizes, using common axis limits. (c) Ta--V--Cr--W at 128\,000 atoms across levels 4--28. Curves compare our CPU evaluator, MLIP-2 and MTP-Kokkos CPU. Each point is one FP64 timing; the repeat comparison for our evaluator is described in the text, while the comparator timings are single runs. Cost axes are logarithmic throughout, and atom-count axes are logarithmic in (a,b). Lines connect measured points. The level-4 model of Ta--V--Cr--W is unsupported by MTP-Kokkos; the MLIP-2 and CPU-evaluator costs are close there. Full numerical values and other resource configurations are given in Tables~\ref{tab:epyc-metals}--\ref{tab:epyc-alloy}.}\label{fig:epyc-cpu}
\end{figure}

Figure~\ref{fig:epyc-cpu} compares the three CPU implementations on a full 128-core node. The metal panels show the dependence on system size at level 16, and the Ta--V--Cr--W panel shows the dependence on model level at a fixed system size.
\FloatBarrier

In Tables~\ref{tab:epyc-metals}--\ref{tab:epyc-alloy} costs are in \costunit. A dash identifies a skipped or unsupported case: points above 11\,000 atoms per core were skipped, with a stricter limit of 2000 atoms per core for Si--O level 26, and MTP-Kokkos does not support the level-4 model. For example, for level-26 quartz with 15\,552 atoms on 16 cores, the single MTP-Kokkos CPU run cost 43.2 and our evaluator cost 11.0. Ratios in the main text use the costs before display rounding.
\begingroup\small\setlength{\tabcolsep}{4pt}
\begin{longtable}{lrrrrrr}
\caption{Al/Mo size and core-count sweep. EPYC 9554 single-run FP64 costs in \costunit. MTP-GPU denotes its CPU evaluator and Kokkos the MTP-Kokkos CPU pair style. Dashes denote skipped or unsupported cases.}\label{tab:epyc-metals}\\
\toprule System & Level & Atoms & Cores & MLIP-2 & Kokkos & MTP-GPU\\\midrule\endfirsthead
\toprule System & Level & Atoms & Cores & MLIP-2 & Kokkos & MTP-GPU\\\midrule\endhead
\bottomrule\endfoot
Al & 16 & 500 & 1 & 72.3 & 42.2 & 12.6\\
Al & 16 & 500 & 16 & 5.46 & 3.15 & 0.961\\
Al & 16 & 500 & 32 & 3.02 & 1.78 & 0.557\\
Al & 16 & 500 & 64 & 1.71 & 1.02 & 0.335\\
Al & 16 & 500 & 128 & 1.26 & 0.764 & 0.297\\
Al & 16 & 2\,048 & 1 & 73.0 & 42.2 & 12.6\\
Al & 16 & 2\,048 & 16 & 4.88 & 2.89 & 0.853\\
Al & 16 & 2\,048 & 32 & 2.58 & 1.52 & 0.451\\
Al & 16 & 2\,048 & 64 & 1.40 & 0.822 & 0.247\\
Al & 16 & 2\,048 & 128 & 0.851 & 0.513 & 0.173\\
Al & 16 & 4\,000 & 1 & 73.5 & 42.4 & 12.9\\
Al & 16 & 4\,000 & 16 & 4.78 & 3.01 & 0.843\\
Al & 16 & 4\,000 & 32 & 2.50 & 1.46 & 0.432\\
Al & 16 & 4\,000 & 64 & 1.32 & 0.777 & 0.232\\
Al & 16 & 4\,000 & 128 & 0.775 & 0.464 & 0.154\\
Al & 16 & 6\,912 & 1 & 73.4 & 42.4 & 12.6\\
Al & 16 & 6\,912 & 16 & 4.72 & 2.74 & 0.826\\
Al & 16 & 6\,912 & 32 & 2.44 & 1.43 & 0.429\\
Al & 16 & 6\,912 & 64 & 1.27 & 0.743 & 0.220\\
Al & 16 & 6\,912 & 128 & 0.729 & 0.435 & 0.143\\
Al & 16 & 16\,384 & 1 & --- & --- & ---\\
Al & 16 & 16\,384 & 16 & 4.67 & 2.72 & 0.819\\
Al & 16 & 16\,384 & 32 & 2.40 & 1.40 & 0.419\\
Al & 16 & 16\,384 & 64 & 1.22 & 0.713 & 0.216\\
Al & 16 & 16\,384 & 128 & 0.674 & 0.402 & 0.131\\
Al & 16 & 32\,000 & 1 & --- & --- & ---\\
Al & 16 & 32\,000 & 16 & 4.75 & 2.70 & 0.817\\
Al & 16 & 32\,000 & 32 & 2.37 & 1.38 & 0.414\\
Al & 16 & 32\,000 & 64 & 1.20 & 0.698 & 0.229\\
Al & 16 & 32\,000 & 128 & 0.662 & 0.389 & 0.126\\
Al & 16 & 62\,500 & 1 & --- & --- & ---\\
Al & 16 & 62\,500 & 16 & 4.61 & 2.69 & 0.807\\
Al & 16 & 62\,500 & 32 & 2.34 & 1.37 & 0.423\\
Al & 16 & 62\,500 & 64 & 1.17 & 0.691 & 0.214\\
Al & 16 & 62\,500 & 128 & 0.661 & 0.463 & 0.135\\
Al & 16 & 131\,072 & 1 & --- & --- & ---\\
Al & 16 & 131\,072 & 16 & 4.57 & 2.70 & 0.804\\
Al & 16 & 131\,072 & 32 & 2.37 & 1.37 & 0.412\\
Al & 16 & 131\,072 & 64 & 1.30 & 0.687 & 0.218\\
Al & 16 & 131\,072 & 128 & 0.688 & 0.374 & 0.122\\
Al & 16 & 256\,000 & 1 & --- & --- & ---\\
Al & 16 & 256\,000 & 16 & --- & --- & ---\\
Al & 16 & 256\,000 & 32 & 2.38 & 1.36 & 0.409\\
Al & 16 & 256\,000 & 64 & 1.18 & 0.680 & 0.214\\
Al & 16 & 256\,000 & 128 & 0.636 & 0.371 & 0.122\\
Al & 16 & 500\,000 & 1 & --- & --- & ---\\
Al & 16 & 500\,000 & 16 & --- & --- & ---\\
Al & 16 & 500\,000 & 32 & --- & --- & ---\\
Al & 16 & 500\,000 & 64 & 1.15 & 0.670 & 0.210\\
Al & 16 & 500\,000 & 128 & 0.623 & 0.372 & 0.141\\
Mo & 16 & 432 & 1 & 45.6 & 27.3 & 8.59\\
Mo & 16 & 432 & 16 & 3.47 & 2.07 & 0.703\\
Mo & 16 & 432 & 32 & 1.96 & 1.20 & 0.423\\
Mo & 16 & 432 & 64 & 1.22 & 0.748 & 0.362\\
Mo & 16 & 432 & 128 & 0.745 & 0.480 & 0.202\\
Mo & 16 & 2\,000 & 1 & 46.1 & 27.3 & 9.23\\
Mo & 16 & 2\,000 & 16 & 3.06 & 1.99 & 0.606\\
Mo & 16 & 2\,000 & 32 & 1.69 & 1.01 & 0.330\\
Mo & 16 & 2\,000 & 64 & 0.902 & 0.543 & 0.178\\
Mo & 16 & 2\,000 & 128 & 0.510 & 0.312 & 0.116\\
Mo & 16 & 4\,394 & 1 & 46.1 & 27.3 & 9.11\\
Mo & 16 & 4\,394 & 16 & 3.22 & 1.95 & 0.592\\
Mo & 16 & 4\,394 & 32 & 1.54 & 0.910 & 0.374\\
Mo & 16 & 4\,394 & 64 & 0.799 & 0.480 & 0.185\\
Mo & 16 & 4\,394 & 128 & 0.477 & 0.291 & 0.106\\
Mo & 16 & 6\,750 & 1 & 46.2 & 27.4 & 9.08\\
Mo & 16 & 6\,750 & 16 & 2.99 & 1.89 & 0.587\\
Mo & 16 & 6\,750 & 32 & 1.51 & 0.899 & 0.297\\
Mo & 16 & 6\,750 & 64 & 0.781 & 0.472 & 0.152\\
Mo & 16 & 6\,750 & 128 & 0.449 & 0.276 & 0.101\\
Mo & 16 & 16\,000 & 1 & --- & --- & ---\\
Mo & 16 & 16\,000 & 16 & 2.93 & 1.74 & 0.582\\
Mo & 16 & 16\,000 & 32 & 1.51 & 0.891 & 0.389\\
Mo & 16 & 16\,000 & 64 & 0.770 & 0.458 & 0.153\\
Mo & 16 & 16\,000 & 128 & 0.428 & 0.262 & 0.0953\\
Mo & 16 & 31\,250 & 1 & --- & --- & ---\\
Mo & 16 & 31\,250 & 16 & 2.88 & 1.73 & 0.554\\
Mo & 16 & 31\,250 & 32 & 1.47 & 0.877 & 0.283\\
Mo & 16 & 31\,250 & 64 & 0.741 & 0.440 & 0.146\\
Mo & 16 & 31\,250 & 128 & 0.416 & 0.255 & 0.0914\\
Mo & 16 & 65\,536 & 1 & --- & --- & ---\\
Mo & 16 & 65\,536 & 16 & 2.92 & 1.74 & 0.561\\
Mo & 16 & 65\,536 & 32 & 1.48 & 0.878 & 0.284\\
Mo & 16 & 65\,536 & 64 & 0.746 & 0.445 & 0.148\\
Mo & 16 & 65\,536 & 128 & 0.407 & 0.244 & 0.0853\\
Mo & 16 & 128\,000 & 1 & --- & --- & ---\\
Mo & 16 & 128\,000 & 16 & 2.90 & 1.72 & 0.562\\
Mo & 16 & 128\,000 & 32 & 1.48 & 0.875 & 0.281\\
Mo & 16 & 128\,000 & 64 & 0.742 & 0.441 & 0.143\\
Mo & 16 & 128\,000 & 128 & 0.396 & 0.240 & 0.102\\
Mo & 16 & 250\,000 & 1 & --- & --- & ---\\
Mo & 16 & 250\,000 & 16 & --- & --- & ---\\
Mo & 16 & 250\,000 & 32 & 1.73 & 0.863 & 0.279\\
Mo & 16 & 250\,000 & 64 & 0.726 & 0.438 & 0.143\\
Mo & 16 & 250\,000 & 128 & 0.402 & 0.238 & 0.0835\\
Mo & 16 & 500\,094 & 1 & --- & --- & ---\\
Mo & 16 & 500\,094 & 16 & --- & --- & ---\\
Mo & 16 & 500\,094 & 32 & --- & --- & ---\\
Mo & 16 & 500\,094 & 64 & 0.742 & 0.439 & 0.163\\
Mo & 16 & 500\,094 & 128 & 0.402 & 0.239 & 0.0890\\
\end{longtable}\endgroup

\begingroup\small\setlength{\tabcolsep}{4pt}
\begin{longtable}{lrrrrrr}
\caption{Si--O level-26 size and core-count sweep. EPYC 9554 single-run FP64 costs in \costunit. MTP-GPU denotes its CPU evaluator and Kokkos the MTP-Kokkos CPU pair style. Dashes denote skipped or unsupported cases. CPU quartz and GPU quartz use the same box dimensions and atom counts; identical atomic coordinates were not established.}\label{tab:epyc-sio}\\
\toprule System & Level & Atoms & Cores & MLIP-2 & Kokkos & MTP-GPU\\\midrule\endfirsthead
\toprule System & Level & Atoms & Cores & MLIP-2 & Kokkos & MTP-GPU\\\midrule\endhead
\bottomrule\endfoot
c-Si & 26 & 512 & 1 & 586 & 456 & 155\\
c-Si & 26 & 512 & 16 & 41.3 & 32.1 & 11.0\\
c-Si & 26 & 512 & 32 & 23.1 & 18.0 & 6.12\\
c-Si & 26 & 512 & 64 & 12.6 & 9.91 & 3.46\\
c-Si & 26 & 512 & 128 & 9.00 & 7.10 & 2.63\\
c-Si & 26 & 1\,728 & 1 & 588 & 456 & 154\\
c-Si & 26 & 1\,728 & 16 & 39.3 & 30.7 & 10.4\\
c-Si & 26 & 1\,728 & 32 & 20.5 & 16.0 & 5.46\\
c-Si & 26 & 1\,728 & 64 & 10.9 & 8.54 & 3.03\\
c-Si & 26 & 1\,728 & 128 & 7.00 & 5.62 & 2.06\\
c-Si & 26 & 4\,096 & 1 & --- & --- & ---\\
c-Si & 26 & 4\,096 & 16 & 39.0 & 30.3 & 10.3\\
c-Si & 26 & 4\,096 & 32 & 20.1 & 15.5 & 5.26\\
c-Si & 26 & 4\,096 & 64 & 10.1 & 7.84 & 2.92\\
c-Si & 26 & 4\,096 & 128 & 6.03 & 4.81 & 1.85\\
c-Si & 26 & 13\,824 & 1 & --- & --- & ---\\
c-Si & 26 & 13\,824 & 16 & 37.4 & 29.2 & 9.92\\
c-Si & 26 & 13\,824 & 32 & 19.0 & 14.7 & 5.05\\
c-Si & 26 & 13\,824 & 64 & 9.70 & 7.55 & 2.68\\
c-Si & 26 & 13\,824 & 128 & 5.62 & 4.49 & 1.71\\
c-Si & 26 & 32\,768 & 1 & --- & --- & ---\\
c-Si & 26 & 32\,768 & 16 & --- & --- & ---\\
c-Si & 26 & 32\,768 & 32 & 18.7 & 14.6 & 4.97\\
c-Si & 26 & 32\,768 & 64 & 9.45 & 7.32 & 2.61\\
c-Si & 26 & 32\,768 & 128 & 5.40 & 4.35 & 1.66\\
c-Si & 26 & 110\,592 & 1 & --- & --- & ---\\
c-Si & 26 & 110\,592 & 16 & --- & --- & ---\\
c-Si & 26 & 110\,592 & 32 & --- & --- & ---\\
c-Si & 26 & 110\,592 & 64 & 9.40 & 7.26 & 2.55\\
c-Si & 26 & 110\,592 & 128 & 5.24 & 4.21 & 1.73\\
$\alpha$-quartz & 26 & 576 & 1 & 789 & 568 & 174\\
$\alpha$-quartz & 26 & 576 & 16 & 51.6 & 37.7 & 11.5\\
$\alpha$-quartz & 26 & 576 & 32 & 27.1 & 19.5 & 6.02\\
$\alpha$-quartz & 26 & 576 & 64 & 14.3 & 10.3 & 3.27\\
$\alpha$-quartz & 26 & 576 & 128 & 9.29 & 6.93 & 2.35\\
$\alpha$-quartz & 26 & 1\,944 & 1 & 792 & 571 & 174\\
$\alpha$-quartz & 26 & 1\,944 & 16 & 52.6 & 37.4 & 11.4\\
$\alpha$-quartz & 26 & 1\,944 & 32 & 27.1 & 19.6 & 5.96\\
$\alpha$-quartz & 26 & 1\,944 & 64 & 14.4 & 10.4 & 3.28\\
$\alpha$-quartz & 26 & 1\,944 & 128 & 9.14 & 6.90 & 2.29\\
$\alpha$-quartz & 26 & 4\,608 & 1 & --- & --- & ---\\
$\alpha$-quartz & 26 & 4\,608 & 16 & 50.0 & 36.3 & 11.1\\
$\alpha$-quartz & 26 & 4\,608 & 32 & 25.6 & 18.4 & 5.70\\
$\alpha$-quartz & 26 & 4\,608 & 64 & 13.0 & 9.32 & 2.98\\
$\alpha$-quartz & 26 & 4\,608 & 128 & 7.32 & 5.48 & 1.89\\
$\alpha$-quartz & 26 & 15\,552 & 1 & --- & --- & ---\\
$\alpha$-quartz & 26 & 15\,552 & 16 & 49.7 & 43.2 & 11.0\\
$\alpha$-quartz & 26 & 15\,552 & 32 & 25.4 & 18.2 & 5.55\\
$\alpha$-quartz & 26 & 15\,552 & 64 & 12.7 & 9.15 & 2.89\\
$\alpha$-quartz & 26 & 15\,552 & 128 & 7.19 & 5.36 & 1.85\\
$\alpha$-quartz & 26 & 36\,864 & 1 & --- & --- & ---\\
$\alpha$-quartz & 26 & 36\,864 & 16 & --- & --- & ---\\
$\alpha$-quartz & 26 & 36\,864 & 32 & 25.1 & 18.1 & 5.76\\
$\alpha$-quartz & 26 & 36\,864 & 64 & 12.7 & 9.05 & 2.86\\
$\alpha$-quartz & 26 & 36\,864 & 128 & 7.01 & 5.23 & 1.81\\
$\alpha$-quartz & 26 & 124\,416 & 1 & --- & --- & ---\\
$\alpha$-quartz & 26 & 124\,416 & 16 & --- & --- & ---\\
$\alpha$-quartz & 26 & 124\,416 & 32 & --- & --- & ---\\
$\alpha$-quartz & 26 & 124\,416 & 64 & 12.6 & 9.03 & 2.81\\
$\alpha$-quartz & 26 & 124\,416 & 128 & 6.98 & 5.24 & 1.79\\
a-Si & 26 & 4\,096 & 1 & --- & --- & ---\\
a-Si & 26 & 4\,096 & 16 & 39.1 & 30.2 & 10.1\\
a-Si & 26 & 4\,096 & 32 & 19.8 & 15.2 & 5.16\\
a-Si & 26 & 4\,096 & 64 & 10.3 & 7.93 & 2.79\\
a-Si & 26 & 4\,096 & 128 & 6.02 & 4.79 & 1.81\\
a-Si & 26 & 32\,768 & 1 & --- & --- & ---\\
a-Si & 26 & 32\,768 & 16 & --- & --- & ---\\
a-Si & 26 & 32\,768 & 32 & 19.4 & 14.9 & 5.04\\
a-Si & 26 & 32\,768 & 64 & 9.68 & 7.44 & 2.61\\
a-Si & 26 & 32\,768 & 128 & 5.46 & 4.29 & 1.66\\
a-Si & 26 & 110\,592 & 1 & --- & --- & ---\\
a-Si & 26 & 110\,592 & 16 & --- & --- & ---\\
a-Si & 26 & 110\,592 & 32 & --- & --- & ---\\
a-Si & 26 & 110\,592 & 64 & 9.61 & 7.40 & 2.55\\
a-Si & 26 & 110\,592 & 128 & 5.35 & 4.24 & 1.65\\
\end{longtable}\endgroup

\begingroup\small\setlength{\tabcolsep}{4pt}
\begin{longtable}{lrrrrrrr}
\caption{Si--O levels 18--24 on 128 cores. EPYC 9554 single-run FP64 costs in \costunit. MTP-GPU denotes its CPU evaluator and Kokkos the MTP-Kokkos CPU pair style. Dashes denote skipped or unsupported cases. The 1 H200 column gives FP64 five-launch medians.}\label{tab:epyc-levels}\\
\toprule System & Level & Atoms & Cores & MLIP-2 & Kokkos & MTP-GPU & 1 H200\\\midrule\endfirsthead
\toprule System & Level & Atoms & Cores & MLIP-2 & Kokkos & MTP-GPU & 1 H200\\\midrule\endhead
\bottomrule\endfoot
c-Si & 18 & 13\,824 & 128 & 0.859 & 0.527 & 0.174 & 0.217\\
$\alpha$-quartz & 18 & 15\,552 & 128 & 1.33 & 0.791 & 0.236 & 0.311\\
c-Si & 20 & 13\,824 & 128 & 1.34 & 0.932 & 0.281 & 0.346\\
$\alpha$-quartz & 20 & 15\,552 & 128 & 2.04 & 1.25 & 0.369 & 0.441\\
c-Si & 22 & 13\,824 & 128 & 2.13 & 1.45 & 0.492 & 0.547\\
$\alpha$-quartz & 22 & 15\,552 & 128 & 3.21 & 2.02 & 0.583 & 0.661\\
c-Si & 24 & 13\,824 & 128 & 3.45 & 2.53 & 0.891 & 0.946\\
$\alpha$-quartz & 24 & 15\,552 & 128 & 4.80 & 3.28 & 1.02 & 1.08\\
\end{longtable}\endgroup

\begingroup\small\setlength{\tabcolsep}{4pt}
\begin{longtable}{lrrrrrrr}
\caption{Ta--V--Cr--W levels 4--28 on 128 cores. EPYC 9554 single-run FP64 costs in \costunit. MTP-GPU denotes its CPU evaluator and Kokkos the MTP-Kokkos CPU pair style. Dashes denote skipped or unsupported cases. The 1 H200 column gives FP64 five-launch medians.}\label{tab:epyc-alloy}\\
\toprule System & Level & Atoms & Cores & MLIP-2 & Kokkos & MTP-GPU & 1 H200\\\midrule\endfirsthead
\toprule System & Level & Atoms & Cores & MLIP-2 & Kokkos & MTP-GPU & 1 H200\\\midrule\endhead
\bottomrule\endfoot
Ta--V--Cr--W & 4 & 16\,000 & 128 & 0.0250 & --- & 0.0202 & 0.0759\\
Ta--V--Cr--W & 4 & 128\,000 & 128 & 0.0221 & --- & 0.0196 & 0.0559\\
Ta--V--Cr--W & 8 & 16\,000 & 128 & 0.0604 & 0.0426 & 0.0289 & 0.0900\\
Ta--V--Cr--W & 8 & 128\,000 & 128 & 0.0545 & 0.0362 & 0.0275 & 0.0667\\
Ta--V--Cr--W & 12 & 16\,000 & 128 & 0.197 & 0.116 & 0.0514 & 0.110\\
Ta--V--Cr--W & 12 & 128\,000 & 128 & 0.168 & 0.103 & 0.0493 & 0.0853\\
Ta--V--Cr--W & 16 & 16\,000 & 128 & 0.518 & 0.314 & 0.110 & 0.147\\
Ta--V--Cr--W & 16 & 128\,000 & 128 & 0.468 & 0.283 & 0.101 & 0.121\\
Ta--V--Cr--W & 20 & 16\,000 & 128 & 1.30 & 0.835 & 0.278 & 0.312\\
Ta--V--Cr--W & 20 & 128\,000 & 128 & 1.20 & 0.758 & 0.255 & 0.275\\
Ta--V--Cr--W & 24 & 16\,000 & 128 & 3.50 & 2.55 & 0.926 & 0.869\\
Ta--V--Cr--W & 24 & 128\,000 & 128 & 3.03 & 2.33 & 0.862 & 0.790\\
Ta--V--Cr--W & 28 & 16\,000 & 128 & 10.1 & 9.42 & 3.98 & 3.00\\
Ta--V--Cr--W & 28 & 128\,000 & 128 & 8.65 & 8.14 & 3.69 & 2.82\\
\end{longtable}\endgroup

\FloatBarrier
\section{Reproducing the analysis}
We generated the benchmark tables from the timing exports. From the root of the analysis package, the following commands rebuild the tables and plots for the metal, Si--O, Ta--V--Cr--W and EPYC comparisons:
\begin{quote}\small\ttfamily
python3 scripts/refresh\_tables.py\\
python3 scripts/plot\_results.py --only fig2\_metals fig3\_scope\\
\hspace*{1em}fig5\_alloy figS1\_sio figS5\_epyc\_cpu
\end{quote}
The second command is shown on two lines for space and runs as one command. The packaged export generator can also be run from the analysis root when the original raw-run directory tree is available:
\begin{quote}\small\ttfamily
python3 test/gpu/final\_paper\_results.py
\end{quote}
The analysis package records the software environment in \texttt{submission/environment.txt}. The public MTP-GPU repository is at \url{https://github.com/Masvelll/mlip-3-gpu}. The paper release (\href{https://github.com/Masvelll/mlip-3-gpu/tree/paper-2026-11-fp32}{\texttt{paper-2026-11-fp32}}, commit \texttt{b9beadb}) includes build instructions, examples and validation programs. The seven fitted Ta--V--Cr--W models accompany the benchmark data. The benchmark archive also includes the revised evaluation example and its reference outputs. The archive excludes the auxiliary Au/Cu, C/N and Pd production training sets and the complete raw-run logs.

\section{Auxiliary systems and validation scope}
The auxiliary gold/copper (Au/Cu) tests used an 802-atom slab at 300 K with frozen bottom layers and Nos\'e--Hoover-controlled middle layers; the potential is comparable in size to a level-16 MTP, and an atom has about 35 neighbors. The C/N MD system is nitrogen-doped diamond with one N substitution, lattice parameter 3.57 \AA, a level-16 two-species potential and NVT at 2800~K. The standalone evaluation of the 4096-atom configuration, the MD runs with 4097 and 13\,825 atoms, and the fitting sets with 96 and 476 configurations are distinct workloads. The Pd fitting set contains 2578 configurations. The Au/Cu, C/N and Pd cases are internal benchmark workloads; their production-model provenance is not documented here. The main text gives the sources of the models of Al, Mo, Si--O and Ta--V--Cr--W.

The Au/Cu and C/N checks above compare implementations for fixed coefficients. The fit errors in Section~\ref{sec:supp-fit} instead measure prediction errors against reference data. Section~\ref{sec:supp-fp32} compares precisions for fixed models and follows energy drift for 50 ps. The vacancy-aggregation application in Section~9 of the main text uses a separate level-12 carbon potential. Its production run started from a periodic 1000-site diamond cell with ten vacancies and used the NVT ensemble at 2500~K. The complete $1\,\mu$s trajectory of this run is provided as Video~1.

\section{Implementation arrays and source map}\label{sec:implementation-details}
The CPU evaluator stores per-neighbor quantities reused across moment components separately from the values at nodes of the contraction graph. Let $n$ denote the number of neighbors, $n_{cap}$ the allocated neighborhood capacity, $B$ the number of moment components formed by summing over neighbors, and $M$ the total number of slots for these components and the values computed from them. Let $K$ denote the number of radial channels, $R$ the radial-basis size and $P=1+\max(a_x+a_y+a_z)$. Let $m=4\lceil n_{cap}/4\rceil$ be the padded neighbor-column stride and $q=3P+2KP+2K+4$. The neighbor scratch contains $qm$ doubles. Including three coordinate and three derivative columns, the contiguous buffer reserves
\[
8+8\lceil 2R/8\rceil+(6+q)m
\]
doubles. The first eight allow the buffer to start at a 64-byte boundary. Padding each column to $m$ entries aligns it to at least 32 bytes. The graph needs another $2M$ doubles: one value $v_k$ per node for the forward calculation, and one derivative $\partial E_i/\partial v_k$ per node for the reverse calculation. The buffer reserves $n_{cap}$ integers for neighbor types. The evaluator builds the schedule of product terms once per potential. This schedule and the input and output arrays are separate from the per-neighborhood buffer.

For each neighbor, $KR$ coefficient products give the $K$ radial values shared by moment components with the same radial index. In the forward graph calculation, the FP64 CPU evaluator groups product terms by their target node and adds them in their original order. Once the reverse calculation gives the derivative of the site energy with respect to each moment component, the evaluator visits the neighbors a second time. It computes each component's coordinate derivative and immediately multiplies it by the corresponding site-energy derivative. Storing all three coordinate derivatives for every component and neighbor would require a Jacobian with $3Bn$ entries. The two-pass calculation avoids allocating this array.

\begin{table}[!htbp]\centering\small
\caption{Source locations for the method. Paths are relative to the release source root.}\label{tab:source-map}
\begin{tabularx}{\linewidth}{p{57mm}Y}\toprule
Source & Role\\\midrule
\texttt{src/mtpr\_flat\_core.h} & Exact radial recurrence, $(\mu,k)$ reuse, two-pass CPU evaluator and contraction graph grouped by target node\\
\texttt{src/mtpr.cpp}, \texttt{src/mtpr.h} & Gather schedule construction and aligned CPU buffers\\
\texttt{src/mtpr\_flat\_core\_prec.h} & CPU single-precision reference template\\
\texttt{src/gpu/mtpr\_cuda.cu} & FP64/FP32 block template, power cache, graph schedule, memory variants, selection, transfers and reductions\\
\texttt{src/gpu/mtpr\_cuda\_pot.cpp} & LAMMPS/configuration adapters and fallback routing\\
\texttt{src/gpu/mtpr\_cuda\_train.cu} & Training forward/gradient kernels and least-squares assembly\\
\texttt{src/gpu/mtpr\_cuda\_loss.cpp} & Node-local rank groups, dataset cache and host loss derivatives\\
\texttt{src/mtpr\_trainer.cpp} & Linear solve, optimizer and retained loss normalization\\
\texttt{src/gpu/parity\_test\_gpu.cpp} & Static inference energy, force, stress and site-energy comparisons\\
\texttt{src/gpu/grad\_test\_gpu.cpp} & Defined relative GPU training-gradient comparisons\\
\texttt{src/gpu/slae\_test\_gpu.cpp} & Weighted normal-matrix and right-hand-side comparisons\\\bottomrule
\end{tabularx}
\end{table}

In the direct LAMMPS interface, each evaluator call sends three position components and one integer type per local or ghost atom, a center index and offset per site, a terminal offset and one integer per neighbor-list entry. The general path also sends a lattice shift per neighbor. The GPU returns site energies, three force components per local or ghost atom and nine virial components. These counts exclude alignment and padding. Potential tables are initialized separately. Both paths reuse the staging buffers and device allocations, but packed indices can still be transferred when LAMMPS reuses its list.

For fitting, the workspace uses shared memory by default. The user can select global memory by setting \texttt{MLIP\_GPU\_TRAIN\_WS=global}. An unsupported potential or insufficient workspace triggers a warning and a CPU fallback.

The level-28 fit for Ta--V--Cr--W required about 278 kB per site for forward and gradient evaluation. This exceeded the available shared memory, so we used global workspace for the fit in Table~10 of the main text.

\section{Checking fitting gradients against the CPU reference}
We evaluated the same arrays on the CPU and GPU and divided the largest absolute difference by the largest absolute element of the CPU reference array. Table~\ref{tab:training-parity} reports this dimensionless measure separately for the coefficient gradient, forces and stresses. Each column therefore has its own normalization.
\begin{table}[!htbp]\centering\small
\caption{GPU-training consistency checks. Each entry is $\max|a-b|/\max|b|$ for the indicated array, with the CPU as reference; all values are dimensionless. The checks cover the development configurations listed here.}\label{tab:training-parity}
\begin{tabularx}{\linewidth}{Yrrr}\toprule
Case / device & Gradient & Forces & Stress\\\midrule
C/N level 24, 863 atoms / A100 & $2.0\times10^{-14}$ & $1.2\times10^{-14}$ & $6.7\times10^{-14}$\\
C/N level 16 / A100 & $8.2\times10^{-15}$ & $8.4\times10^{-15}$ & $4.7\times10^{-14}$\\
Three-species repulsive model / A100 & $7.2\times10^{-16}$ & $1.1\times10^{-15}$ & $2.0\times10^{-15}$\\
Pd / A100 & $1.3\times10^{-14}$ & $1.6\times10^{-15}$ & $5.1\times10^{-15}$\\\bottomrule
\end{tabularx}
\end{table}

The checks use \texttt{grad\_test\_gpu.cpp} (Table~\ref{tab:source-map}). On H200 the relative gradient differences were $2.0\times10^{-14}$ at level 24 and $8.3\times10^{-15}$ at level 16. Fitting uses fixed-order reductions for repeated evaluations. The MD evaluator accumulates force contributions with atomic additions, for which the order can vary.

\FloatBarrier
\section{Single-precision mode}\label{sec:supp-fp32}
To measure the effect of precision alone, we evaluated each configuration twice with fixed potential coefficients. In single-precision MD, the evaluator rounds each neighbor displacement once and computes the radial factors, moment components, contraction graph and coordinate derivatives in FP32. It accumulates site energies and sums over atoms in FP64. The GPU reduces the local central-atom force and virial in FP32 before adding them to the double-precision output. Table~\ref{tab:fp32-accuracy} gives differences from the FP64 reference. Table~\ref{tab:fp32-tolerances} gives the acceptance tolerances used before each release timing run. The GPU NVE and relaxation tests used the precision-validation build in Table~\ref{tab:supp-builds} before the release timing campaign.

\begin{table}[!htbp]\centering\small
\caption{Largest reported FP32--FP64 differences over the stated test sets. For Cartesian force components, the CPU rows give the RMS and maximum absolute differences, and the GPU row gives the maximum absolute difference. The fitting tables report per-atom force-vector RMSE.}\label{tab:fp32-accuracy}
\begin{tabularx}{\linewidth}{Yp{28mm}rrr}\toprule
Comparison & Extent & Energy & \shortstack{RMS component\\difference} & \shortstack{Max. absolute\\component difference}\\
 & & meV/atom & meV/\AA & meV/\AA\\\midrule
CPU: Ta--V--Cr--W, L4--28 & 1455 configurations & 0.0053 & 0.0084 & 0.27\\
CPU: C/N, L24 & 476 configurations & 0.0053 & 0.016 & 0.34\\
CPU: Si--O, L18--26 & 2 cells, 4168 atoms & 0.0051 & 0.0081 & 0.036\\
GPU vs FP64 CPU & C/N L16,24; Ta--V--Cr--W L8,24,28; Si--O L26 & 0.007 & --- & 0.12\\\bottomrule
\end{tabularx}
\end{table}

The precision test used the previously fitted C/N potential \texttt{fitted4\_24\_short.mtp} on the same 476 configurations used for the fits in Section~\ref{sec:supp-fit}. Its reference-data RMSEs are 5.5 meV/atom for energy and 217 meV/\AA\ per Cartesian force component. Section~\ref{sec:supp-fit} reports force-vector RMSEs for the newly fitted coefficients. The arithmetic differences are three to four orders of magnitude smaller. They do not bound errors for untested models or configurations.

\begin{table}[!htbp]\centering\small
\caption{Energy drift in meV atom$^{-1}$ ns$^{-1}$ for 50 ps NVE runs on RTX 4500 Ada, with a 1 fs time step. Energies are reevaluated in FP64 on each trajectory. The perturbed FP64 run changes the last digit of the initial velocities. These are individual trajectories, not uncertainty intervals.}\label{tab:fp32-nve}
\begin{tabularx}{\linewidth}{Yrrr}\toprule
System & FP64 & FP32 & FP64, perturbed\\\midrule
Al, 500 atoms, L16, 600~K & $-0.007$ & $-0.003$ & $-0.016$\\
c-Si, 512 atoms, Si--O L26, 1500~K & $+0.28$ & $+0.09$ & $+0.03$\\
Ta--V--Cr--W, 2000 atoms, L28, 2000~K & $+0.015$ & $+0.007$ & $-0.006$\\
C/N, 1001 atoms, L24, 2800~K & $+3.6$ & $+1.6$ & $+1.3$\\\bottomrule
\end{tabularx}
\end{table}

In each of the four 50 ps runs, the magnitude of the FP32 energy drift was at most that of the unperturbed FP64 trajectory (Table~\ref{tab:fp32-nve}). Perturbing the last digit of the initial velocities also changed the FP64 drift. These individual trajectories therefore establish the scale of variation over the measured 50 ps. Across the saved frames of the four trajectories, the largest absolute FP32--FP64 difference in any Cartesian force component was approximately $1.0\times10^{-4}$ eV/\AA. The energy differences stayed below 0.003 meV/atom and the RMS pressure differences below 0.8 bar.

Single-precision energy noise is 1--7 $\mu$eV per atom and grows approximately as $\sqrt{N_{\mathrm{at}}}$ in the total cell energy. FIRE reaches a force target of $10^{-3}$ eV/\AA\ in the same number of iterations as FP64, with energy differences of $2\times10^{-6}$ meV/atom at the relaxed endpoints. At a target of $10^{-4}$ eV/\AA, the maximum per-atom force magnitude reevaluated in FP64 reached 1.4 times the target. Conjugate-gradient minimization instead stops with a zero line-search step in the tested cases, with either quadratic or backtracking line search. For a C/N interstitial in a 1001-atom cell, the stalled endpoint is 6.2 eV above the minimum despite forces of 0.004--0.04 eV/\AA. LAMMPS gives no warning for this combination of precision and line search. The single-precision mode of the release build is therefore intended for MD and for FIRE relaxation at tolerances above this noise floor. The mixed-precision C/N fit in the main text used a separate development build.

\begin{table}[!htbp]\centering\small
\caption{Pre-timing tolerances against the FP64 CPU reference. Each limit combines absolute and relative terms, using the reference energy per atom or maximum absolute component as the relative scale. All release launches pass the checks for 21 model/structure families in both precisions.}\label{tab:fp32-tolerances}
\begin{tabular}{lll}\toprule
Quantity & FP64 limit & FP32 limit\\\midrule
Energy (eV/atom) & $10^{-9}+10^{-10}|E|$ & $10^{-5}+10^{-6}|E|$\\
Force (eV/\AA) & $10^{-7}+10^{-10}\max|F|$ & $10^{-3}+2\times10^{-5}\max|F|$\\
Pressure (bar) & $10^{-4}+10^{-10}\max|P|$ & $5+10^{-5}\max|P|$\\\bottomrule
\end{tabular}
\end{table}
\FloatBarrier
\subsection{One-GPU timing tables}
Tables~\ref{tab:fp32-A100}--\ref{tab:fp32-RTX4500Ada} compare single- and double-precision MD for the 62 benchmark cases. For each case we used the same release executable and recorded five independent launches at each precision. The CPU FP32 implementation serves as a precision reference and does not use the optimized FP64 evaluation of the contraction graph; its costs are retained in \texttt{cpu\_timings.csv}, but the main CPU comparisons use FP64.
\begingroup\small\setlength{\tabcolsep}{4pt}
\begin{longtable}{lrrrrr}
\caption{A100 80 GB: one-GPU FP64 and FP32 costs in \costunit. Medians and [minimum, maximum] of five launches; daggers mark spreads above 5\%. $S_{32}=c_{64}/c_{32}$.}\label{tab:fp32-A100}\\
\toprule System & Level & Atoms & FP64 & FP32 & $S_{32}$\\\midrule\endfirsthead
\toprule System & Level & Atoms & FP64 & FP32 & $S_{32}$\\\midrule\endhead
\bottomrule\endfoot
Al & 16 & 500 & \shortstack[r]{0.4232\\{\footnotesize [0.4225, 0.4424]}} & \shortstack[r]{0.2742$^{\dagger}$\\{\footnotesize [0.2735, 0.2934]}} & 1.54\\[3pt]
Al & 16 & 2\,048 & \shortstack[r]{0.3616\\{\footnotesize [0.3611, 0.3695]}} & \shortstack[r]{0.2231\\{\footnotesize [0.2195, 0.2256]}} & 1.62\\[3pt]
Al & 16 & 4\,000 & \shortstack[r]{0.2893\\{\footnotesize [0.2884, 0.2975]}} & \shortstack[r]{0.1733\\{\footnotesize [0.1729, 0.1736]}} & 1.67\\[3pt]
Al & 16 & 6\,912 & \shortstack[r]{0.2651\\{\footnotesize [0.2648, 0.2652]}} & \shortstack[r]{0.1557\\{\footnotesize [0.1557, 0.1559]}} & 1.70\\[3pt]
Al & 16 & 16\,384 & \shortstack[r]{0.2511\\{\footnotesize [0.2508, 0.2511]}} & \shortstack[r]{0.148\\{\footnotesize [0.1478, 0.154]}} & 1.70\\[3pt]
Al & 16 & 32\,000 & \shortstack[r]{0.2545\\{\footnotesize [0.2542, 0.2546]}} & \shortstack[r]{0.1528\\{\footnotesize [0.1526, 0.1531]}} & 1.67\\[3pt]
Al & 16 & 62\,500 & \shortstack[r]{0.2427\\{\footnotesize [0.2425, 0.2521]}} & \shortstack[r]{0.1442\\{\footnotesize [0.1438, 0.1507]}} & 1.68\\[3pt]
Al & 16 & 131\,072 & \shortstack[r]{0.2444\\{\footnotesize [0.2425, 0.2446]}} & \shortstack[r]{0.1455\\{\footnotesize [0.1453, 0.1457]}} & 1.68\\[3pt]
Al & 16 & 256\,000 & \shortstack[r]{0.2486\\{\footnotesize [0.2483, 0.2488]}} & \shortstack[r]{0.1502\\{\footnotesize [0.1497, 0.1551]}} & 1.66\\[3pt]
Al & 16 & 500\,000 & \shortstack[r]{0.2471\\{\footnotesize [0.2463, 0.2516]}} & \shortstack[r]{0.1489\\{\footnotesize [0.1483, 0.1493]}} & 1.66\\[3pt]
Mo & 16 & 432 & \shortstack[r]{0.3213\\{\footnotesize [0.3192, 0.3221]}} & \shortstack[r]{0.2107$^{\dagger}$\\{\footnotesize [0.2098, 0.2268]}} & 1.52\\[3pt]
Mo & 16 & 2\,000 & \shortstack[r]{0.2383$^{\dagger}$\\{\footnotesize [0.2366, 0.2649]}} & \shortstack[r]{0.1449\\{\footnotesize [0.1434, 0.1456]}} & 1.64\\[3pt]
Mo & 16 & 4\,394 & \shortstack[r]{0.173\\{\footnotesize [0.1725, 0.1751]}} & \shortstack[r]{0.09681$^{\dagger}$\\{\footnotesize [0.09561, 0.1015]}} & 1.79\\[3pt]
Mo & 16 & 6\,750 & \shortstack[r]{0.1606\\{\footnotesize [0.1604, 0.1609]}} & \shortstack[r]{0.08863$^{\dagger}$\\{\footnotesize [0.0885, 0.09361]}} & 1.81\\[3pt]
Mo & 16 & 16\,000 & \shortstack[r]{0.1492\\{\footnotesize [0.1477, 0.1507]}} & \shortstack[r]{0.07912\\{\footnotesize [0.079, 0.08009]}} & 1.89\\[3pt]
Mo & 16 & 31\,250 & \shortstack[r]{0.1426\\{\footnotesize [0.1426, 0.1441]}} & \shortstack[r]{0.07646\\{\footnotesize [0.07639, 0.07694]}} & 1.87\\[3pt]
Mo & 16 & 65\,536 & \shortstack[r]{0.14\\{\footnotesize [0.1399, 0.1408]}} & \shortstack[r]{0.07592$^{\dagger}$\\{\footnotesize [0.07533, 0.07944]}} & 1.84\\[3pt]
Mo & 16 & 128\,000 & \shortstack[r]{0.1401\\{\footnotesize [0.1398, 0.1404]}} & \shortstack[r]{0.0754\\{\footnotesize [0.07524, 0.07543]}} & 1.86\\[3pt]
Mo & 16 & 250\,000 & \shortstack[r]{0.1443\\{\footnotesize [0.1441, 0.1447]}} & \shortstack[r]{0.07876\\{\footnotesize [0.07865, 0.07971]}} & 1.83\\[3pt]
Mo & 16 & 500\,094 & \shortstack[r]{0.1459\\{\footnotesize [0.1452, 0.1463]}} & \shortstack[r]{0.07952$^{\dagger}$\\{\footnotesize [0.07935, 0.08388]}} & 1.84\\[3pt]
c-Si & 18 & 13\,824 & \shortstack[r]{0.3138\\{\footnotesize [0.3134, 0.3238]}} & \shortstack[r]{0.1763\\{\footnotesize [0.1763, 0.1767]}} & 1.78\\[3pt]
c-Si & 18 & 110\,592 & \shortstack[r]{0.3039\\{\footnotesize [0.3035, 0.3046]}} & \shortstack[r]{0.1758\\{\footnotesize [0.1755, 0.1765]}} & 1.73\\[3pt]
c-Si & 20 & 13\,824 & \shortstack[r]{0.5197\\{\footnotesize [0.5196, 0.5238]}} & \shortstack[r]{0.2754\\{\footnotesize [0.2748, 0.2777]}} & 1.89\\[3pt]
c-Si & 20 & 110\,592 & \shortstack[r]{0.5225\\{\footnotesize [0.5224, 0.525]}} & \shortstack[r]{0.268\\{\footnotesize [0.267, 0.2683]}} & 1.95\\[3pt]
c-Si & 22 & 13\,824 & \shortstack[r]{0.8842\\{\footnotesize [0.8841, 0.8861]}} & \shortstack[r]{0.601\\{\footnotesize [0.6008, 0.601]}} & 1.47\\[3pt]
c-Si & 22 & 110\,592 & \shortstack[r]{0.8845\\{\footnotesize [0.8841, 0.8875]}} & \shortstack[r]{0.5901\\{\footnotesize [0.5898, 0.5924]}} & 1.50\\[3pt]
c-Si & 24 & 13\,824 & \shortstack[r]{1.725\\{\footnotesize [1.725, 1.725]}} & \shortstack[r]{1.126\\{\footnotesize [1.126, 1.133]}} & 1.53\\[3pt]
c-Si & 24 & 110\,592 & \shortstack[r]{1.705\\{\footnotesize [1.704, 1.705]}} & \shortstack[r]{1.111\\{\footnotesize [1.104, 1.113]}} & 1.54\\[3pt]
c-Si & 26 & 512 & \shortstack[r]{3.994\\{\footnotesize [3.987, 3.999]}} & \shortstack[r]{3.01\\{\footnotesize [3.009, 3.012]}} & 1.33\\[3pt]
c-Si & 26 & 1\,728 & \shortstack[r]{4.493\\{\footnotesize [4.491, 4.515]}} & \shortstack[r]{3.522\\{\footnotesize [3.52, 3.551]}} & 1.28\\[3pt]
c-Si & 26 & 4\,096 & \shortstack[r]{3.403\\{\footnotesize [3.402, 3.411]}} & \shortstack[r]{2.605\\{\footnotesize [2.595, 2.611]}} & 1.31\\[3pt]
c-Si & 26 & 13\,824 & \shortstack[r]{3.25\\{\footnotesize [3.249, 3.252]}} & \shortstack[r]{2.199\\{\footnotesize [2.196, 2.203]}} & 1.48\\[3pt]
c-Si & 26 & 32\,768 & \shortstack[r]{3.245\\{\footnotesize [3.243, 3.245]}} & \shortstack[r]{2.146\\{\footnotesize [2.145, 2.146]}} & 1.51\\[3pt]
c-Si & 26 & 110\,592 & \shortstack[r]{3.273\\{\footnotesize [3.272, 3.274]}} & \shortstack[r]{2.232\\{\footnotesize [2.231, 2.236]}} & 1.47\\[3pt]
c-Si & 26 & 262\,144 & \shortstack[r]{3.259\\{\footnotesize [3.258, 3.26]}} & \shortstack[r]{2.462\\{\footnotesize [2.46, 2.464]}} & 1.32\\[3pt]
$\alpha$-quartz & 18 & 15\,552 & \shortstack[r]{0.4673$^{\dagger}$\\{\footnotesize [0.4671, 0.4999]}} & \shortstack[r]{0.25\\{\footnotesize [0.2498, 0.2602]}} & 1.87\\[3pt]
$\alpha$-quartz & 20 & 15\,552 & \shortstack[r]{0.6858\\{\footnotesize [0.685, 0.6891]}} & \shortstack[r]{0.38\\{\footnotesize [0.3799, 0.3831]}} & 1.80\\[3pt]
$\alpha$-quartz & 22 & 15\,552 & \shortstack[r]{1.143\\{\footnotesize [1.143, 1.144]}} & \shortstack[r]{0.6753\\{\footnotesize [0.6749, 0.6756]}} & 1.69\\[3pt]
$\alpha$-quartz & 24 & 15\,552 & \shortstack[r]{2.065\\{\footnotesize [2.064, 2.066]}} & \shortstack[r]{1.404\\{\footnotesize [1.4, 1.407]}} & 1.47\\[3pt]
$\alpha$-quartz & 26 & 576 & \shortstack[r]{6.23\\{\footnotesize [6.229, 6.232]}} & \shortstack[r]{5.179\\{\footnotesize [5.178, 5.181]}} & 1.20\\[3pt]
$\alpha$-quartz & 26 & 1\,944 & \shortstack[r]{4.91\\{\footnotesize [4.908, 4.915]}} & \shortstack[r]{3.75\\{\footnotesize [3.732, 3.791]}} & 1.31\\[3pt]
$\alpha$-quartz & 26 & 4\,608 & \shortstack[r]{3.961\\{\footnotesize [3.96, 3.968]}} & \shortstack[r]{2.803\\{\footnotesize [2.802, 2.805]}} & 1.41\\[3pt]
$\alpha$-quartz & 26 & 15\,552 & \shortstack[r]{3.705\\{\footnotesize [3.704, 3.705]}} & \shortstack[r]{2.55\\{\footnotesize [2.55, 2.553]}} & 1.45\\[3pt]
$\alpha$-quartz & 26 & 36\,864 & \shortstack[r]{3.669\\{\footnotesize [3.668, 3.671]}} & \shortstack[r]{2.516\\{\footnotesize [2.515, 2.52]}} & 1.46\\[3pt]
$\alpha$-quartz & 26 & 124\,416 & \shortstack[r]{3.624\\{\footnotesize [3.623, 3.626]}} & \shortstack[r]{2.628\\{\footnotesize [2.627, 2.637]}} & 1.38\\[3pt]
a-Si & 26 & 4\,096 & \shortstack[r]{3.466\\{\footnotesize [3.46, 3.468]}} & \shortstack[r]{2.644\\{\footnotesize [2.643, 2.676]}} & 1.31\\[3pt]
a-Si & 26 & 32\,768 & \shortstack[r]{3.344\\{\footnotesize [3.341, 3.347]}} & \shortstack[r]{2.19\\{\footnotesize [2.189, 2.191]}} & 1.53\\[3pt]
a-Si & 26 & 110\,592 & \shortstack[r]{3.301\\{\footnotesize [3.301, 3.303]}} & \shortstack[r]{2.289$^{\dagger}$\\{\footnotesize [2.127, 2.29]}} & 1.44\\[3pt]
Ta--V--Cr--W & 4 & 16\,000 & \shortstack[r]{0.09063$^{\dagger}$\\{\footnotesize [0.09045, 0.09794]}} & \shortstack[r]{0.08035\\{\footnotesize [0.08034, 0.08267]}} & 1.13\\[3pt]
Ta--V--Cr--W & 4 & 128\,000 & \shortstack[r]{0.07072\\{\footnotesize [0.07048, 0.07371]}} & \shortstack[r]{0.06068\\{\footnotesize [0.06023, 0.06074]}} & 1.17\\[3pt]
Ta--V--Cr--W & 8 & 16\,000 & \shortstack[r]{0.1097$^{\dagger}$\\{\footnotesize [0.1095, 0.1161]}} & \shortstack[r]{0.0861\\{\footnotesize [0.08606, 0.08626]}} & 1.27\\[3pt]
Ta--V--Cr--W & 8 & 128\,000 & \shortstack[r]{0.08636\\{\footnotesize [0.08598, 0.08886]}} & \shortstack[r]{0.06476\\{\footnotesize [0.06434, 0.06541]}} & 1.33\\[3pt]
Ta--V--Cr--W & 12 & 16\,000 & \shortstack[r]{0.1386\\{\footnotesize [0.1384, 0.1387]}} & \shortstack[r]{0.09592\\{\footnotesize [0.09559, 0.09662]}} & 1.44\\[3pt]
Ta--V--Cr--W & 12 & 128\,000 & \shortstack[r]{0.1151\\{\footnotesize [0.1145, 0.1161]}} & \shortstack[r]{0.07528\\{\footnotesize [0.07432, 0.07544]}} & 1.53\\[3pt]
Ta--V--Cr--W & 16 & 16\,000 & \shortstack[r]{0.2007\\{\footnotesize [0.2005, 0.2008]}} & \shortstack[r]{0.1257\\{\footnotesize [0.1256, 0.1291]}} & 1.60\\[3pt]
Ta--V--Cr--W & 16 & 128\,000 & \shortstack[r]{0.1765\\{\footnotesize [0.1755, 0.1766]}} & \shortstack[r]{0.1065\\{\footnotesize [0.1063, 0.1113]}} & 1.66\\[3pt]
Ta--V--Cr--W & 20 & 16\,000 & \shortstack[r]{0.4836\\{\footnotesize [0.4835, 0.4859]}} & \shortstack[r]{0.2627\\{\footnotesize [0.2624, 0.2629]}} & 1.84\\[3pt]
Ta--V--Cr--W & 20 & 128\,000 & \shortstack[r]{0.4641\\{\footnotesize [0.4633, 0.4674]}} & \shortstack[r]{0.2381\\{\footnotesize [0.2378, 0.239]}} & 1.95\\[3pt]
Ta--V--Cr--W & 24 & 16\,000 & \shortstack[r]{1.661\\{\footnotesize [1.661, 1.663]}} & \shortstack[r]{1.066\\{\footnotesize [1.065, 1.067]}} & 1.56\\[3pt]
Ta--V--Cr--W & 24 & 128\,000 & \shortstack[r]{1.631\\{\footnotesize [1.63, 1.631]}} & \shortstack[r]{1.045\\{\footnotesize [1.045, 1.061]}} & 1.56\\[3pt]
Ta--V--Cr--W & 28 & 16\,000 & \shortstack[r]{6.165\\{\footnotesize [6.165, 6.166]}} & \shortstack[r]{4.409\\{\footnotesize [4.397, 4.414]}} & 1.40\\[3pt]
Ta--V--Cr--W & 28 & 128\,000 & \shortstack[r]{6.045\\{\footnotesize [6.044, 6.046]}} & \shortstack[r]{5.259\\{\footnotesize [5.251, 5.261]}} & 1.15\\[3pt]
\end{longtable}\endgroup

\begingroup\small\setlength{\tabcolsep}{4pt}
\begin{longtable}{lrrrrr}
\caption{H200 NVL: one-GPU FP64 and FP32 costs in \costunit. Medians and [minimum, maximum] of five launches; daggers mark spreads above 5\%. $S_{32}=c_{64}/c_{32}$.}\label{tab:fp32-H200}\\
\toprule System & Level & Atoms & FP64 & FP32 & $S_{32}$\\\midrule\endfirsthead
\toprule System & Level & Atoms & FP64 & FP32 & $S_{32}$\\\midrule\endhead
\bottomrule\endfoot
Al & 16 & 500 & \shortstack[r]{0.3418\\{\footnotesize [0.3411, 0.3432]}} & \shortstack[r]{0.2264\\{\footnotesize [0.2263, 0.2284]}} & 1.51\\[3pt]
Al & 16 & 2\,048 & \shortstack[r]{0.2866\\{\footnotesize [0.2862, 0.29]}} & \shortstack[r]{0.1766\\{\footnotesize [0.1761, 0.1773]}} & 1.62\\[3pt]
Al & 16 & 4\,000 & \shortstack[r]{0.2162\\{\footnotesize [0.216, 0.2165]}} & \shortstack[r]{0.1387\\{\footnotesize [0.1383, 0.1388]}} & 1.56\\[3pt]
Al & 16 & 6\,912 & \shortstack[r]{0.1951\\{\footnotesize [0.1948, 0.1952]}} & \shortstack[r]{0.1214\\{\footnotesize [0.1211, 0.1217]}} & 1.61\\[3pt]
Al & 16 & 16\,384 & \shortstack[r]{0.1798\\{\footnotesize [0.1797, 0.1799]}} & \shortstack[r]{0.1111\\{\footnotesize [0.111, 0.1114]}} & 1.62\\[3pt]
Al & 16 & 32\,000 & \shortstack[r]{0.1841\\{\footnotesize [0.1837, 0.186]}} & \shortstack[r]{0.1169\\{\footnotesize [0.1167, 0.1171]}} & 1.58\\[3pt]
Al & 16 & 62\,500 & \shortstack[r]{0.1732\\{\footnotesize [0.1725, 0.1734]}} & \shortstack[r]{0.1067\\{\footnotesize [0.1062, 0.1068]}} & 1.62\\[3pt]
Al & 16 & 131\,072 & \shortstack[r]{0.1725\\{\footnotesize [0.1717, 0.1736]}} & \shortstack[r]{0.108\\{\footnotesize [0.1075, 0.1089]}} & 1.60\\[3pt]
Al & 16 & 256\,000 & \shortstack[r]{0.1764\\{\footnotesize [0.1761, 0.1768]}} & \shortstack[r]{0.1097\\{\footnotesize [0.1091, 0.1118]}} & 1.61\\[3pt]
Al & 16 & 500\,000 & \shortstack[r]{0.17\\{\footnotesize [0.1696, 0.1709]}} & \shortstack[r]{0.1115$^{\dagger}$\\{\footnotesize [0.1064, 0.1125]}} & 1.52\\[3pt]
Mo & 16 & 432 & \shortstack[r]{0.2747\\{\footnotesize [0.2739, 0.2752]}} & \shortstack[r]{0.1791\\{\footnotesize [0.1789, 0.1836]}} & 1.53\\[3pt]
Mo & 16 & 2\,000 & \shortstack[r]{0.1921\\{\footnotesize [0.1918, 0.1943]}} & \shortstack[r]{0.12\\{\footnotesize [0.1198, 0.1202]}} & 1.60\\[3pt]
Mo & 16 & 4\,394 & \shortstack[r]{0.1317\\{\footnotesize [0.1314, 0.1324]}} & \shortstack[r]{0.07354\\{\footnotesize [0.07315, 0.0744]}} & 1.79\\[3pt]
Mo & 16 & 6\,750 & \shortstack[r]{0.1181\\{\footnotesize [0.1178, 0.1185]}} & \shortstack[r]{0.06594\\{\footnotesize [0.06529, 0.06625]}} & 1.79\\[3pt]
Mo & 16 & 16\,000 & \shortstack[r]{0.1133\\{\footnotesize [0.1118, 0.1148]}} & \shortstack[r]{0.05457\\{\footnotesize [0.05445, 0.05585]}} & 2.08\\[3pt]
Mo & 16 & 31\,250 & \shortstack[r]{0.1011\\{\footnotesize [0.101, 0.1012]}} & \shortstack[r]{0.05136\\{\footnotesize [0.05133, 0.05145]}} & 1.97\\[3pt]
Mo & 16 & 65\,536 & \shortstack[r]{0.09702\\{\footnotesize [0.09698, 0.09736]}} & \shortstack[r]{0.04973\\{\footnotesize [0.04969, 0.04996]}} & 1.95\\[3pt]
Mo & 16 & 128\,000 & \shortstack[r]{0.1034\\{\footnotesize [0.1032, 0.1036]}} & \shortstack[r]{0.04999\\{\footnotesize [0.04989, 0.05037]}} & 2.07\\[3pt]
Mo & 16 & 250\,000 & \shortstack[r]{0.1095\\{\footnotesize [0.1092, 0.1098]}} & \shortstack[r]{0.05104\\{\footnotesize [0.05091, 0.05133]}} & 2.15\\[3pt]
Mo & 16 & 500\,094 & \shortstack[r]{0.1005\\{\footnotesize [0.1003, 0.1013]}} & \shortstack[r]{0.05154\\{\footnotesize [0.05139, 0.05226]}} & 1.95\\[3pt]
c-Si & 18 & 13\,824 & \shortstack[r]{0.2168\\{\footnotesize [0.2166, 0.2172]}} & \shortstack[r]{0.1246\\{\footnotesize [0.1246, 0.1247]}} & 1.74\\[3pt]
c-Si & 18 & 110\,592 & \shortstack[r]{0.2072$^{\dagger}$\\{\footnotesize [0.1732, 0.2076]}} & \shortstack[r]{0.1235\\{\footnotesize [0.1233, 0.125]}} & 1.68\\[3pt]
c-Si & 20 & 13\,824 & \shortstack[r]{0.3459\\{\footnotesize [0.3457, 0.3467]}} & \shortstack[r]{0.1839\\{\footnotesize [0.1837, 0.184]}} & 1.88\\[3pt]
c-Si & 20 & 110\,592 & \shortstack[r]{0.3094\\{\footnotesize [0.3092, 0.3096]}} & \shortstack[r]{0.1796\\{\footnotesize [0.1775, 0.1813]}} & 1.72\\[3pt]
c-Si & 22 & 13\,824 & \shortstack[r]{0.5468\\{\footnotesize [0.5462, 0.5474]}} & \shortstack[r]{0.3542\\{\footnotesize [0.354, 0.3549]}} & 1.54\\[3pt]
c-Si & 22 & 110\,592 & \shortstack[r]{0.4872\\{\footnotesize [0.4868, 0.4881]}} & \shortstack[r]{0.3327\\{\footnotesize [0.3321, 0.333]}} & 1.46\\[3pt]
c-Si & 24 & 13\,824 & \shortstack[r]{0.9464\\{\footnotesize [0.9456, 0.9474]}} & \shortstack[r]{0.6108\\{\footnotesize [0.6098, 0.6111]}} & 1.55\\[3pt]
c-Si & 24 & 110\,592 & \shortstack[r]{0.8464\\{\footnotesize [0.8452, 0.847]}} & \shortstack[r]{0.5529\\{\footnotesize [0.5525, 0.5536]}} & 1.53\\[3pt]
c-Si & 26 & 512 & \shortstack[r]{2.634\\{\footnotesize [2.633, 2.635]}} & \shortstack[r]{2.286\\{\footnotesize [2.285, 2.291]}} & 1.15\\[3pt]
c-Si & 26 & 1\,728 & \shortstack[r]{3.162\\{\footnotesize [3.161, 3.163]}} & \shortstack[r]{2.418\\{\footnotesize [2.417, 2.422]}} & 1.31\\[3pt]
c-Si & 26 & 4\,096 & \shortstack[r]{1.798$^{\dagger}$\\{\footnotesize [1.796, 2.21]}} & \shortstack[r]{1.453\\{\footnotesize [1.451, 1.454]}} & 1.24\\[3pt]
c-Si & 26 & 13\,824 & \shortstack[r]{1.691$^{\dagger}$\\{\footnotesize [1.689, 2.036]}} & \shortstack[r]{1.18\\{\footnotesize [1.18, 1.182]}} & 1.43\\[3pt]
c-Si & 26 & 32\,768 & \shortstack[r]{1.592$^{\dagger}$\\{\footnotesize [1.591, 1.973]}} & \shortstack[r]{1.12\\{\footnotesize [1.119, 1.121]}} & 1.42\\[3pt]
c-Si & 26 & 110\,592 & \shortstack[r]{1.521\\{\footnotesize [1.521, 1.522]}} & \shortstack[r]{1.067\\{\footnotesize [1.066, 1.068]}} & 1.43\\[3pt]
c-Si & 26 & 262\,144 & \shortstack[r]{1.525\\{\footnotesize [1.523, 1.526]}} & \shortstack[r]{1.06\\{\footnotesize [1.059, 1.061]}} & 1.44\\[3pt]
$\alpha$-quartz & 18 & 15\,552 & \shortstack[r]{0.3105\\{\footnotesize [0.3103, 0.3106]}} & \shortstack[r]{0.177\\{\footnotesize [0.1768, 0.177]}} & 1.75\\[3pt]
$\alpha$-quartz & 20 & 15\,552 & \shortstack[r]{0.4414\\{\footnotesize [0.4412, 0.442]}} & \shortstack[r]{0.2435\\{\footnotesize [0.2433, 0.2437]}} & 1.81\\[3pt]
$\alpha$-quartz & 22 & 15\,552 & \shortstack[r]{0.6609\\{\footnotesize [0.6596, 0.6622]}} & \shortstack[r]{0.459\\{\footnotesize [0.4587, 0.4598]}} & 1.44\\[3pt]
$\alpha$-quartz & 24 & 15\,552 & \shortstack[r]{1.082\\{\footnotesize [1.081, 1.083]}} & \shortstack[r]{0.7216\\{\footnotesize [0.7208, 0.7225]}} & 1.50\\[3pt]
$\alpha$-quartz & 26 & 576 & \shortstack[r]{4.725\\{\footnotesize [4.722, 4.731]}} & \shortstack[r]{3.887\\{\footnotesize [3.884, 3.897]}} & 1.22\\[3pt]
$\alpha$-quartz & 26 & 1\,944 & \shortstack[r]{3.21\\{\footnotesize [3.207, 3.213]}} & \shortstack[r]{2.535\\{\footnotesize [2.534, 2.54]}} & 1.27\\[3pt]
$\alpha$-quartz & 26 & 4\,608 & \shortstack[r]{2.095\\{\footnotesize [2.091, 2.097]}} & \shortstack[r]{1.629\\{\footnotesize [1.628, 1.63]}} & 1.29\\[3pt]
$\alpha$-quartz & 26 & 15\,552 & \shortstack[r]{1.836\\{\footnotesize [1.835, 1.838]}} & \shortstack[r]{1.292\\{\footnotesize [1.291, 1.293]}} & 1.42\\[3pt]
$\alpha$-quartz & 26 & 36\,864 & \shortstack[r]{1.796$^{\dagger}$\\{\footnotesize [1.793, 2.243]}} & \shortstack[r]{1.208\\{\footnotesize [1.207, 1.21]}} & 1.49\\[3pt]
$\alpha$-quartz & 26 & 124\,416 & \shortstack[r]{1.742\\{\footnotesize [1.741, 1.743]}} & \shortstack[r]{1.137\\{\footnotesize [1.135, 1.138]}} & 1.53\\[3pt]
a-Si & 26 & 4\,096 & \shortstack[r]{1.844$^{\dagger}$\\{\footnotesize [1.841, 2.168]}} & \shortstack[r]{1.489\\{\footnotesize [1.487, 1.492]}} & 1.24\\[3pt]
a-Si & 26 & 32\,768 & \shortstack[r]{1.598\\{\footnotesize [1.597, 1.601]}} & \shortstack[r]{1.155\\{\footnotesize [1.154, 1.156]}} & 1.38\\[3pt]
a-Si & 26 & 110\,592 & \shortstack[r]{1.545\\{\footnotesize [1.544, 1.547]}} & \shortstack[r]{1.141\\{\footnotesize [1.14, 1.142]}} & 1.35\\[3pt]
Ta--V--Cr--W & 4 & 16\,000 & \shortstack[r]{0.07593\\{\footnotesize [0.07586, 0.07598]}} & \shortstack[r]{0.06825\\{\footnotesize [0.06812, 0.06832]}} & 1.11\\[3pt]
Ta--V--Cr--W & 4 & 128\,000 & \shortstack[r]{0.05587\\{\footnotesize [0.05578, 0.05628]}} & \shortstack[r]{0.04866\\{\footnotesize [0.04852, 0.04894]}} & 1.15\\[3pt]
Ta--V--Cr--W & 8 & 16\,000 & \shortstack[r]{0.08995\\{\footnotesize [0.08994, 0.0903]}} & \shortstack[r]{0.07295\\{\footnotesize [0.07277, 0.073]}} & 1.23\\[3pt]
Ta--V--Cr--W & 8 & 128\,000 & \shortstack[r]{0.06672\\{\footnotesize [0.06662, 0.06731]}} & \shortstack[r]{0.05173\\{\footnotesize [0.05127, 0.05183]}} & 1.29\\[3pt]
Ta--V--Cr--W & 12 & 16\,000 & \shortstack[r]{0.1098\\{\footnotesize [0.1094, 0.1101]}} & \shortstack[r]{0.07932\\{\footnotesize [0.07921, 0.08082]}} & 1.38\\[3pt]
Ta--V--Cr--W & 12 & 128\,000 & \shortstack[r]{0.0853\\{\footnotesize [0.08459, 0.08562]}} & \shortstack[r]{0.05812\\{\footnotesize [0.05783, 0.05938]}} & 1.47\\[3pt]
Ta--V--Cr--W & 16 & 16\,000 & \shortstack[r]{0.1471\\{\footnotesize [0.147, 0.1476]}} & \shortstack[r]{0.09665\\{\footnotesize [0.09647, 0.09674]}} & 1.52\\[3pt]
Ta--V--Cr--W & 16 & 128\,000 & \shortstack[r]{0.1211$^{\dagger}$\\{\footnotesize [0.1077, 0.1213]}} & \shortstack[r]{0.0757\\{\footnotesize [0.07496, 0.0772]}} & 1.60\\[3pt]
Ta--V--Cr--W & 20 & 16\,000 & \shortstack[r]{0.3123\\{\footnotesize [0.3116, 0.313]}} & \shortstack[r]{0.1814\\{\footnotesize [0.1813, 0.1816]}} & 1.72\\[3pt]
Ta--V--Cr--W & 20 & 128\,000 & \shortstack[r]{0.275\\{\footnotesize [0.2746, 0.2755]}} & \shortstack[r]{0.1593\\{\footnotesize [0.1588, 0.1596]}} & 1.73\\[3pt]
Ta--V--Cr--W & 24 & 16\,000 & \shortstack[r]{0.8689$^{\dagger}$\\{\footnotesize [0.8682, 1.068]}} & \shortstack[r]{0.5718\\{\footnotesize [0.5717, 0.5733]}} & 1.52\\[3pt]
Ta--V--Cr--W & 24 & 128\,000 & \shortstack[r]{0.7902$^{\dagger}$\\{\footnotesize [0.7897, 0.979]}} & \shortstack[r]{0.5163\\{\footnotesize [0.5161, 0.5167]}} & 1.53\\[3pt]
Ta--V--Cr--W & 28 & 16\,000 & \shortstack[r]{3.004\\{\footnotesize [2.999, 3.006]}} & \shortstack[r]{2.241\\{\footnotesize [2.24, 2.312]}} & 1.34\\[3pt]
Ta--V--Cr--W & 28 & 128\,000 & \shortstack[r]{2.823$^{\dagger}$\\{\footnotesize [2.821, 3.539]}} & \shortstack[r]{2.594\\{\footnotesize [2.588, 2.619]}} & 1.09\\[3pt]
\end{longtable}\endgroup

\begingroup\small\setlength{\tabcolsep}{4pt}
\begin{longtable}{lrrrrr}
\caption{RTX 4500 Ada: one-GPU FP64 and FP32 costs in \costunit. Medians and [minimum, maximum] of five launches; daggers mark spreads above 5\%. $S_{32}=c_{64}/c_{32}$.}\label{tab:fp32-RTX4500Ada}\\
\toprule System & Level & Atoms & FP64 & FP32 & $S_{32}$\\\midrule\endfirsthead
\toprule System & Level & Atoms & FP64 & FP32 & $S_{32}$\\\midrule\endhead
\bottomrule\endfoot
Al & 16 & 500 & \shortstack[r]{1.909\\{\footnotesize [1.906, 1.911]}} & \shortstack[r]{0.3259\\{\footnotesize [0.3225, 0.3313]}} & 5.86\\[3pt]
Al & 16 & 2\,048 & \shortstack[r]{1.746\\{\footnotesize [1.744, 1.753]}} & \shortstack[r]{0.2278\\{\footnotesize [0.227, 0.2281]}} & 7.66\\[3pt]
Al & 16 & 4\,000 & \shortstack[r]{1.708\\{\footnotesize [1.706, 1.712]}} & \shortstack[r]{0.211\\{\footnotesize [0.2108, 0.2114]}} & 8.10\\[3pt]
Al & 16 & 6\,912 & \shortstack[r]{1.703\\{\footnotesize [1.702, 1.711]}} & \shortstack[r]{0.2027\\{\footnotesize [0.2026, 0.2031]}} & 8.40\\[3pt]
Al & 16 & 16\,384 & \shortstack[r]{1.693\\{\footnotesize [1.691, 1.696]}} & \shortstack[r]{0.1953\\{\footnotesize [0.1949, 0.1959]}} & 8.67\\[3pt]
Al & 16 & 32\,000 & \shortstack[r]{1.688\\{\footnotesize [1.688, 1.693]}} & \shortstack[r]{0.199\\{\footnotesize [0.1987, 0.199]}} & 8.48\\[3pt]
Al & 16 & 62\,500 & \shortstack[r]{1.686\\{\footnotesize [1.686, 1.692]}} & \shortstack[r]{0.194\\{\footnotesize [0.1934, 0.1952]}} & 8.69\\[3pt]
Al & 16 & 131\,072 & \shortstack[r]{1.679\\{\footnotesize [1.678, 1.685]}} & \shortstack[r]{0.1999\\{\footnotesize [0.1996, 0.2]}} & 8.40\\[3pt]
Al & 16 & 256\,000 & \shortstack[r]{1.682\\{\footnotesize [1.681, 1.686]}} & \shortstack[r]{0.2047\\{\footnotesize [0.2043, 0.2051]}} & 8.22\\[3pt]
Al & 16 & 500\,000 & \shortstack[r]{1.627\\{\footnotesize [1.627, 1.628]}} & \shortstack[r]{0.1963\\{\footnotesize [0.196, 0.1968]}} & 8.29\\[3pt]
Mo & 16 & 432 & \shortstack[r]{1.322\\{\footnotesize [1.322, 1.324]}} & \shortstack[r]{0.2809\\{\footnotesize [0.2803, 0.2812]}} & 4.71\\[3pt]
Mo & 16 & 2\,000 & \shortstack[r]{1.159\\{\footnotesize [1.157, 1.16]}} & \shortstack[r]{0.1514\\{\footnotesize [0.1508, 0.155]}} & 7.65\\[3pt]
Mo & 16 & 4\,394 & \shortstack[r]{1.133\\{\footnotesize [1.131, 1.135]}} & \shortstack[r]{0.1281\\{\footnotesize [0.1279, 0.1284]}} & 8.85\\[3pt]
Mo & 16 & 6\,750 & \shortstack[r]{1.122\\{\footnotesize [1.122, 1.125]}} & \shortstack[r]{0.1224\\{\footnotesize [0.1221, 0.1224]}} & 9.17\\[3pt]
Mo & 16 & 16\,000 & \shortstack[r]{1.116\\{\footnotesize [1.115, 1.121]}} & \shortstack[r]{0.1165\\{\footnotesize [0.1165, 0.1166]}} & 9.58\\[3pt]
Mo & 16 & 31\,250 & \shortstack[r]{1.113\\{\footnotesize [1.112, 1.113]}} & \shortstack[r]{0.1131\\{\footnotesize [0.1129, 0.1153]}} & 9.84\\[3pt]
Mo & 16 & 65\,536 & \shortstack[r]{1.117\\{\footnotesize [1.117, 1.12]}} & \shortstack[r]{0.1136\\{\footnotesize [0.1133, 0.1137]}} & 9.84\\[3pt]
Mo & 16 & 128\,000 & \shortstack[r]{1.127\\{\footnotesize [1.124, 1.127]}} & \shortstack[r]{0.1146\\{\footnotesize [0.1144, 0.1162]}} & 9.83\\[3pt]
Mo & 16 & 250\,000 & \shortstack[r]{1.135\\{\footnotesize [1.135, 1.137]}} & \shortstack[r]{0.1195\\{\footnotesize [0.1176, 0.1197]}} & 9.50\\[3pt]
Mo & 16 & 500\,094 & \shortstack[r]{1.115\\{\footnotesize [1.114, 1.116]}} & \shortstack[r]{0.1182\\{\footnotesize [0.1167, 0.1189]}} & 9.43\\[3pt]
c-Si & 18 & 13\,824 & \shortstack[r]{2.3\\{\footnotesize [2.299, 2.305]}} & \shortstack[r]{0.2433\\{\footnotesize [0.2429, 0.2454]}} & 9.45\\[3pt]
c-Si & 18 & 110\,592 & \shortstack[r]{2.271\\{\footnotesize [2.263, 2.271]}} & \shortstack[r]{0.2467\\{\footnotesize [0.2438, 0.2473]}} & 9.20\\[3pt]
c-Si & 20 & 13\,824 & \shortstack[r]{3.645\\{\footnotesize [3.645, 3.647]}} & \shortstack[r]{0.4041\\{\footnotesize [0.4034, 0.4048]}} & 9.02\\[3pt]
c-Si & 20 & 110\,592 & \shortstack[r]{3.617\\{\footnotesize [3.607, 3.618]}} & \shortstack[r]{0.415\\{\footnotesize [0.399, 0.4153]}} & 8.72\\[3pt]
c-Si & 22 & 13\,824 & \shortstack[r]{5.489\\{\footnotesize [5.477, 5.489]}} & \shortstack[r]{0.6577\\{\footnotesize [0.6565, 0.6581]}} & 8.35\\[3pt]
c-Si & 22 & 110\,592 & \shortstack[r]{5.455\\{\footnotesize [5.454, 5.472]}} & \shortstack[r]{0.6501\\{\footnotesize [0.65, 0.6505]}} & 8.39\\[3pt]
c-Si & 24 & 13\,824 & \shortstack[r]{8.655\\{\footnotesize [8.635, 8.657]}} & \shortstack[r]{1.216\\{\footnotesize [1.216, 1.219]}} & 7.12\\[3pt]
c-Si & 24 & 110\,592 & \shortstack[r]{8.642\\{\footnotesize [8.601, 8.642]}} & \shortstack[r]{1.209\\{\footnotesize [1.202, 1.21]}} & 7.15\\[3pt]
c-Si & 26 & 512 & \shortstack[r]{13.67\\{\footnotesize [13.64, 13.68]}} & \shortstack[r]{3.713\\{\footnotesize [3.709, 3.724]}} & 3.68\\[3pt]
c-Si & 26 & 1\,728 & \shortstack[r]{12.86\\{\footnotesize [12.83, 12.95]}} & \shortstack[r]{3.131\\{\footnotesize [3.121, 3.138]}} & 4.11\\[3pt]
c-Si & 26 & 4\,096 & \shortstack[r]{12.77\\{\footnotesize [12.77, 12.8]}} & \shortstack[r]{3.28\\{\footnotesize [3.212, 3.284]}} & 3.89\\[3pt]
c-Si & 26 & 13\,824 & \shortstack[r]{12.64\\{\footnotesize [12.64, 12.64]}} & \shortstack[r]{3.11\\{\footnotesize [3.108, 3.114]}} & 4.06\\[3pt]
c-Si & 26 & 32\,768 & \shortstack[r]{12.62\\{\footnotesize [12.62, 12.62]}} & \shortstack[r]{2.937\\{\footnotesize [2.928, 2.941]}} & 4.30\\[3pt]
c-Si & 26 & 110\,592 & \shortstack[r]{12.62\\{\footnotesize [12.62, 12.62]}} & \shortstack[r]{3.26\\{\footnotesize [3.257, 3.264]}} & 3.87\\[3pt]
c-Si & 26 & 262\,144 & \shortstack[r]{12.62\\{\footnotesize [12.62, 12.62]}} & \shortstack[r]{3.907\\{\footnotesize [3.904, 3.912]}} & 3.23\\[3pt]
$\alpha$-quartz & 18 & 15\,552 & \shortstack[r]{3.292\\{\footnotesize [3.292, 3.298]}} & \shortstack[r]{0.3737\\{\footnotesize [0.3732, 0.3766]}} & 8.81\\[3pt]
$\alpha$-quartz & 20 & 15\,552 & \shortstack[r]{5.23\\{\footnotesize [5.22, 5.231]}} & \shortstack[r]{0.6014\\{\footnotesize [0.6006, 0.6022]}} & 8.70\\[3pt]
$\alpha$-quartz & 22 & 15\,552 & \shortstack[r]{7.71\\{\footnotesize [7.695, 7.712]}} & \shortstack[r]{0.8867\\{\footnotesize [0.8855, 0.8896]}} & 8.70\\[3pt]
$\alpha$-quartz & 24 & 15\,552 & \shortstack[r]{11.83\\{\footnotesize [11.83, 11.86]}} & \shortstack[r]{1.472\\{\footnotesize [1.468, 1.475]}} & 8.04\\[3pt]
$\alpha$-quartz & 26 & 576 & \shortstack[r]{17.42\\{\footnotesize [17.42, 17.43]}} & \shortstack[r]{4.328\\{\footnotesize [4.327, 4.354]}} & 4.03\\[3pt]
$\alpha$-quartz & 26 & 1\,944 & \shortstack[r]{16.8\\{\footnotesize [16.8, 16.81]}} & \shortstack[r]{3.479\\{\footnotesize [3.478, 3.481]}} & 4.83\\[3pt]
$\alpha$-quartz & 26 & 4\,608 & \shortstack[r]{16.44\\{\footnotesize [16.44, 16.45]}} & \shortstack[r]{3.429\\{\footnotesize [3.426, 3.433]}} & 4.80\\[3pt]
$\alpha$-quartz & 26 & 15\,552 & \shortstack[r]{16.47\\{\footnotesize [16.47, 16.47]}} & \shortstack[r]{3.211\\{\footnotesize [3.188, 3.229]}} & 5.13\\[3pt]
$\alpha$-quartz & 26 & 36\,864 & \shortstack[r]{16.37\\{\footnotesize [16.36, 16.37]}} & \shortstack[r]{3.442\\{\footnotesize [3.438, 3.452]}} & 4.76\\[3pt]
$\alpha$-quartz & 26 & 124\,416 & \shortstack[r]{16.38\\{\footnotesize [16.37, 16.38]}} & \shortstack[r]{2.837$^{\dagger}$\\{\footnotesize [2.79, 3.585]}} & 5.77\\[3pt]
a-Si & 26 & 4\,096 & \shortstack[r]{12.98\\{\footnotesize [12.98, 13.01]}} & \shortstack[r]{3.2\\{\footnotesize [3.196, 3.201]}} & 4.06\\[3pt]
a-Si & 26 & 32\,768 & \shortstack[r]{12.78\\{\footnotesize [12.78, 12.82]}} & \shortstack[r]{3.002\\{\footnotesize [2.998, 3.004]}} & 4.26\\[3pt]
a-Si & 26 & 110\,592 & \shortstack[r]{12.77\\{\footnotesize [12.76, 12.78]}} & \shortstack[r]{3.32\\{\footnotesize [3.317, 3.329]}} & 3.85\\[3pt]
Ta--V--Cr--W & 4 & 16\,000 & \shortstack[r]{0.184\\{\footnotesize [0.1836, 0.1874]}} & \shortstack[r]{0.09629\\{\footnotesize [0.09598, 0.09636]}} & 1.91\\[3pt]
Ta--V--Cr--W & 4 & 128\,000 & \shortstack[r]{0.1663\\{\footnotesize [0.1656, 0.1665]}} & \shortstack[r]{0.07837\\{\footnotesize [0.07804, 0.07853]}} & 2.12\\[3pt]
Ta--V--Cr--W & 8 & 16\,000 & \shortstack[r]{0.2689\\{\footnotesize [0.2679, 0.2694]}} & \shortstack[r]{0.1029\\{\footnotesize [0.1026, 0.1046]}} & 2.61\\[3pt]
Ta--V--Cr--W & 8 & 128\,000 & \shortstack[r]{0.25\\{\footnotesize [0.2489, 0.2508]}} & \shortstack[r]{0.0822\\{\footnotesize [0.08186, 0.08278]}} & 3.04\\[3pt]
Ta--V--Cr--W & 12 & 16\,000 & \shortstack[r]{0.5513\\{\footnotesize [0.551, 0.5513]}} & \shortstack[r]{0.1148\\{\footnotesize [0.1146, 0.115]}} & 4.80\\[3pt]
Ta--V--Cr--W & 12 & 128\,000 & \shortstack[r]{0.5363\\{\footnotesize [0.5352, 0.5379]}} & \shortstack[r]{0.09733\\{\footnotesize [0.09667, 0.0975]}} & 5.51\\[3pt]
Ta--V--Cr--W & 16 & 16\,000 & \shortstack[r]{1.235\\{\footnotesize [1.234, 1.238]}} & \shortstack[r]{0.1731\\{\footnotesize [0.1727, 0.1734]}} & 7.14\\[3pt]
Ta--V--Cr--W & 16 & 128\,000 & \shortstack[r]{1.215\\{\footnotesize [1.214, 1.217]}} & \shortstack[r]{0.1415\\{\footnotesize [0.1397, 0.142]}} & 8.59\\[3pt]
Ta--V--Cr--W & 20 & 16\,000 & \shortstack[r]{2.979\\{\footnotesize [2.973, 2.98]}} & \shortstack[r]{0.3631\\{\footnotesize [0.3625, 0.3638]}} & 8.20\\[3pt]
Ta--V--Cr--W & 20 & 128\,000 & \shortstack[r]{2.839\\{\footnotesize [2.838, 2.846]}} & \shortstack[r]{0.3448\\{\footnotesize [0.3442, 0.3448]}} & 8.23\\[3pt]
Ta--V--Cr--W & 24 & 16\,000 & \shortstack[r]{7.413\\{\footnotesize [7.412, 7.424]}} & \shortstack[r]{1.158\\{\footnotesize [1.156, 1.16]}} & 6.40\\[3pt]
Ta--V--Cr--W & 24 & 128\,000 & \shortstack[r]{6.949\\{\footnotesize [6.946, 6.956]}} & \shortstack[r]{1.153\\{\footnotesize [1.152, 1.155]}} & 6.03\\[3pt]
Ta--V--Cr--W & 28 & 16\,000 & \shortstack[r]{17.89\\{\footnotesize [17.88, 17.92]}} & \shortstack[r]{6.709\\{\footnotesize [6.703, 6.717]}} & 2.67\\[3pt]
Ta--V--Cr--W & 28 & 128\,000 & \shortstack[r]{17.46\\{\footnotesize [17.44, 17.54]}} & \shortstack[r]{6.605\\{\footnotesize [6.585, 6.61]}} & 2.64\\[3pt]
\end{longtable}\endgroup

\FloatBarrier
\section{Timing variability and scaling in small cells}\label{sec:supp-spread}
Across the 62 workloads on each device, the median spread of the single-GPU FP64 timings was below 0.5\%. Individual series could vary much more: on H200 ten series exceeded 5\%, and the largest spread was 25.42\% (Table~\ref{tab:repeat}). These percentages describe variation among launches of the same case.

For small cells, dividing the atoms between two ranks can also change which kernel is selected. Timing-based selection requires eight sites per multiprocessor (1056 sites on H200 or 864 on A100). Table~\ref{tab:small-scaling} shows four cells with speedups above two and the variants recorded on one and two GPUs. The 576-atom quartz cell stayed below the A100 timing threshold at both allocations. Its choice of resident-block configuration still changed.
\begin{table}[!htbp]\centering\small
\caption{Repeat variability of MTP-GPU. Spread is $100(c_{\max}/c_{\min}-1)$ within each five-launch series. Median and maximum summarize spreads across 62 cases.}\label{tab:repeat}
\begin{tabular}{lrlrrrr}\toprule
GPU & GPUs & Precision & Series & $>5\%$ & Median & Maximum\\\midrule
A100 80 GB & 1 & FP32 & 62 & 7 & 0.67\% & 8.09\%\\
A100 80 GB & 1 & FP64 & 62 & 4 & 0.35\% & 11.95\%\\
A100 80 GB & 2 & FP64 & 62 & 5 & 0.42\% & 38.69\%\\
H200 NVL & 1 & FP32 & 62 & 1 & 0.31\% & 5.75\%\\
H200 NVL & 1 & FP64 & 62 & 10 & 0.39\% & 25.42\%\\
H200 NVL & 2 & FP64 & 62 & 10 & 0.40\% & 27.45\%\\
RTX 4500 Ada & 1 & FP32 & 62 & 1 & 0.40\% & 28.50\%\\
RTX 4500 Ada & 1 & FP64 & 62 & 0 & 0.25\% & 2.07\%\\
RTX 4500 Ada & 2 & FP32 & 62 & 1 & 0.40\% & 5.11\%\\
RTX 4500 Ada & 2 & FP64 & 62 & 0 & 0.28\% & 1.64\%\\\bottomrule\end{tabular}\end{table}

\begin{table}[!htbp]\centering\small
\caption{Small Si--O cells with FP64 two-GPU speedup above two. Ratios use five-launch medians; the kernel choices illustrate changes in selection regime or block residency, rather than fixed-kernel hardware scaling.}\label{tab:small-scaling}
\begin{tabular}{llrrl}\toprule
GPU & System & Atoms & $c_1/c_2$ & Kernel, 1 GPU $\to$ 2 GPUs\\\midrule
H200 & c-Si L26 & 1728 & 2.11 & \texttt{global6} $\to$ \texttt{global8}\\
H200 & $\alpha$-quartz L26 & 1944 & 2.09 & \texttt{global6} $\to$ \texttt{global8}\\
A100 & $\alpha$-quartz L26 & 576 & 2.11 & \texttt{global6} $\to$ \texttt{global}\\
RTX 4500 Ada & $\alpha$-quartz L26 & 576 & 2.05 & \texttt{global6} $\to$ \texttt{global}\\\bottomrule
\end{tabular}
\end{table}
\FloatBarrier
\section{Two RTX GPUs in single precision}
On RTX 4500 Ada we also repeated the one- and two-GPU comparison in single precision. Across the 37 benchmark cases with at least 16\,000 atoms, the median speedup from adding a second GPU was 1.79 (range 1.62--2.21). Across the 25 cases with fewer atoms it was 1.82 (1.06--2.10). These ranges describe variation across benchmark cases. Table~\ref{tab:rtx-two-fp32} gives the launch range for each case and GPU allocation.
\begingroup\small\setlength{\tabcolsep}{4pt}
\begin{longtable}{lrrrrr}
\caption{RTX 4500 Ada: one- and two-GPU FP32 costs in \costunit. Medians and [minimum, maximum] of five launches; daggers mark spreads above 5\%. $S_2=c_1/c_2$.}\label{tab:rtx-two-fp32}\\
\toprule System & Level & Atoms & One GPU & Two GPUs & $S_2$\\\midrule\endfirsthead
\toprule System & Level & Atoms & One GPU & Two GPUs & $S_2$\\\midrule\endhead
\bottomrule\endfoot
Al & 16 & 500 & \shortstack[r]{0.3259\\{\footnotesize [0.3225, 0.3313]}} & \shortstack[r]{0.308\\{\footnotesize [0.3075, 0.3082]}} & 1.06\\[3pt]
Al & 16 & 2\,048 & \shortstack[r]{0.2278\\{\footnotesize [0.227, 0.2281]}} & \shortstack[r]{0.1551\\{\footnotesize [0.1547, 0.1558]}} & 1.47\\[3pt]
Al & 16 & 4\,000 & \shortstack[r]{0.211\\{\footnotesize [0.2108, 0.2114]}} & \shortstack[r]{0.1336\\{\footnotesize [0.1335, 0.134]}} & 1.58\\[3pt]
Al & 16 & 6\,912 & \shortstack[r]{0.2027\\{\footnotesize [0.2026, 0.2031]}} & \shortstack[r]{0.1224\\{\footnotesize [0.1223, 0.1225]}} & 1.66\\[3pt]
Al & 16 & 16\,384 & \shortstack[r]{0.1953\\{\footnotesize [0.1949, 0.1959]}} & \shortstack[r]{0.1127\\{\footnotesize [0.1125, 0.1128]}} & 1.73\\[3pt]
Al & 16 & 32\,000 & \shortstack[r]{0.199\\{\footnotesize [0.1987, 0.199]}} & \shortstack[r]{0.1127\\{\footnotesize [0.1126, 0.1127]}} & 1.77\\[3pt]
Al & 16 & 62\,500 & \shortstack[r]{0.194\\{\footnotesize [0.1934, 0.1952]}} & \shortstack[r]{0.1085\\{\footnotesize [0.1078, 0.1088]}} & 1.79\\[3pt]
Al & 16 & 131\,072 & \shortstack[r]{0.1999\\{\footnotesize [0.1996, 0.2]}} & \shortstack[r]{0.1082\\{\footnotesize [0.1078, 0.1091]}} & 1.85\\[3pt]
Al & 16 & 256\,000 & \shortstack[r]{0.2047\\{\footnotesize [0.2043, 0.2051]}} & \shortstack[r]{0.1121\\{\footnotesize [0.1119, 0.1123]}} & 1.83\\[3pt]
Al & 16 & 500\,000 & \shortstack[r]{0.1963\\{\footnotesize [0.196, 0.1968]}} & \shortstack[r]{0.1094\\{\footnotesize [0.1091, 0.1095]}} & 1.79\\[3pt]
Mo & 16 & 432 & \shortstack[r]{0.2809\\{\footnotesize [0.2803, 0.2812]}} & \shortstack[r]{0.2005\\{\footnotesize [0.198, 0.202]}} & 1.40\\[3pt]
Mo & 16 & 2\,000 & \shortstack[r]{0.1514\\{\footnotesize [0.1508, 0.155]}} & \shortstack[r]{0.1042\\{\footnotesize [0.1031, 0.106]}} & 1.45\\[3pt]
Mo & 16 & 4\,394 & \shortstack[r]{0.1281\\{\footnotesize [0.1279, 0.1284]}} & \shortstack[r]{0.08935\\{\footnotesize [0.08891, 0.09121]}} & 1.43\\[3pt]
Mo & 16 & 6\,750 & \shortstack[r]{0.1224\\{\footnotesize [0.1221, 0.1224]}} & \shortstack[r]{0.07583\\{\footnotesize [0.07549, 0.07589]}} & 1.61\\[3pt]
Mo & 16 & 16\,000 & \shortstack[r]{0.1165\\{\footnotesize [0.1165, 0.1166]}} & \shortstack[r]{0.07032\\{\footnotesize [0.07023, 0.07046]}} & 1.66\\[3pt]
Mo & 16 & 31\,250 & \shortstack[r]{0.1131\\{\footnotesize [0.1129, 0.1153]}} & \shortstack[r]{0.06704\\{\footnotesize [0.06695, 0.06845]}} & 1.69\\[3pt]
Mo & 16 & 65\,536 & \shortstack[r]{0.1136\\{\footnotesize [0.1133, 0.1137]}} & \shortstack[r]{0.0656\\{\footnotesize [0.06538, 0.06579]}} & 1.73\\[3pt]
Mo & 16 & 128\,000 & \shortstack[r]{0.1146\\{\footnotesize [0.1144, 0.1162]}} & \shortstack[r]{0.06525\\{\footnotesize [0.06492, 0.06557]}} & 1.76\\[3pt]
Mo & 16 & 250\,000 & \shortstack[r]{0.1195\\{\footnotesize [0.1176, 0.1197]}} & \shortstack[r]{0.06649\\{\footnotesize [0.06632, 0.06666]}} & 1.80\\[3pt]
Mo & 16 & 500\,094 & \shortstack[r]{0.1182\\{\footnotesize [0.1167, 0.1189]}} & \shortstack[r]{0.06678\\{\footnotesize [0.06575, 0.06712]}} & 1.77\\[3pt]
c-Si & 18 & 13\,824 & \shortstack[r]{0.2433\\{\footnotesize [0.2429, 0.2454]}} & \shortstack[r]{0.1369\\{\footnotesize [0.1366, 0.1384]}} & 1.78\\[3pt]
c-Si & 18 & 110\,592 & \shortstack[r]{0.2467\\{\footnotesize [0.2438, 0.2473]}} & \shortstack[r]{0.1336\\{\footnotesize [0.1335, 0.1339]}} & 1.85\\[3pt]
c-Si & 20 & 13\,824 & \shortstack[r]{0.4041\\{\footnotesize [0.4034, 0.4048]}} & \shortstack[r]{0.2228\\{\footnotesize [0.2226, 0.2241]}} & 1.81\\[3pt]
c-Si & 20 & 110\,592 & \shortstack[r]{0.415\\{\footnotesize [0.399, 0.4153]}} & \shortstack[r]{0.2128$^{\dagger}$\\{\footnotesize [0.2117, 0.2225]}} & 1.95\\[3pt]
c-Si & 22 & 13\,824 & \shortstack[r]{0.6577\\{\footnotesize [0.6565, 0.6581]}} & \shortstack[r]{0.3559\\{\footnotesize [0.3554, 0.3564]}} & 1.85\\[3pt]
c-Si & 22 & 110\,592 & \shortstack[r]{0.6501\\{\footnotesize [0.65, 0.6505]}} & \shortstack[r]{0.3426\\{\footnotesize [0.3421, 0.3428]}} & 1.90\\[3pt]
c-Si & 24 & 13\,824 & \shortstack[r]{1.216\\{\footnotesize [1.216, 1.219]}} & \shortstack[r]{0.6599\\{\footnotesize [0.659, 0.6608]}} & 1.84\\[3pt]
c-Si & 24 & 110\,592 & \shortstack[r]{1.209\\{\footnotesize [1.202, 1.21]}} & \shortstack[r]{0.6429\\{\footnotesize [0.638, 0.6473]}} & 1.88\\[3pt]
c-Si & 26 & 512 & \shortstack[r]{3.713\\{\footnotesize [3.709, 3.724]}} & \shortstack[r]{1.779\\{\footnotesize [1.777, 1.787]}} & 2.09\\[3pt]
c-Si & 26 & 1\,728 & \shortstack[r]{3.131\\{\footnotesize [3.121, 3.138]}} & \shortstack[r]{1.79\\{\footnotesize [1.788, 1.791]}} & 1.75\\[3pt]
c-Si & 26 & 4\,096 & \shortstack[r]{3.28\\{\footnotesize [3.212, 3.284]}} & \shortstack[r]{1.631\\{\footnotesize [1.629, 1.636]}} & 2.01\\[3pt]
c-Si & 26 & 13\,824 & \shortstack[r]{3.11\\{\footnotesize [3.108, 3.114]}} & \shortstack[r]{1.66\\{\footnotesize [1.641, 1.665]}} & 1.87\\[3pt]
c-Si & 26 & 32\,768 & \shortstack[r]{2.937\\{\footnotesize [2.928, 2.941]}} & \shortstack[r]{1.598\\{\footnotesize [1.597, 1.6]}} & 1.84\\[3pt]
c-Si & 26 & 110\,592 & \shortstack[r]{3.26\\{\footnotesize [3.257, 3.264]}} & \shortstack[r]{1.583\\{\footnotesize [1.58, 1.586]}} & 2.06\\[3pt]
c-Si & 26 & 262\,144 & \shortstack[r]{3.907\\{\footnotesize [3.904, 3.912]}} & \shortstack[r]{1.768\\{\footnotesize [1.767, 1.77]}} & 2.21\\[3pt]
$\alpha$-quartz & 18 & 15\,552 & \shortstack[r]{0.3737\\{\footnotesize [0.3732, 0.3766]}} & \shortstack[r]{0.2042\\{\footnotesize [0.204, 0.2045]}} & 1.83\\[3pt]
$\alpha$-quartz & 20 & 15\,552 & \shortstack[r]{0.6014\\{\footnotesize [0.6006, 0.6022]}} & \shortstack[r]{0.3176\\{\footnotesize [0.3173, 0.3177]}} & 1.89\\[3pt]
$\alpha$-quartz & 22 & 15\,552 & \shortstack[r]{0.8867\\{\footnotesize [0.8855, 0.8896]}} & \shortstack[r]{0.4661\\{\footnotesize [0.4653, 0.4669]}} & 1.90\\[3pt]
$\alpha$-quartz & 24 & 15\,552 & \shortstack[r]{1.472\\{\footnotesize [1.468, 1.475]}} & \shortstack[r]{0.8017\\{\footnotesize [0.8002, 0.8037]}} & 1.84\\[3pt]
$\alpha$-quartz & 26 & 576 & \shortstack[r]{4.328\\{\footnotesize [4.327, 4.354]}} & \shortstack[r]{2.059\\{\footnotesize [2.055, 2.061]}} & 2.10\\[3pt]
$\alpha$-quartz & 26 & 1\,944 & \shortstack[r]{3.479\\{\footnotesize [3.478, 3.481]}} & \shortstack[r]{2.056\\{\footnotesize [2.054, 2.062]}} & 1.69\\[3pt]
$\alpha$-quartz & 26 & 4\,608 & \shortstack[r]{3.429\\{\footnotesize [3.426, 3.433]}} & \shortstack[r]{1.792\\{\footnotesize [1.785, 1.795]}} & 1.91\\[3pt]
$\alpha$-quartz & 26 & 15\,552 & \shortstack[r]{3.211\\{\footnotesize [3.188, 3.229]}} & \shortstack[r]{1.761\\{\footnotesize [1.76, 1.767]}} & 1.82\\[3pt]
$\alpha$-quartz & 26 & 36\,864 & \shortstack[r]{3.442\\{\footnotesize [3.438, 3.452]}} & \shortstack[r]{1.714\\{\footnotesize [1.708, 1.721]}} & 2.01\\[3pt]
$\alpha$-quartz & 26 & 124\,416 & \shortstack[r]{2.837$^{\dagger}$\\{\footnotesize [2.79, 3.585]}} & \shortstack[r]{1.75\\{\footnotesize [1.748, 1.758]}} & 1.62\\[3pt]
a-Si & 26 & 4\,096 & \shortstack[r]{3.2\\{\footnotesize [3.196, 3.201]}} & \shortstack[r]{1.666\\{\footnotesize [1.665, 1.669]}} & 1.92\\[3pt]
a-Si & 26 & 32\,768 & \shortstack[r]{3.002\\{\footnotesize [2.998, 3.004]}} & \shortstack[r]{1.603\\{\footnotesize [1.594, 1.604]}} & 1.87\\[3pt]
a-Si & 26 & 110\,592 & \shortstack[r]{3.32\\{\footnotesize [3.317, 3.329]}} & \shortstack[r]{1.622\\{\footnotesize [1.619, 1.624]}} & 2.05\\[3pt]
Ta--V--Cr--W & 4 & 16\,000 & \shortstack[r]{0.09629\\{\footnotesize [0.09598, 0.09636]}} & \shortstack[r]{0.05775\\{\footnotesize [0.05753, 0.05782]}} & 1.67\\[3pt]
Ta--V--Cr--W & 4 & 128\,000 & \shortstack[r]{0.07837\\{\footnotesize [0.07804, 0.07853]}} & \shortstack[r]{0.04621\\{\footnotesize [0.04618, 0.04637]}} & 1.70\\[3pt]
Ta--V--Cr--W & 8 & 16\,000 & \shortstack[r]{0.1029\\{\footnotesize [0.1026, 0.1046]}} & \shortstack[r]{0.0615\\{\footnotesize [0.06127, 0.06161]}} & 1.67\\[3pt]
Ta--V--Cr--W & 8 & 128\,000 & \shortstack[r]{0.0822\\{\footnotesize [0.08186, 0.08278]}} & \shortstack[r]{0.04886\\{\footnotesize [0.04882, 0.05006]}} & 1.68\\[3pt]
Ta--V--Cr--W & 12 & 16\,000 & \shortstack[r]{0.1148\\{\footnotesize [0.1146, 0.115]}} & \shortstack[r]{0.06927\\{\footnotesize [0.06909, 0.06933]}} & 1.66\\[3pt]
Ta--V--Cr--W & 12 & 128\,000 & \shortstack[r]{0.09733\\{\footnotesize [0.09667, 0.0975]}} & \shortstack[r]{0.05675\\{\footnotesize [0.05668, 0.05683]}} & 1.72\\[3pt]
Ta--V--Cr--W & 16 & 16\,000 & \shortstack[r]{0.1731\\{\footnotesize [0.1727, 0.1734]}} & \shortstack[r]{0.1024\\{\footnotesize [0.1023, 0.1025]}} & 1.69\\[3pt]
Ta--V--Cr--W & 16 & 128\,000 & \shortstack[r]{0.1415\\{\footnotesize [0.1397, 0.142]}} & \shortstack[r]{0.07961\\{\footnotesize [0.07945, 0.07974]}} & 1.78\\[3pt]
Ta--V--Cr--W & 20 & 16\,000 & \shortstack[r]{0.3631\\{\footnotesize [0.3625, 0.3638]}} & \shortstack[r]{0.2044\\{\footnotesize [0.204, 0.2047]}} & 1.78\\[3pt]
Ta--V--Cr--W & 20 & 128\,000 & \shortstack[r]{0.3448\\{\footnotesize [0.3442, 0.3448]}} & \shortstack[r]{0.1827\\{\footnotesize [0.1827, 0.1831]}} & 1.89\\[3pt]
Ta--V--Cr--W & 24 & 16\,000 & \shortstack[r]{1.158\\{\footnotesize [1.156, 1.16]}} & \shortstack[r]{0.6413\\{\footnotesize [0.6408, 0.6421]}} & 1.81\\[3pt]
Ta--V--Cr--W & 24 & 128\,000 & \shortstack[r]{1.153\\{\footnotesize [1.152, 1.155]}} & \shortstack[r]{0.599\\{\footnotesize [0.5987, 0.6001]}} & 1.92\\[3pt]
Ta--V--Cr--W & 28 & 16\,000 & \shortstack[r]{6.709\\{\footnotesize [6.703, 6.717]}} & \shortstack[r]{3.586\\{\footnotesize [3.585, 3.591]}} & 1.87\\[3pt]
Ta--V--Cr--W & 28 & 128\,000 & \shortstack[r]{6.605\\{\footnotesize [6.585, 6.61]}} & \shortstack[r]{3.381\\{\footnotesize [3.355, 3.387]}} & 1.95\\[3pt]
\end{longtable}\endgroup

\FloatBarrier